\documentclass[10pt,journal,letterpaper]{IEEEtran}
\usepackage[utf8]{inputenc}
\usepackage{amsmath,amssymb,amsfonts,bm}
\usepackage{graphicx,adjustbox,array,multirow,booktabs,tabularx,longtable,makecell}
\usepackage{enumitem}
\usepackage{xcolor,pifont,textcomp,url,xurl,microtype}
\usepackage{tikz,pgfplots}
\pgfplotsset{compat=1.18}
\usetikzlibrary{matrix,automata,backgrounds,positioning,fit,calc,shapes,shapes.geometric,arrows,arrows.meta,patterns,decorations.markings,decorations.pathreplacing,pgfplots.groupplots,svg.path}
\usepackage{circuitikz}
\usepackage[font=footnotesize]{caption}
\usepackage{subcaption}
\usepackage{stfloats}
\usepackage[hidelinks]{hyperref}
\newcommand{\cmark}{\ding{51}}

\definecolor{colClaude}{HTML}{1A56DB}
\definecolor{colGemini}{HTML}{B45309}
\definecolor{colGPT5}{HTML}{B91C1C}
\definecolor{colDeepSeek}{HTML}{16A34A}
\definecolor{colOriGen}{HTML}{7C2D8E}
\setlist{topsep=3pt,itemsep=1pt,parsep=0pt}
\definecolor{gradeBlue}{RGB}{43,84,119}
\definecolor{gradeGreen}{RGB}{54,105,81}
\definecolor{gradeOrange}{RGB}{151,94,30}
\definecolor{gradePurple}{RGB}{111,76,113}
\definecolor{gradeInk}{RGB}{35,39,42}
\definecolor{gradeRule}{RGB}{121,128,133}
\tikzset{
  grade figure/.style={execute at begin picture={},x=1cm,y=1cm,font=\fontfamily{cmss}\selectfont\fontsize{8}{10.4}\selectfont,text=gradeInk,align=left,every node/.append style={execute at begin node={\hyphenpenalty=10000\exhyphenpenalty=10000}}},
  grade box/.style={draw=gradeRule,line width=.55pt,fill=white,align=center,inner sep=4pt},
  grade arrow/.style={-{Stealth[length=1.7mm,width=1.15mm]},line width=.65pt,draw=gradeInk},
  grade feedback/.style={grade arrow,dashed,draw=gradePurple},
  grade note/.style={font=\fontfamily{cmss}\selectfont\fontsize{8}{9.5}\selectfont,align=center},
  grade title/.style={font=\fontfamily{cmss}\selectfont\bfseries\fontsize{9}{10.5}\selectfont},
  grade panel/.style={draw=gradeRule,line width=.55pt,inner sep=0pt},
}

\tikzset{
  grade icon stroke/.style={draw=gradeInk,line width=.45pt,line cap=round,line join=round},
  pics/grade rtl/.style={code={
    \draw[grade icon stroke] (-.95,-1.2)--(-.95,1.2)--(.38,1.2)--(.95,.63)--(.95,-1.2)--cycle;
    \draw[grade icon stroke] (.38,1.2)--(.38,.63)--(.95,.63);
    \draw[grade icon stroke] (-.35,.28)--(-.64,-.05)--(-.35,-.38)
      (.35,.28)--(.64,-.05)--(.35,-.38);
  }},
  pics/grade netlist/.style={code={
    \draw[grade icon stroke] (-1.10,.62) rectangle (-.50,1.18);
    \draw[grade icon stroke] (-1.10,-1.18) rectangle (-.50,-.62);
    \draw[grade icon stroke] (.48,-.28) rectangle (1.12,.28);
    \draw[grade icon stroke] (-.50,.90)--(-.06,.90)--(-.06,0)--(.48,0)
      (-.50,-.90)--(-.06,-.90)--(-.06,0);
  }},
  pics/grade placement/.style={code={
    \draw[grade icon stroke] (-1.15,-1.15) rectangle (1.15,1.15);
    \draw[grade icon stroke] (-.80,.17) rectangle (-.10,.76);
    \draw[grade icon stroke] (.29,.17) rectangle (.78,.76);
    \draw[grade icon stroke] (-.80,-.76) rectangle (-.29,-.17);
    \draw[grade icon stroke] (.10,-.76) rectangle (.78,-.17);
  }},
  pics/grade routing/.style={code={
    \draw[grade icon stroke] (-1.15,-1.15) rectangle (1.15,1.15);
    \draw[grade icon stroke] (-.80,-.76)--(-.38,-.76)--(-.38,.76)--(.80,.76);
    \draw[grade icon stroke] (-.80,.27)--(-.66,.27);
    \draw[grade icon stroke] (-.10,.27)--(.30,.27)--(.30,-.76)--(.80,-.76);
    \foreach \x/\y in {-.80/-.76,.80/.76,-.80/.27,.80/-.76}
      \fill[gradeInk] (\x,\y) circle (.10);
  }},
  pics/grade chip/.style={code={
    \draw[grade icon stroke] (-.79,-.79) rectangle (.79,.79);
    \draw[grade icon stroke] (-.40,-.40) rectangle (.40,.40);
    \foreach \t in {-.50,0,.50} {
      \draw[grade icon stroke] (\t,-1.20)--(\t,-.79) (\t,.79)--(\t,1.20)
        (-1.20,\t)--(-.79,\t) (.79,\t)--(1.20,\t);
    }
  }},
  pics/grade hierarchy/.style={code={
    \draw[grade icon stroke] (-.35,.58) rectangle (.35,1.15);
    \draw[grade icon stroke] (-1.15,-1.15) rectangle (-.45,-.58);
    \draw[grade icon stroke] (.45,-1.15) rectangle (1.15,-.58);
    \draw[grade icon stroke] (0,.58)--(0,.02) (-.80,-.58)--(-.80,.02)--(.80,.02)--(.80,-.58);
  }},
  pics/grade waveform/.style={code={
    \draw[grade icon stroke] (-1.15,-1.10)--(1.15,-1.10);
    \draw[grade icon stroke] (-1.15,-.52)--(-.68,-.52)--(-.68,.60)--(-.06,.60)
      --(-.06,-.52)--(.55,-.52)--(.55,.60)--(1.15,.60);
  }},
  pics/grade attention/.style={code={
    \foreach \x in {-1.03,0,1.03} {
      \draw[grade icon stroke] (\x-.23,.66) rectangle (\x+.23,1.10);
      \draw[grade icon stroke] (\x-.23,-1.10) rectangle (\x+.23,-.66);
      \draw[grade icon stroke] (\x,.66)--(0,.08)--(\x,-.66);
    }
    \fill[gradeInk] (0,.08) circle (.14);
  }},
  pics/grade checks/.style={code={
    \draw[grade icon stroke] (-1.03,-1.18) rectangle (1.03,1.18);
    \foreach \y in {-.68,0,.68} {
      \draw[grade icon stroke] (-.70,\y-.14) rectangle (-.42,\y+.14);
      \draw[grade icon stroke] (-.06,\y)--(.69,\y);
    }
  }},
}
\newcommand{\gradeicon}[1]{%
  \smash{\tikz[x=1mm,y=1mm,baseline=-.65mm]{%
    \path[use as bounding box] (-1.4,-1.4) rectangle (1.4,1.4);
    \pic {grade #1};}}\hspace{2.5pt}%
}

\usepackage[most]{tcolorbox}
\newtcolorbox{obsbox}{
  colback=blue!5,
  colframe=blue!50!black,
  boxrule=0.6pt,
  arc=2pt,
  left=4pt, right=4pt, top=3pt, bottom=3pt,
  fonttitle=\bfseries
}

\newtcolorbox{obsbox2}{
  enhanced, breakable,
  colback=green!3, colframe=gradeGreen,
  boxrule=0.6pt, arc=3pt,
  left=6pt, right=6pt, top=4pt, bottom=4pt,
  fontupper=\small,
  before upper={\raggedright}
}
\newcommand{\HepzibaSusanORCID}{0009-0004-6961-2221}
\newcommand{\ShivaranjaniGRORCID}{0009-0004-4260-2103}
\newcommand{\MalikImranORCID}{0000-0002-1900-6387}
\newcommand{\SumathiGokulanathanORCID}{0000-0002-7065-4400}
\newcommand{\ZainUlAbideenORCID}{0000-0002-8865-9402}
\newcommand{\RashidORCID}{0000-0001-5852-1296}

\definecolor{orcidlogocol}{HTML}{A6CE39}
\tikzset{orcidlogo/.pic={%
  \fill[orcidlogocol] svg{M256,128c0,70.7-57.3,128-128,128C57.3,256,0,198.7,0,128C0,57.3,57.3,0,128,0C198.7,0,256,57.3,256,128z};
  \fill[white] svg{M86.3,186.2H70.9V79.1h15.4v48.4V186.2z}
    svg{M108.9,79.1h41.6c39.6,0,57,28.3,57,53.6c0,27.5-21.5,53.6-56.8,53.6h-41.8V79.1z M124.3,172.4h24.5c34.9,0,42.9-26.5,42.9-39.7c0-21.5-13.7-39.7-43.7-39.7h-23.7V172.4z}
    svg{M88.7,56.8c0,5.5-4.5,10.1-10.1,10.1c-5.6,0-10.1-4.6-10.1-10.1c0-5.6,4.5-10.1,10.1-10.1C84.2,46.7,88.7,51.3,88.7,56.8z};
}}
\DeclareRobustCommand{\authororcid}[1]{%
  \begingroup\edef\orcidvalue{#1}%
  \ifx\orcidvalue\empty\else
    \hspace{0.08em}\textsuperscript{\href{https://orcid.org/#1}{%
      \resizebox{!}{1.65ex}{\tikz[x=1pt,y=-1pt]{\pic {orcidlogo};}}}}%
  \fi\endgroup}
\begin{document}
\bstctlcite{IEEEexample:BSTcontrol}
\title{Large Language Models for RTL Design: A Review of Generation, Verification, Evaluation, and Implementation}
\author{Hepziba~Susan\authororcid{\HepzibaSusanORCID},
Shivaranjani~G.~R.\authororcid{\ShivaranjaniGRORCID},
Malik~Imran\authororcid{\MalikImranORCID},
Sumathi~Gokulanathan\authororcid{\SumathiGokulanathanORCID},
Muhammad Rashid\authororcid{\RashidORCID},
Zain~Ul~Abideen\authororcid{\ZainUlAbideenORCID}%
\thanks{Hepziba Susan is with CentraleSupélec, Université Paris-Saclay, Gif-sur-Yvette, France (e-mail: \href{mailto:hepziba.susan@student-cs.fr}{\mbox{\nolinkurl{hepziba.susan@student-cs.fr}}}). She was previously with the School of Electronics Engineering, Vellore Institute of Technology (VIT), Vellore, Tamil Nadu, India.}%
\thanks{Shivaranjani G.~R. is with the School of Electronics Engineering, Vellore Institute of Technology, Chennai, Tamil Nadu, India (e-mail: \href{mailto:shivaranjani.gr2023@vitstudent.ac.in}{\mbox{\nolinkurl{shivaranjani.gr2023@vitstudent.ac.in}}}).}%
\thanks{Malik Imran is with the Department of Computer Engineering, College of Computing and Informatics, University of Sharjah, United Arab Emirates (e-mail: \href{mailto:mimran@sharjah.ac.ae}{\mbox{\nolinkurl{mimran@sharjah.ac.ae}}}).}%
\thanks{Sumathi Gokulanathan is with the School of Electronics Engineering, Vellore Institute of Technology, Vellore, Tamil Nadu, India (e-mail: \href{mailto:sumathi.g@vit.ac.in}{\mbox{\nolinkurl{sumathi.g@vit.ac.in}}}).}%
\thanks{Muhammad Rashid is a professor in the Computer and Network Engineering Department at Umm Al-Qura University, specializing in Embedded Systems, Hardware Security, and System-Level Design. (e-mail: \href{mailto:mfelahi@uqu.edu.sa}{\mbox{\nolinkurl{mfelahi@uqu.edu.sa}}}).}
\thanks{Zain Ul Abideen leads the Hardware Security and Cryptography Research Lab in the Department of Electrical and Computer Engineering, University of Idaho, Moscow, ID, USA (e-mail: \href{mailto:zabideen@uidaho.edu}{\mbox{\nolinkurl{zabideen@uidaho.edu}}}).}
}

\maketitle

\begin{abstract} 
Large language models (LLMs) have been explored for their application to register-transfer level (RTL) generation, debugging, verification, and optimization.  However, the rapid growth of this field has led to considerable variation in evaluation and reporting practices.  Consequently, interpreting and comparing published results remains challenging.  Existing reviews mainly focus on LLM applications in electronic design automation, model architectures, and RTL-generation techniques. 
However, they offer limited discussion of how to validate, evaluate, and interpret generated code. 
This paper fills this gap by providing a comprehensive review of LLM-assisted RTL design.  It examines generation methods together with verification, evaluation, implementation, benchmarking, and reproducibility considerations. To do this, we introduced a staged evaluation framework that checks whether generated RTL can be processed by design tools, behaves as specified, and meets hardware constraints such as area, timing, and power. Therefore, the novel point of this review is to connect generation methodologies with the verification and implementation evidence needed to interpret reported results. 
The analysis shows that RTL quality cannot be characterized by functional correctness, implementation quality, or hardware cost alone. 
Moreover, functionally accepted designs can still exhibit significantly different implementation outcomes.
The review then examines reported results from 24 representative designs, a nine LLM generators with comparison, together with FPGA and 65\,nm ASIC synthesis results. We also show a physical synthesis of a PID controller to see how the LLM-generated codes moved from RTL to GDS; the generated design used fewer FPGA lookup tables but more flip-flops and digital signal processing blocks, and when mapped to ASIC, the area was about 5.7 times that of the baseline design. Our paper identifies what studies should report to support fair comparisons and outlines priorities for hierarchical generation, verification-guided repair, and optimization under explicit hardware constraints.
\end{abstract}

\section{Introduction}\label{sec:intro}

Register-transfer level (RTL) design defines the state evolution, arithmetic behavior, interfaces, and cycle-accurate timing of a digital circuit. 
Therefore, an RTL generator must produce designs that implement the specified behavior, satisfy interface/protocol requirements, and remain functionally correct under simulation or formal verification~\cite{ras-2-2025}. 
Even a small error (such as an omitted enable condition, incorrect arithmetic handling, or additional latency cycle) may change circuit functionality despite successful compilation, elaboration, and synthesis. 
In addition to functional correctness, hardware implementations must also meet resource, timing, and power constraints on FPGA and ASIC platforms~\cite{ras-1-2023}. 
Consequently, evaluating automatically generated RTL has become a critical research challenge. 

Large language models (LLMs) are increasingly being applied for specification-to-RTL generation, debugging, verification, and design optimization~\cite{ras-3-2026}.
Early studies targetted specification-to-Verilog generation and conversational hardware-design assistance~\cite{thakur2023verigen,blocklove2023chipchat}.
Subsequent approaches improved design quality through domain-specific training and iterative refinement using simulator feedback~\cite{thakur2023autochip,liu2023chipnemo}. 
Recent frameworks assess the functional correctness of generated RTL alongside downstream implementation objectives.
For example, TuRTLe integrates functional validation with implementation-quality metrics~\cite{garcia2025turtle}, RealBench distinguishes simulation-based correctness from formal-equivalence outcomes~\cite{jin2025realbench}, and Fu \emph{et al.} incorporate post-synthesis measures (such as area, delay, and tool-generated warnings)~\cite{fu2026synthesisloop}. 
Assertion-generation and RTL-to-GDS benchmarks further extend the tasks assigned to LLM-based systems~\cite{wu2026assertllm2, deng2026fluxbench}.

In addition to academia, the growing interest in functional verification and implementation-aware evaluation is also evident in industry. 
In September 2026, Cadence announced specification-to-RTL generation and early power, performance, and area (PPA) optimization within ChipStack, while Synopsys announced agent workflows spanning verification and implementation~\cite{cadence2026rtlgen,synopsys2026autopilot}. 
These announcements highlight the commercial importance of AI-assisted hardware design. 

\begin{figure*}[t]
\centering
\begin{tikzpicture}[grade figure]

\node[grade box,fill=blue!7,text width=2.72cm,minimum height=1.22cm] (rtl) at (1.5,2.40)
  {\gradeicon{rtl}\textbf{RTL Development}\\Architecture and\\cycle-level behavior};

\node[grade box,fill=red!7,text width=2.72cm,minimum height=1.22cm] (syn) at (5.1,2.40)
  {\gradeicon{netlist}\textbf{Logic Synthesis}\\Optimize logic and\\map to library cells};

\node[grade box,fill=yellow!12,text width=2.72cm,minimum height=1.22cm] (place) at (8.7,2.40)
  {\gradeicon{placement}\textbf{Placement}\\Cell locations and\\placement constraints};

\node[grade box,fill=blue!7,text width=2.72cm,minimum height=1.22cm] (route) at (12.3,2.40)
  {\gradeicon{routing}\textbf{Routing}\\Wire assignment\\and timing closure};

\node[grade box,fill=green!7,text width=2.72cm,minimum height=1.22cm] (signoff) at (15.9,2.40)
  {\gradeicon{chip}\textbf{Signoff}\\Timing, layout, and\\electrical checks};

\foreach \a/\b in {rtl/syn,syn/place,place/route,route/signoff}
  \draw[grade arrow] (\a.east)--(\b.west);

\node[grade box,text width=2.72cm,minimum height=.88cm] (a1) at (1.5,.85)
  {RTL and explicit\\design intent};

\node[grade box,text width=2.72cm,minimum height=.88cm] (a2) at (5.1,.85)
  {Mapped netlist\\and QoR estimates};

\node[grade box,text width=2.72cm,minimum height=.88cm] (a3) at (8.7,.85)
  {Cell locations\\and congestion};

\node[grade box,text width=2.72cm,minimum height=.88cm] (a4) at (12.3,.85)
  {Routed geometry\\and parasitics};

\node[grade box,text width=2.72cm,minimum height=.88cm] (a5) at (15.9,.85)
  {Layout database\\and check reports};

\foreach \a/\b in {rtl/a1,syn/a2,place/a3,route/a4,signoff/a5}
  \draw[grade arrow] (\a.south)--(\b.north);

\draw[grade feedback]
  (signoff.east)--(17.65,2.4)--(17.65,-.25)--(-.25,-.25)--(-.25,2.4)--(rtl.west);

\node[
  grade note,
  fill=white,
  inner xsep=5pt,
  text=gradePurple
] at (8.7,-.24)
{Constraint violations and validation failures can require upstream revision};

\end{tikzpicture}

\caption{Representative hardware-design flow from RTL development to signoff, showing the principal implementation stages and the design artifacts produced at each stage. 
Design intent, including interfaces, clocking, reset behavior, and required functionality, is progressively transformed under timing, power, area, and technology constraints. 
Validation and implementation evidence accumulates throughout the flow, while failures or unsatisfied constraints may trigger upstream revision. 
This perspective highlights the need for a unified framework that relates RTL-generation methods to the verification, implementation, and reporting evidence required to interpret reported results.}

\label{fig:rtl-gdsii-workflow}

\end{figure*}
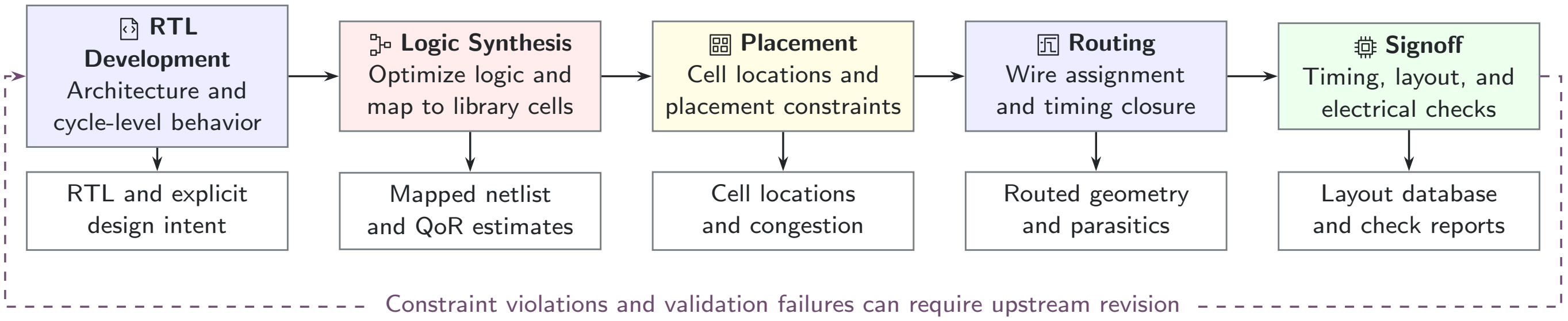

The recent developments of AI-assisted hardware design, both in academia and industry, highlight the need for systematic evaluation across the digital design flow, as illustrated in Fig.~\ref{fig:rtl-gdsii-workflow}.
From RTL development to logic synthesis, placement, routing, and signoff, both the intended behavior and implementation constraints require explicit validation. 
For generated RTL, the central questions are whether the design satisfies the required behavior and whether it meets timing, power, area, and technology constraints. 
Implementation quality must be assessed through hardware-aware stages such as synthesis, placement, routing, and timing analysis. 
As shown by the feedback loop in Fig.~\ref{fig:rtl-gdsii-workflow}, failures or constraints may trigger iterative refinement and redesign of earlier stages~\cite{wu2021machine}.

\begin{figure}[t]
\centering
\begin{tikzpicture}[grade figure]
\node[grade box,fill=blue!6,text width=7.92cm,minimum height=.72cm] at (4.10,5.40)
  {\gradeicon{waveform}\textbf{Required behavior: 8-bit accumulator}\\On a rising edge, hold \texttt{q} when \texttt{reset=0} and \texttt{en=0}};
\node[grade box,align=left,text width=4.91cm,minimum height=1.35cm] (candidate) at (2.595,3.95)
  {\gradeicon{rtl}\textbf{Candidate with enable omitted}\\[2pt]
   \texttt{always @(posedge clk)}\\
   \texttt{\phantom{aa}if (reset) q <= 8'd0;}\\
   \texttt{\phantom{aa}else q <= q + din;}};
\node[grade box,fill=orange!9,text width=2.25cm,minimum height=1.35cm] (accepted) at (6.91,3.95)
  {\gradeicon{netlist}\textbf{Legal RTL}\\Can compile, elaborate,\\and synthesize};
\draw[grade arrow] (candidate.east)--(accepted.west);
\node[grade box,fill=orange!5,text width=7.92cm,minimum height=.90cm] (witness) at (4.10,2.20)
  {\textbf{Counterexample at one rising edge}\\
   \texttt{reset=0, en=0, q=7, din=3}\\
   Required next \texttt{q}: \textbf{7}\qquad Candidate next \texttt{q}: \textcolor{gradeOrange}{\textbf{10}}};
\draw[grade arrow] (candidate.south)--(2.595,2.98)--(4.10,2.98)--(witness.north);
\node[grade note] at (4.10,1.40) {Separate checks support separate claims};
\node[grade box,fill=blue!6,text width=2.34cm,minimum height=1.25cm] at (1.30,.60)
  {\gradeicon{hierarchy}\textbf{Structure}\\Ports / hierarchy};
\node[grade box,fill=green!6,text width=2.34cm,minimum height=1.25cm] at (4.10,.60)
  {\gradeicon{waveform}\textbf{Behavior}\\Tests / formal checks};
\node[grade box,fill=yellow!12,text width=2.34cm,minimum height=1.25cm] at (6.90,.60)
  {\gradeicon{chip}\textbf{PPA}\\Target / constraints};
\end{tikzpicture}
\caption{Illustrative example demonstrating that successful compilation and synthesis do not guarantee functional correctness. The omitted enable condition motivates evaluation across multiple stages of the hardware design flow.}
\label{fig:intro_motivation}
\end{figure}
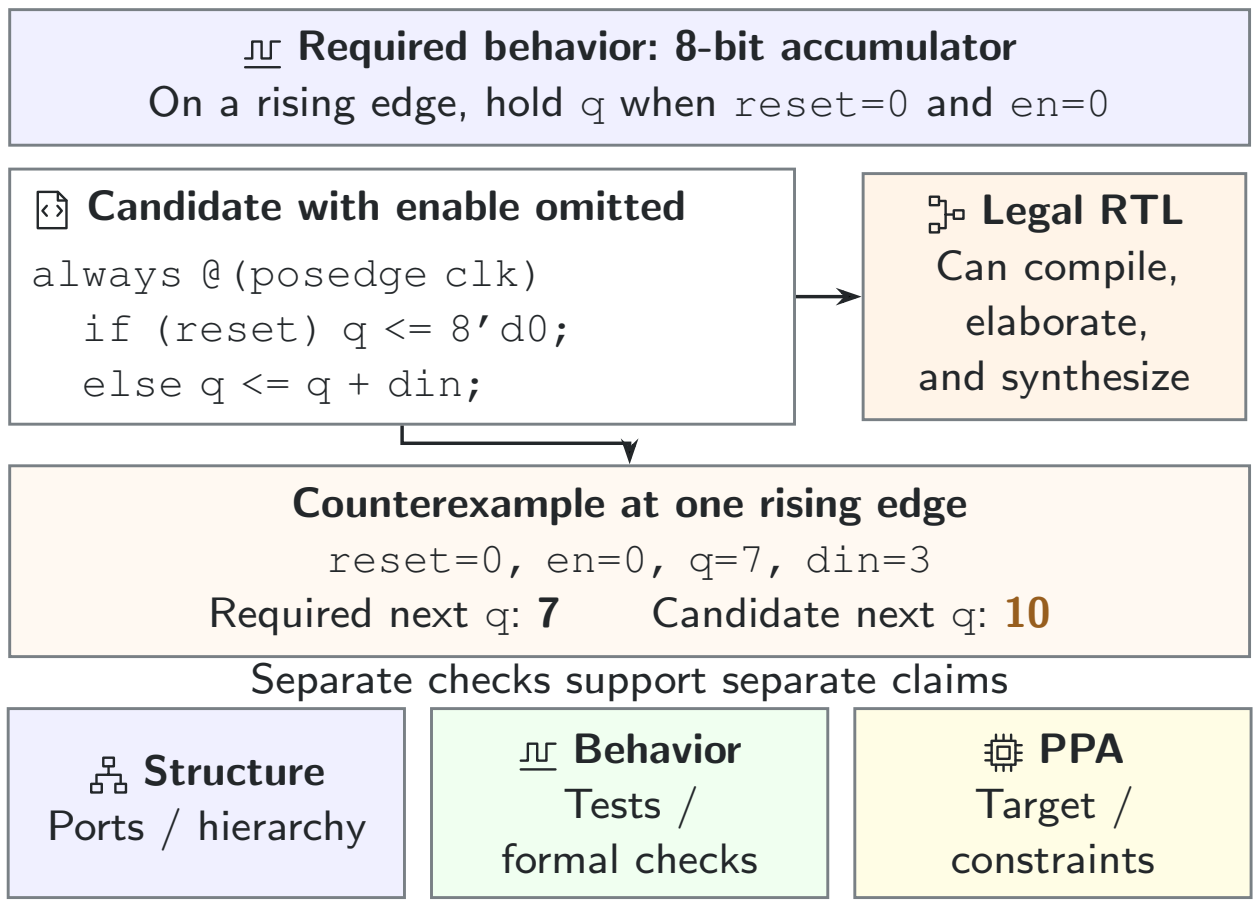

Fig.~\ref{fig:rtl-gdsii-workflow} highlights the stages at which validation is performed during the hardware design process. 
Complementing this process view, Fig.~\ref{fig:intro_motivation} illustrates the different claims established by structural, behavioral, and implementation-level checks.
This distinction is important because successful synthesis does not necessarily guarantee functional correctness.
In Figure~\ref{fig:intro_motivation}, the accumulator with the omitted enable condition is legal RTL and can compile, elaborate, and synthesize successfully. 
However, the counterexample shows that the design violates the required hold behavior when \texttt{reset=0} and \texttt{en=0}. 
It implies that interface checking and compilation can confirm structural consistency and syntactic correctness; they cannot detect this type of error. 
Therefore, simulation or formal verification must be used to establish whether the required behavior is satisfied.
Even after functional acceptance, FPGA and ASIC implementation results answer different questions regarding resource utilization, timing closure, and power consumption. 
Consequently, structural validity, behavioral correctness, and implementation quality represent distinct design aspects that must be evaluated throughout the design flow.

These distinctions are particularly relevant in the context of LLM-assisted RTL design. 
Recent work has demonstrated promising capabilities for RTL generation, verification, repair, and optimization~\cite{ras-3-2026, ras-sur-1}. 
However, the field still lacks widely accepted criteria for interpreting and comparing reported results.
Existing studies employ different specifications, datasets, benchmarks, verification strategies, feedback mechanisms, and implementation metrics. 
Consequently, it is often unclear what a reported success rate or quality metric actually demonstrates about the generated design.
As a result, understanding the strengths, limitations, and validity of reported outcomes has become increasingly important.

Several reviews have examined LLM-assisted hardware design from perspectives such as electronic design automation (EDA) applications, model adaptation, generation methodologies, and benchmark-based evaluation~\cite{pan2025edasurvey,he2025edamirage,ravindran2026criticalrtl}.
Together, these studies establish the broader research landscape and document the rapid progress of the field. 
However, less attention has been given to how specification requirements, validation evidence, and implementation outcomes should be interpreted collectively when assessing generated designs. Consequently, structural acceptance, behavioral correctness, and implementation quality are often reported as separate outcomes, even though they support different claims regarding design quality. Similarly, limited emphasis has been placed on the conditions required for meaningful comparison across benchmarks, verification methodologies, implementation metrics, and reporting practices. 
These limitations motivate a review that focuses not only on generation approaches, but also on the interpretation of validation and implementation evidence throughout the RTL design flow.

To address these limitations, this review examines LLM-assisted RTL design from a hardware-design perspective. 
Specifically, it focuses on how generation methodologies relate to the validation and implementation evidence. 
Existing reviews primarily emphasize application domains, model capabilities, benchmark scores, and methodological trends. 
In contrast, this article examines how specification requirements, validation evidence, and implementation outcomes collectively shape the interpretation of reported results.
The central novelty of the review is therefore the integration of generation, verification, evaluation, and implementation considerations within a unified assessment framework. 
This perspective directly addresses an important gap in the literature, where structural acceptance, behavioral correctness, and implementation quality are often reported independently. 

The review makes the following contributions: 

\begin{itemize}[leftmargin=*,nosep]

\item It provides a comprehensive analysis of the methodological dimensions of LLM-assisted RTL design, including specification inputs, training and adaptation strategies, architectural planning, feedback-guided generation, benchmarking practices, and reproducibility considerations (\textbf{Section~\ref{sec:classification}}).

\item Building on these methodological dimensions, it introduces a staged framework for evaluating generated RTL across the hardware design flow and distinguishes interface validation, compilation, elaboration, behavioral verification, and implementation assessment. A clocked-accumulator example is used to illustrate the evidence established at each stage (\textbf{Section~\ref{sec:flow}}).

\item To support consistent interpretation of evaluation outcomes, it defines a hardware-oriented evaluation framework that connects generation methodologies with the validation evidence and implementation conditions required to justify performance claims, together with the metrics used to measure validation outcomes and end-to-end success (\textbf{Sections~\ref{sec:flow} and~\ref{sec:metrics}}).

\item Using the defined evaluation framework, it critically analyzes benchmark results, evaluation methodologies, reported metrics, FPGA and ASIC implementation outcomes, and a PID-controller case study, enabling meaningful comparison across studies and evaluation settings (\textbf{Sections~\ref{sec:results}, \ref{pid}, and~\ref{sec:comparison}}).

\item Based on these analyses, it examines the limitations of current evaluation practices, provides guidance for interpreting reported RTL-generation results, and outlines future research directions for improving the reliability, reproducibility, evaluation, and practical deployment of AI-assisted RTL design systems (\textbf{Sections~\ref{sec:discussion} and~\ref{sec:future}}).

\end{itemize}

The review shows that structural validity, functional correctness, and implementation quality are complementary rather than interchangeable measures of design quality. 
It further shows that differences in benchmark objectives, verification evidence, acceptance criteria, and implementation conditions can substantially affect the interpretation of reported results. 
By providing a unified framework for relating generation outcomes to validation and implementation evidence, the review enables more rigorous comparison of published work. 
In short, it provides a foundation for more transparent and hardware-relevant evaluation of AI-assisted RTL design systems.  

The rest of this article is organized as follows: 
Section~\ref{sec:background} sets the stage by providing an appropriate background on hardware design and evaluation concepts.  
Section~\ref{sec:classification} reviews the methodological dimensions of RTL-generation systems. 
It examines factors such as specification inputs, adaptation strategies, feedback mechanisms, and reproducibility considerations. 
Section~\ref{sec:flow} presents a staged framework for evaluating generated designs across the RTL design flow. 
Section~\ref{sec:metrics} then defines the associated metrics for measuring validation outcomes and end-to-end success.
Section~\ref{sec:results} analyzes benchmark results together with reported FPGA and ASIC implementation outcomes. 
Section~\ref{pid} presents a PID-controller case study linking functional correctness and implementation quality.
Section~\ref{sec:comparison} places the review in the context of existing benchmarks, evaluation methodologies, and review articles. 
Section~\ref{sec:discussion} discusses the interpretation of reported results and the limitations of current evaluation practices. 
Section~\ref{sec:future} identifies key research directions for advancing AI-assisted RTL design. 
Finally, Section~\ref{sec:conclusion} summarizes the main findings and contributions of the review.
\section{Background}\label{sec:background}

\begin{figure*}[t]
\centering

\begin{tikzpicture}[grade figure]

\draw[grade arrow,line width=.9pt] (0,2.50)--(17.40,2.50);

\foreach \x in {1.80,4.10,6.40,8.70,11.00,13.30,15.60}
  \fill[gradeBlue] (\x,2.50) circle (2.4pt);

\foreach \x in {1.80,6.40,11.00,15.60}
  \draw[gradeRule,line width=.6pt] (\x,2.58)--(\x,3.32);

\foreach \x in {4.10,8.70,13.30}
  \draw[gradeRule,line width=.6pt] (\x,2.42)--(\x,1.68);


\node[
    grade box,
    fill=blue!6,
    text width=3.24cm,
    minimum height=1.60cm
] at (1.80,4.02)
{
\gradeicon{waveform}
\textbf{Circuit simulation}\\
SPICE report: numerical\\
circuit analysis
};

\node[
    grade box,
    fill=blue!6,
    text width=3.24cm,
    minimum height=1.60cm
] at (4.10,.98)
{
\gradeicon{rtl}
\textbf{HDL standardization}\\
VHDL language standard\\
approved by IEEE
};

\node[
    grade box,
    fill=blue!6,
    text width=3.24cm,
    minimum height=1.60cm
] at (6.40,4.02)
{
\gradeicon{netlist}
\textbf{Logic synthesis}\\
SIS combines sequential\\
and logic optimization
};

\node[
    grade box,
    fill=green!7,
    text width=3.24cm,
    minimum height=1.60cm
] at (8.70,.98)
{
\gradeicon{placement}
\textbf{ML-assisted EDA}\\
Neural models identify\\
lithography hotspots
};

\node[
    grade box,
    fill=orange!9,
    text width=3.24cm,
    minimum height=1.60cm
] at (11.00,4.02)
{
\gradeicon{attention}
\textbf{Transformer}\\
Attention-based\\
sequence modeling
};

\node[
    grade box,
    fill=orange!9,
    text width=3.24cm,
    minimum height=1.60cm
] at (13.30,.98)
{
\gradeicon{rtl}
\textbf{RTL generation}\\
ChipGPT and VerilogEval;\\
feedback in AutoChip
};

\node[
    grade box,
    fill=orange!9,
    text width=3.24cm,
    minimum height=1.60cm
] at (15.60,4.02)
{
\gradeicon{checks}
\textbf{RTL refinement}\\
Guidance and structured\\
intermediate forms
};


\foreach \x/\date in {
1.80/1973,
6.40/1992,
11.00/2017,
15.60/{2024--2025}
}
\node[
    grade title,
    fill=white,
    inner sep=2pt,
    text=gradeBlue
] at (\x,2.95) {\date};

\foreach \x/\date in {
4.10/1987,
8.70/2009,
13.30/2023
}
\node[
    grade title,
    fill=white,
    inner sep=2pt,
    text=gradeBlue
] at (\x,2.05) {\date};

\end{tikzpicture}

\caption{Selected milestones in the evolution of hardware-design automation, from numerical circuit analysis to language-guided RTL generation. The timeline highlights representative developments including circuit simulation~\cite{nagel1973spice}, HDL standardization~\cite{ieee10761987}, logic synthesis~\cite{sentovich1992sis}, machine-learning-assisted EDA~\cite{ding2009hotspot}, the Transformer architecture~\cite{vaswani2017attention}, LLM-based RTL generation and evaluation~\cite{chang2023chipgpt,Mingjie2023,thakur2023autochip}, and guided or structured RTL-refinement workflows~\cite{Pei2024BetterV,roy2025veritas,akyash2025rtlpp}. Milestones are illustrative rather than exhaustive, and spacing is not proportional to elapsed time.}

\label{fig:eda_llm_timeline}

\end{figure*}
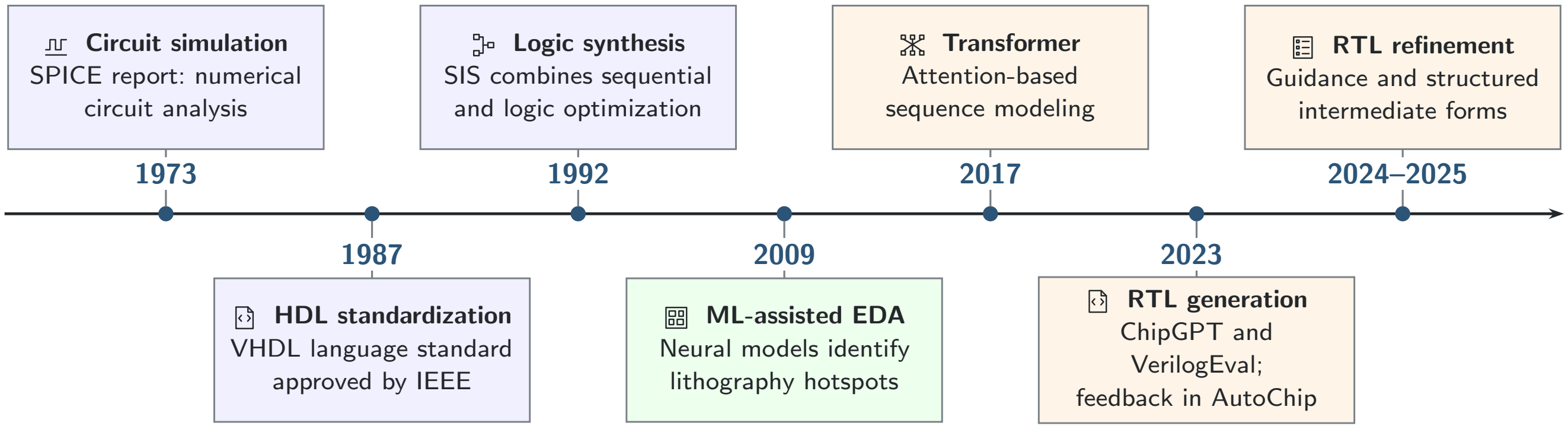

The introduction showed that LLM-assisted RTL design lies at the intersection of digital design methodology, hardware verification, and machine-learning-based automation. 
Recent advances in language models have made automatic hardware description language (HDL) generation increasingly feasible. 
However, evaluating such systems requires more than determining whether they can produce syntactically correct code.
Consequently, assessing LLM-generated RTL demands expertise in both electronic design automation (EDA) and AI-driven design automation.
LLM-based design tools build on decades of advances in circuit simulation, HDLs, logic synthesis, IP reuse, high-level synthesis (HLS), and learning-assisted EDA, as shown in Figure~\ref{fig:eda_llm_timeline}. 

Recent RTL-generation frameworks extend the design-automation foundations of Fig.~\ref{fig:eda_llm_timeline} by integrating domain-specific data, retrieval mechanisms, simulation, formal verification, and synthesis feedback to iteratively refine implementations.
Despite these advances, LLMs complement rather than replace the underlying design and verification processes in automatic RTL generation.  
To establish this perspective, the remainder of this section provides the necessary background needed for the subsequent analysis in this article.

Section~\ref{rtl} begins by providing foundations of RTL semantics, design intent, and the implementation flow. 
This foundation knowledge is extended in Section~\ref{methods} that places LLM-assisted RTL generation within the broader context of established design methodologies.  
Subsequently, Section~\ref{hdl} examines the evolution of hardware-oriented language models and the associated techniques to improve RTL generation. 
Finally, Section~\ref{bench} discusses benchmarks and evaluation evidence for the assessment of generated RTL.  

\subsection{RTL Behavior and Design-Flow Fundamentals}
\label{rtl}

The HDL standards define how declarations, expressions, and processes describe a digital circuit~\cite{ieee18002023}. 
In synchronous RTL, registers update at clock edges, while combinational logic determines outputs and next-state values. 
Multiple processes are used to describe hardware that operates concurrently. 
Although RTL resembles a programming language, its constructs describe hardware rather than software execution.
For example, a loop may expand into replicated logic during synthesis or be used to control stimulus generation in a testbench. 

Beyond these language constructs, hardware behavior also depends on details that may be omitted from a short functional summary. 
These include signedness, arithmetic width, truncation, reset values, enable priority, latency, throughput, and the handling of simultaneous requests. 
For a protocol block, the specification must define legal transaction sequences and behavior under backpressure. 
Similarly, arithmetic specifications must define scaling, rounding, saturation, and cycle alignment beyond the mathematical operation itself.

Once an RTL description is written, it passes through several stages of analysis and implementation. 
Compilation checks syntax, declarations, types, and other language rules. 
Elaboration resolves hierarchy and connectivity, while synthesis maps RTL to a constrained target-library netlist.
Physical implementation adds placement, clock distribution, and routing. 
As the design progresses, timing and power estimates depend on both the implementation stage and the underlying assumptions.
Consequently, reports produced at different stages are not directly interchangeable.

Because RTL ultimately describes hardware, coding choices can affect both the inferred circuit and its simulated behavior. 
For example, incomplete combinational descriptions can infer latches or create simulation-synthesis mismatches.
Similarly, blocking assignments in clocked processes can introduce ordering and race problems, although their presence alone does not imply a latch. 
An incomplete \texttt{case} statement may also be intentional when a default or don't-care behavior is part of the specification. 
Therefore, an automated check must consider the process type, assignment coverage, and intended behavior before classifying such constructs as errors.

\subsection{RTL Development Methodologies} \label{methods} 
Understanding RTL semantics and design flow provides the foundation for several design methodologies. 
Traditional approaches include manual RTL development, IP reuse, and high-level synthesis (HLS). 
IP reuse shifts effort to component configuration, integration, and verification.
HLS automates the conversion of algorithmic descriptions into RTL through scheduling and resource allocation~\cite{nane2016hls}.
Instead of writing RTL directly, designers specify directives, interfaces, constraints, and source-level transformations.
Unlike traditional methods, LLM-assisted RTL generation often starts from incomplete natural-language specifications.

Table~\ref{tab:design-method-comparison} compares manual RTL development, IP reuse, HLS, and LLM-assisted generation in terms of their inputs, design decisions, and verification requirements. 
The figure highlights that these RTL development methodologies operate at different levels of abstraction, ranging from manually written RTL to algorithmic descriptions and natural-language specifications. 
Consequently, they provide different levels of control over architecture, interfaces, and implementation details. 
Nevertheless, all approaches require architectural decisions, validation, and implementation assessment.

\begin{table*}[h!]
\centering
\caption{Inputs, resulting descriptions, verification focus, and implementation feedback across RTL-development methods.}
\label{tab:design-method-comparison}
\renewcommand{\arraystretch}{1.45}
\small
\begin{tabularx}{\textwidth}{|p{2cm}|X|X|X|X|}
\hline
\textbf{Comparison} &
\textbf{Manual RTL} &
\textbf{IP Composition} &
\textbf{High-Level Synthesis} &
\textbf{LLM-Assisted RTL} \\
\hline

\textbf{Engineer input}
&
Behavior and architecture encoded directly in HDL
&
IP blocks, parameters, wrappers, and connections
&
Algorithm, interfaces, directives, and constraints
&
Description, interfaces, examples, and tool feedback
\\
\hline

\textbf{Resulting description}
&
Cycle-level RTL written by the designer
&
Configured RTL or netlists with integration logic
&
Scheduled control and datapath RTL
&
Candidate RTL with intermediate representations
\\
\hline

\textbf{Verification focus}
&
RTL against required cycle-level behavior
&
Block assumptions, configuration, and integration
&
Algorithm-to-RTL consistency, interfaces, and timing
&
Candidate RTL against requirements and checkers
\\
\hline

\textbf{Implementation feedback}
&
Revise RTL or architecture using timing and area
&
Adjust configuration, integration, or IP selection
&
Tune source code, scheduling, directives, or interfaces
&
Use tool results to revise or select RTL and revalidate
\\
\hline

\end{tabularx}
\end{table*}

The table also emphasizes that these methodologies are complementary rather than mutually exclusive. 
In practice, they are frequently combined within the same project. 
For example, an LLM-generated wrapper may connect a hand-written controller to an HLS-generated datapath or an existing IP block. 
LLMs can further support design productivity by explaining interfaces, suggesting HLS transformations, or generating initial RTL implementations. 
Regardless of how the RTL is produced, correctness and quality must be established through the flow described in Section~\ref{rtl}.

\subsection{LLMs for RTL Generation and Hardware Design} \label{hdl} 
Among contemporary RTL-development methodologies, language-model-based approaches have attracted growing research interest. 
Unlike traditional automation methods that rely on predefined transformations, LLMs generate design artifacts from learned representations and user-provided context. 
Understanding these models and their adaptation strategies is therefore important for interpreting reported results. 

Transformer-based language models learn conditional distributions over sequences of tokens~\cite{vaswani2017attention}. 
Models trained on large software repositories have strong source-code generation capabilities~\cite{li2023starcoder,nijkamp2022codegen,roziere2023code}. 
Hardware-oriented adaptation improves performance on HDL syntax, design idioms, and specification-to-implementation mappings. 
Representative examples include VeriGen, ChipGPT, and Chip-Chat, which explore RTL adaptation and conversational hardware-design assistance~\cite{thakur2023verigen,chang2023chipgpt,blocklove2023chipchat}.

AutoChip introduces simulation feedback into iterative HDL generation~\cite{thakur2023autochip}, while ChipNeMo investigates domain adaptation for broader chip-design tasks~\cite{liu2023chipnemo}. Subsequent methods incorporate additional forms of refinement. 
BetterV applies discriminative guidance during generation~\cite{Pei2024BetterV}. OriGen combines code augmentation with self-reflection~\cite{Fan2025}. CodeV generates instruction-tuning datasets from multi-level Verilog summaries and corresponding implementations~\cite{CodeV2024}. RTLRewriter targets RTL optimization~\cite{yao2024rtlrewriter}, whereas MAGE organizes generation and debugging through a multi-agent workflow~\cite{zhao2024mage}. 
These systems differ in their training data, adaptation strategies, feedback mechanisms, and generation workflows. 
Consequently, rigorous evaluation is required to identify the factors responsible for reported performance improvements.

\subsection{Benchmarks and Evaluation Evidence} \label{bench} 
The diversity of generation methodologies, as discussed in Section~\ref{methods} and Section~\ref{hdl}, motivates the need for systematic evaluation. 
Benchmarks define the tasks, inputs, reference implementations, verification environments, and acceptance criteria used to compare generated designs. 
Small educational circuits enable inexpensive and reproducible evaluation, whereas larger designs offer greater realism at the cost of more complex specifications and verification.

VerilogEval evaluates generated RTL using reference-based simulation tasks~\cite{Mingjie2023}. 
RTLLM extends this evaluation by incorporating synthesis-derived implementation metrics such as area and timing~\cite{lu2023rtllm}. 
More recent benchmarks consider broader design tasks, hierarchical systems, formal verification, optimization, and tool-assisted workflows. 
As a result, benchmark outcomes must be interpreted in the context of the evidence they provide. 

Table~\ref{tab:assumption-map} maps common claims about generated RTL to the checks needed to justify them. 
Tool acceptance and simulation establish language compliance and observed behavior, whereas formal verification provides stronger evidence of functional correctness. 
Implementation analysis further evaluates quality of results (QoR), including area, timing, power, and resource utilization under specific technologies and design constraints. 
Accordingly, a reported success metric or QoR result should be interpreted in the context of the validation and implementation evidence that supports it.

\begin{table*}[h!]
\centering
\caption{Evidence requirements for RTL-generation claims. Each row identifies the supporting evidence and its scope. Language validity, functional evidence, and implementation quality support distinct, complementary claims.}
\label{tab:assumption-map}
\renewcommand{\arraystretch}{1.25}
\setlength{\tabcolsep}{4pt}
\small

\begin{tabular}{|p{2.8cm}|p{7.0cm}|p{6.6cm}|}
\hline
\textbf{Claim} &
\textbf{Required evidence} &
\textbf{Open questions} \\
\hline

\textbf{Language validity}
&
Compiler/parser result; language version and flags; diagnostic logs
&
Complete hierarchy, intended behavior, or synthesizability
\\
\hline

\textbf{Structural validity}
&
Hierarchy, interfaces, and resolved parameters; checks for missing or incomplete modules
&
Correct behavior for all legal input sequences or implementation quality
\\
\hline

\textbf{Functional validity}
&
Tests, stimuli, and coverage; or formal properties, assumptions, proof scope, and results
&
Behavior beyond the test/proof scope; physical feasibility or favorable PPA tradeoffs
\\
\hline

\textbf{Implementation feasibility}
&
Synthesis/implementation results and status; target, constraints, and tool versions
&
Behavioral correctness or superiority to a baseline under different constraints
\\
\hline

\textbf{Comparative QoR}
&
Matched baseline, target, constraints, and status; PPA methodology and run policy
&
Generalization across targets or workloads; area reduction alone does not establish superiority
\\
\hline

\end{tabular}

\end{table*}

The validity of that evidence also depends on how completely the design requirements are specified. 
A reference implementation is valuable but does not automatically constitute a complete specification. 
Reset behavior, legal input assumptions, parameter configurations, and latency requirements must also be defined. 
A generated implementation may be equivalent under one set of assumptions while differing under another. 
Meaningful evaluation therefore requires explicit documentation of both the expected behavior and the associated evidence.
\section{Methodological Dimensions of RTL Generation}
\label{sec:classification}

The background section established that RTL-generation quality depends on the broader hardware design flow, not just the language model.
This implies that generated RTL must be evaluated through the hardware design flow, using verification and implementation results to assess different aspects/factors of design quality.
Consequently, the performance of an RTL-generation system depends not only on the underlying LLM but also on the methodology used to build and evaluate it. 
Key factors include the training data, specification format, model-adaptation strategy, inference-time feedback, verification process, and evaluation methodology.
These choices affect both the generated RTL and the evidence used to evaluate it. 
Therefore, a fair comparison of published results requires examining the complete generation pipeline rather than the language model alone. 

\begin{figure*}[t]
\centering

\begin{tikzpicture}[grade figure]


\node[
    grade box,
    fill=gray!12,
    text width=15.8cm,
    minimum height=1.0cm,
    align=center,
    font=\bfseries
] (root) at (8.77,7.55)
{LLM-Based RTL Generation Systems: Four Complementary Dimensions};


\foreach \x in {2.05,6.53,11.01,15.49}{
    \draw[
        gradeRule,
        line width=.8pt,
        -{Latex[length=2.4mm]}
    ]
    (root.south) -- (\x,6.63);
}


\node[
    grade box,
    fill=blue!9,
    text width=3.75cm,
    minimum width=3.95cm,
    minimum height=0.9cm,
    align=center
] at (2.05,6.10)
{\textbf{Training Data Sources and Quality}};

\node[
    grade box,
    fill=orange!10,
    text width=3.75cm,
    minimum width=3.95cm,
    minimum height=0.9cm,
    align=center
] at (6.53,6.10)
{\textbf{Specifications and Prompt Context}};

\node[
    grade box,
    fill=green!9,
    text width=3.75cm,
    minimum width=3.95cm,
    minimum height=0.9cm,
    align=center
] at (11.01,6.10)
{\textbf{Model Adaptation and Inference-Time Guidance}};

\node[
    grade box,
    fill=yellow!13,
    text width=3.75cm,
    minimum width=3.95cm,
    minimum height=0.9cm,
    align=center
] at (15.49,6.10)
{\textbf{Public Releases and Reproducibility}};


\tikzset{
RTLBox/.style={
    grade box,
    text width=3.70cm,
    minimum width=3.95cm,
    minimum height=1.25cm,
    align=center
}
}


\node[RTLBox] at (2.05,4.95)
{\textbf{Public HDL Sources}\\Repositories and licensed IP};

\node[RTLBox] at (2.05,3.50)
{\textbf{Benchmark-Derived Data}\\Specifications and reference RTL};

\node[RTLBox] at (2.05,2.05)
{\textbf{Synthetic Data}\\Generated RTL and text};

\node[RTLBox] at (2.05,0.60)
{\textbf{Data Checks}\\Filtering and leakage checks};


\node[RTLBox] at (6.53,4.95)
{\textbf{Natural-Language Intent}\\Free-form descriptions};

\node[RTLBox] at (6.53,3.50)
{\textbf{Structured Specifications}\\Ports and protocol templates};

\node[RTLBox] at (6.53,2.05)
{\textbf{Retrieved Context}\\Design examples and context};

\node[RTLBox] at (6.53,0.60)
{\textbf{Intermediate Representations}\\Graphs and pseudocode};


\node[RTLBox] at (11.01,4.95)
{\textbf{Fixed-Weight Prompting}\\Zero-shot or few-shot};

\node[RTLBox] at (11.01,3.50)
{\textbf{Weight Adaptation}\\Full Fine-Tuning or PEFT};

\node[RTLBox] at (11.01,2.05)
{\textbf{Inference-Time Feedback}\\Repair, search, and selection};

\node[RTLBox] at (11.01,0.60)
{\textbf{Workflow Coordination}\\Tool use and coordination};


\node[RTLBox] at (15.49,4.95)
{\textbf{Data and Benchmarks}\\Inputs, references, and splits};

\node[RTLBox] at (15.49,3.50)
{\textbf{Models and Access}\\Weights or versioned APIs};

\node[RTLBox] at (15.49,2.05)
{\textbf{Generation Procedure}\\Prompts, settings, and code};

\node[RTLBox] at (15.49,0.60)
{\textbf{Validation Environment}\\Tests, tools, and constraints};

\end{tikzpicture}

\caption{A framework for characterizing and comparing LLM-based RTL-generation systems. The four dimensions represent key methodological choices involving data provenance, specification and contextual information, adaptation and generation-control mechanisms, and reproducibility and reporting practices. Categories within a dimension are not mutually exclusive, and a single system may combine multiple techniques.}

\label{fig:rtl_llm_classification}

\end{figure*}
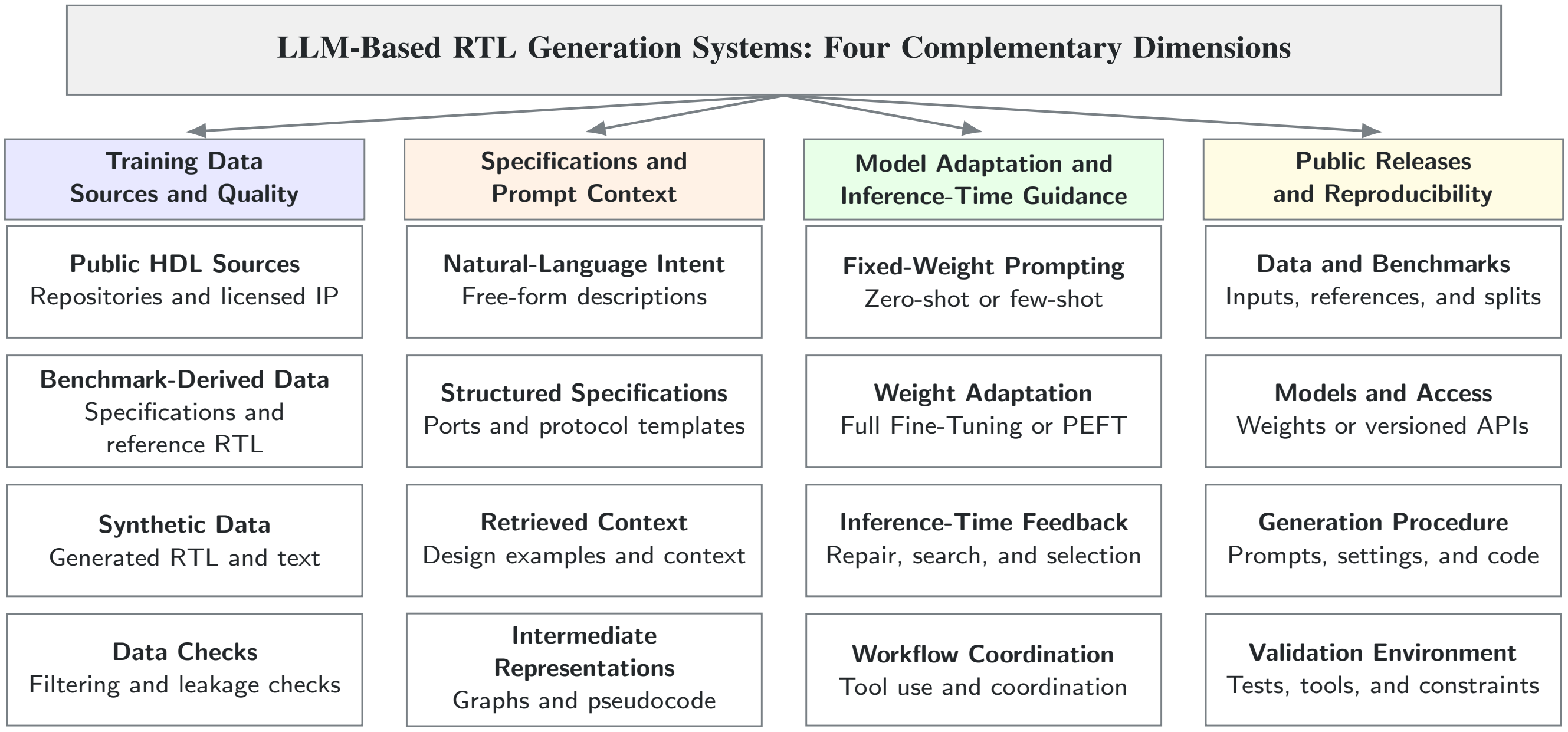

Figure~\ref{fig:rtl_llm_classification} summarizes the main methodological choices involved in building an RTL-generation system. 
The four dimensions describe where the system obtains its design knowledge, how design requirements are represented, how the model is adapted during generation, and how experiments are documented. 
These dimensions are complementary rather than exclusive. 
It implies that a single system can combine techniques from multiple categories. 
For example, a framework may use domain-specific training data, retrieve relevant design, fine-tune the underlying model, and employ compiler-guided repair during generation.

The remainder of this section analyzes these methodological dimensions. 
Section~\ref{training} examines how training-data sources and quality influence model knowledge and generalization.
Building on this foundation, Section~\ref{context} discusses the specifications, context, and retrieval mechanisms available during generation.
Section~\ref{adaptation} reviews model adaptation and inference-time guidance techniques, including weight adaptation, feedback-driven generation, tool integration, and agent orchestration. These methods link RTL generation with verification and implementation workflows. 
Finally, Section~\ref{public} addresses public releases and reproducibility.

\subsection{Training Data Sources and Quality}
\label{training}

The quality of training data strongly influences the design knowledge available to an RTL-generation system. 
As illustrated in Fig.~\ref{fig:rtl_llm_classification}, training datasets are commonly constructed from public HDL sources, benchmark-derived data, synthetic data, and data-quality checks. A dataset may combine several of these sources rather than depending on a single type.

Public HDL sources may include standalone modules, complete repositories, textbook examples, and open-source hardware projects. 
Standalone modules provide examples of HDL syntax and local design patterns. 
In contrast, complete repositories extend this context by including interfaces, hierarchy, constraints, build scripts, and testbenches. 
Such information enables a model to learn interaction between components of a larger hardware system.

Benchmark-derived data are created from established evaluation tasks and reference implementations. 
Although description—RTL pairs support specification-driven generation, it is effective only when the description accurately captures the intended behavior of the corresponding implementation.
The usefulness of these datasets depends on the quality of both the specifications and the associated reference RTL.

Complementing public and benchmark-derived data, synthetic data are often used to increase coverage of specific design constructs, corner cases, or rare RTL patterns. However, their value depends on how correctness is established. 
Data generated by one language model and accepted by another may preserve the same errors. 
Compilation detects some syntax issues but does not verify functional behavior. 
Stronger acceptance criteria include reference models, simulation results, formal verification, or rule-based construction methods. 
Dataset reports should clearly describe these checks and indicate whether rejected examples are retained for repair-oriented training.

Data checks and quality-control procedures are equally important. 
Deduplication removes repeated examples and prevent overlap between the training and evaluation datasets.
Filtering malformed or nonsynthesizable RTL can improve dataset consistency. 
However, aggressive filtering may exclude complex hierarchical designs and important dependencies. 
Training-test separation requires more than random file splitting because the same design may appear in different forms across datasets.
Repository-level or design-family-level partitioning often provides a more reliable measure of generalization.


These considerations extend beyond dataset collection to the design of evaluation resources and reporting practices. 
OpenLLM-RTL illustrates how training datasets and evaluation benchmarks can be developed together. The framework extends RTLCoder-Data and introduces RTLLM~2.0 and AssertEval~\cite{liu2024openllmrtl}. It distinguishes instruction--RTL examples from verification-filtered samples, highlighting that the number of training pairs alone does not indicate how many generated designs were functionally validated.

\subsection{Specifications and Prompt Context}
\label{context}

The prompt defines the task presented to a model. A name such as ``UART'' or ``PID controller'' describes a family of implementations, without fixing the interface, arithmetic, or timing requirements. A usable specification must identify the interface, legal inputs, state evolution, timing, and parameter configuration. Where the intended behavior is underspecified, different plausible outputs cannot be fairly classified solely by agreement with one hidden implementation.

Structured prompts make omissions easier to identify. A useful template separates the module declaration, clock and reset behavior, cycle-level operation, arithmetic rules, protocol requirements, and implementation constraints. CodeV uses multilevel descriptions in training-data construction: existing RTL is summarized at several abstraction levels to form description--RTL examples~\cite{CodeV2024}. Hierarchical generation similarly divides a design into submodules, but the interfaces between those submodules must be defined before independently generated parts can be composed.

Retrieval-augmented generation supplies examples or documentation at inference time. Retrieved material can establish local conventions and provide relevant APIs or module interfaces, without changing the model weights. ChipNeMo studies retrieval and domain adaptation for chip-design applications~\cite{liu2023chipnemo}. Retrieval quality should be evaluated separately from generation quality. A retrieved RTL example may use a different reset convention, language standard, or protocol revision; irrelevant context can make an otherwise clear task ambiguous.

Intermediate representations provide another way to constrain the task. An abstract syntax tree, dependency graph, state-transition table, or typed expression can expose structure that is implicit in tokenized RTL. A deterministic translation from a restricted representation may remove some classes of syntax error. The guarantee is conditional, however: the representation must itself encode the required behavior, and the translator must preserve it. A correct translation of an incorrect state machine remains an incorrect circuit.
Retrieved context is not limited to text. Some methods (multimodal methods) additionally incorporate waveforms, diagrams, and other visual artifacts that provide information unavailable in prose descriptions.

Several methods make these intermediate design descriptions explicit. RTL++ includes textual descriptions of control-flow and data-flow graphs in its data-generation approach~\cite{akyash2025rtlpp}. Abstractions-of-Thought uses a training-free inference procedure that moves through pattern classification, structured representations, and pseudocode~\cite{delorenzo2025aot}. Veritas instead uses an adapted language model to produce conjunctive normal form and translates that representation to Verilog deterministically~\cite{roy2025veritas}. The generated Boolean representation must still be checked against the specification. Evaluation of these methods therefore needs to test both the intermediate design and its translation to RTL.


\subsection{Model Adaptation and Inference-Time Guidance} \label{adaptation} 

Model adaptation describes how an RTL-generation system improves generation beyond the base pretrained model. 
As shown in Fig.~\ref{fig:rtl_llm_classification}, these methods can be grouped into four categories: 
model adaptation, inference-time feedback, workflow coordination, and tool orchestration. 
A framework may combine several of these mechanisms within a single generation pipeline.

Model adaptation modifies the model or its training procedure. 
Supervised fine-tuning adapts a pretrained model to HDL tasks using specification--RTL examples and repair patterns~\cite{thakur2023verigen}. 
Parameter-efficient methods update few parameters, whereas domain-adaptive pretraining further trains the model on domain-specific data~\cite{liu2023chipnemo}. RTLCoder focuses on HDL-oriented training and synthesizability-aware evaluation, while VeriSeek investigates code-structure-guided reinforcement learning~\cite{Shang2025,VeriSeek2025}. 
These adaptation choices affect training cost, data requirements, and deployment complexity. 
However, they do not by themselves guarantee implementation quality.
In contrast, zero-shot prompting leaves model weights unchanged and provides task information through prompts. 
Comparisons should control for task definitions, generation budgets, and verification procedures while clearly identifying the pretrained and adapted models.

Adaptation can also occur during deployment. Alpha-RTL introduces test-time training through its TTT-RTL procedure, which updates the generation policy for a specific design using executable EDA feedback~\cite{zhou2026alphartl}. Unlike prompt refinement, which supplies additional information to a fixed model, test-time training modifies the policy itself. Regardless of the adaptation strategy, compliance with the hardware specification must ultimately be verified for the generated RTL.

Inference-time feedback improves generation without modifying model weights. 
Compiler diagnostics, simulator outputs, formal counterexamples, and implementation reports can all be used to refine candidate RTL. 
AutoChip demonstrates iterative improvement using simulator diagnostics~\cite{thakur2023autochip}, while OriGen incorporates self-reflection into its generation workflow~\cite{Fan2025}. Different forms of feedback reveal different classes of design errors. Syntax diagnostics identify language-level mistakes, simulation mismatches expose incorrect behavior for specific inputs, formal counterexamples identify violations under stated assumptions, and implementation reports reveal timing or resource constraints. 
Consequently, results after multiple repair iterations reflect the complete generation-and-revision system rather than the initial generator alone.

Guidance mechanisms can further influence generation without updating model weights. BetterV, for example, employs a discriminator to guide Verilog generation~\cite{Pei2024BetterV}. Such mechanisms are useful only when the guidance objective correlates with meaningful hardware properties. Functional correctness must therefore be established before claims regarding area, timing, or power improvement can be interpreted. 

Workflow coordination organizes generation activities across multiple components. Multi-agent systems assign tasks such as planning, RTL generation, test generation, and debugging to specialized roles~\cite{zhao2024mage}. Although this organization can improve workflow management, role separation does not guarantee independent reasoning because multiple agents may share the same underlying model and reproduce similar errors. FormalRTL combines a multi-agent workflow with executable software reference models and formal equivalence checking~\cite{li2026formalrtl}, thereby providing an explicit behavioral specification for verification. Comparisons should therefore account for the information available to each agent, total model calls, runtime cost, and final acceptance criteria.

Tool orchestration introduces another level of control. 
A framework may generate scripts, configure EDA tools, collect reports, or coordinate design-flow execution without directly generating RTL. 
ChatEDA studies autonomous interaction with EDA tools~\cite{wu2023chateda}. Such systems should be evaluated not only using final design metrics but also with respect to command correctness, constraint preservation, robustness of tool execution, and recovery from failures. Improvements in tool-flow automation and improvements in RTL generation represent distinct contributions and should therefore be assessed separately. 
Table~\ref{tab:method_comparison} summarizes representative approaches spanning model adaptation, inference-time feedback, workflow coordination, and EDA-tool orchestration without treating different tasks as a common-benchmark ranking.

\begin{table*}[h!]
\centering
\footnotesize
\renewcommand{\arraystretch}{1.12}

\caption{Representative methods and the design information or feedback they use. These are methodological distinctions, not a common-benchmark ranking.}
\label{tab:method_comparison}

\begin{tabular}{|
>{\raggedright\arraybackslash}p{2cm}|
>{\raggedright\arraybackslash}p{3.5cm}|
>{\raggedright\arraybackslash}p{4.4cm}|
>{\raggedright\arraybackslash}p{5.5cm}|
}
\hline

\textbf{Method} &
\textbf{Main task} &
\textbf{Training or generation procedure} &
\textbf{Comparison criteria} \\
\hline

VeriGen~\cite{thakur2023verigen}
&
Verilog generation
&
HDL-domain adaptation of a pretrained LLM
&
Task inputs, training overlap, and functional acceptance
\\
\hline

AutoChip~\cite{thakur2023autochip}
&
HDL generation and repair
&
Iterative generation using simulator diagnostics
&
Initial versus repaired success; simulation coverage and attempt cost
\\
\hline

ChipNeMo~\cite{liu2023chipnemo}
&
Chip-design assistance
&
Domain adaptation and retrieval for design-related tasks
&
Whether the evaluated task is RTL generation, assistance, or tool scripting
\\
\hline

CodeV~\cite{CodeV2024}
&
Description-to-Verilog generation
&
Fine-tuning on descriptions derived from RTL at several abstraction levels
&
Description fidelity and independence of training and evaluation designs
\\
\hline

OriGen~\cite{Fan2025}
&
RTL generation and repair
&
Code-to-code augmentation and self-reflection
&
Training contribution versus feedback-assisted improvement
\\
\hline

MAGE~\cite{zhao2024mage}
&
RTL generation and debugging
&
Separate agent roles for generation and debugging
&
Total calls, diagnostic information, and final functional checks
\\
\hline

FormalRTL~\cite{li2026formalrtl}
&
Reference-guided RTL generation
&
Tool-integrated agents and formal equivalence to an executable reference
&
Reference assumptions and the scope of each completed proof
\\
\hline

Alpha-RTL~\cite{zhou2026alphartl}
&
Existing RTL optimization
&
Per-design policy adaptation using EDA feedback
&
Preserved behavior, adaptation cost, and synthesis-stage PPA
\\
\hline

\end{tabular}

\end{table*}

\subsection{Public Releases and Reproducibility}
\label{public}

The reproducibility of an RTL-generation study depends on the availability and documentation of multiple components rather than a single artifact. 
As summarized in the \emph{Reproducibility and Reporting} dimension of Fig.~\ref{fig:rtl_llm_classification}, reproducibility records should cover four areas: data and benchmarks, models and access, generation records, and validation environments. The absence of any one component can limit the ability to verify reported results or compare them with other approaches.

Data and benchmarks should document the evaluation tasks, reference designs, dataset versions, train--test splits, and access conditions. 
Models and access records should identify the exact checkpoint, API version, model provider, and applicable usage restrictions. 
Generation records should capture the prompt sequence, decoding configuration, generated responses, candidate-selection procedure, and any feedback-driven revisions. 
Validation environments should document tool versions, testbenches, properties, implementation constraints, assumptions, and generated reports. 

Table~\ref{tab:reproducibility_checklist} further provides a reproducibility checklist for the design files and records involved in an RTL-generation workflow. For each component, availability, version information, licensing conditions, and access requirements should be documented separately. For example, a project may release benchmark tasks while relying on a hosted proprietary model, publish evaluation scripts without generation logs, or provide model weights without the original training data. These release choices affect which aspects of a study can be independently reproduced.

\begin{table*}[h!]
\centering
\footnotesize
\renewcommand{\arraystretch}{1.15}

\newcommand{\itemcol}{2.7cm}
\newcommand{\infocol}{13.7cm}

\caption{Reproducibility checklist for RTL-generation studies. Availability, version, license, and access conditions should be documented separately for each component. Access to a model or dataset alone does not make the complete evaluation reproducible.}
\label{tab:reproducibility_checklist}

\begin{tabular}{|
>{\raggedright\arraybackslash}p{\itemcol}|
>{\raggedright\arraybackslash}p{\infocol}|
}
\hline

\textbf{Item} &
\textbf{What to report}
\\
\hline

\textbf{Data and Benchmarks}
&
Sources, licenses, preprocessing and filtering, benchmarks, train--test splits, and contamination-control procedures.
\\
\hline

\textbf{Models and Access}
&
Model weights or checkpoints, API model identifiers, version numbers, provider information, and access restrictions.
\\
\hline

\textbf{Generation Records}
&
Prompts, decoding parameters, retry policies, retrieved context, candidate-selection criteria, and generation-control code.
\\
\hline

\textbf{Validation Files}
&
Reference RTL, testbenches, formal properties, assumptions, coverage criteria, and pass/fail conditions.
\\
\hline

\textbf{Implementation Setup}
&
EDA tool versions, target device or technology library, implementation constraints, activity assumptions, and run scripts.
\\
\hline

\textbf{Outputs and Logs}
&
Generated RTL, attempt-level results, failures, runtime information, verification logs, and QoR reports.
\\
\hline

\end{tabular}

\end{table*}

Different reproducibility claims should also be distinguished. Recalculating published summaries from stored outcomes tests the reporting and aggregation procedure. Rerunning validation tests a stored RTL candidate against released verification artifacts. Regenerating the candidate evaluates the complete generation pipeline, including the model, prompts, and acceptance criteria. The released artifacts should therefore identify which of these operations they support. This distinction is particularly important for hosted models whose behavior, version, or availability may change over time.

In summary, the effectiveness of an RTL-generation system depends on the complete generation pipeline rather than the language model alone. Training data, specifications, adaptation methods, feedback mechanisms, and reproducibility practices all contribute to the final outcome. Examining these dimensions helps explain differences between reported results and enables more meaningful comparisons of RTL-generation approaches. Their impact on benchmarks, validation, and implementation outcomes is examined in the following sections.

\section{A Staged Framework for RTL Evaluation}
\label{sec:flow} 

Section~\ref{sec:classification} showed that RTL-generation systems differ in their training data, specification context, model-adaptation strategies, inference-time feedback mechanisms, and reproducibility practices. Because these methodological choices affect both generated RTL and the evidence used to assess it, a consistent evaluation procedure is required to enable meaningful comparison across systems.  This section therefore presents a staged evaluation flow that links RTL generation to validation, implementation analysis, and reproducible reporting. 

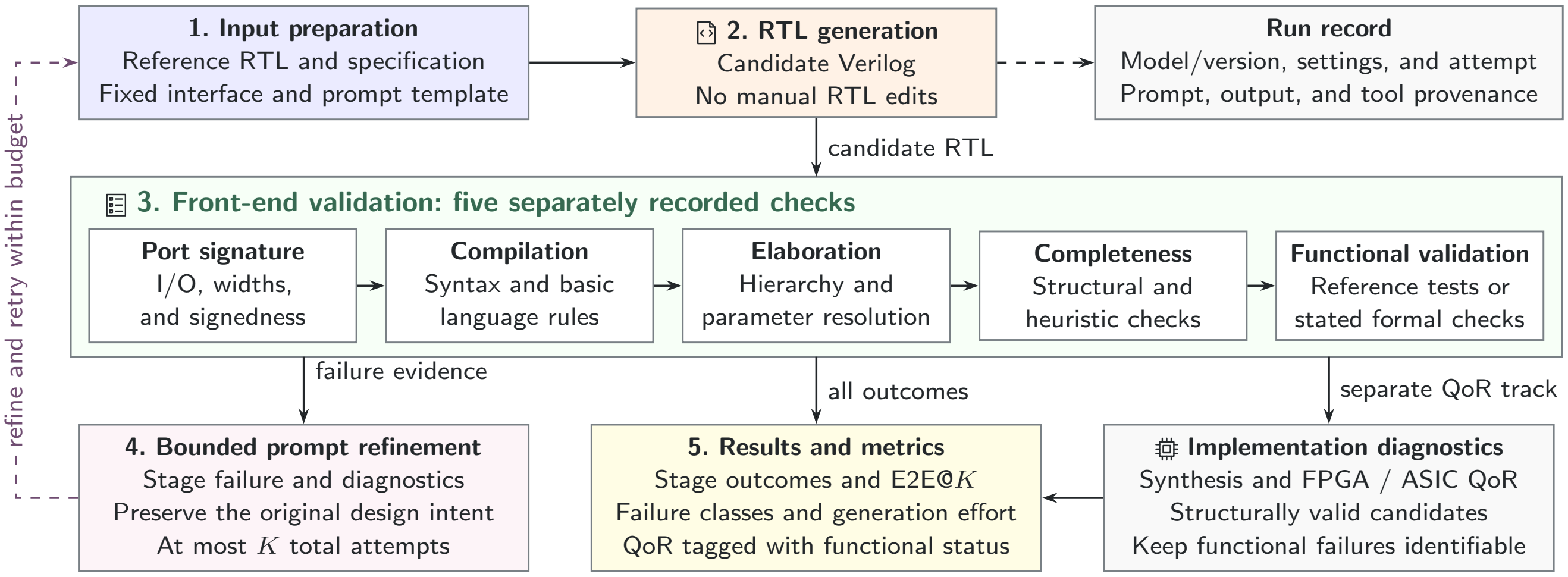
\begin{figure*}[h!]
\centering
\begin{tikzpicture}[grade figure]
\node[grade box,fill=blue!8,text width=4.72cm,minimum height=1.18cm] (prep) at (3.35,8.15)
  {\textbf{1. Input preparation}\\Reference RTL and specification\\Fixed interface and prompt template};
\node[grade box,fill=orange!10,text width=3.72cm,minimum height=1.18cm] (gen) at (9.05,8.15)
  {\gradeicon{rtl}\textbf{2. RTL generation}\\Candidate Verilog\\No manual RTL edits};
\node[grade box,fill=gray!5,text width=4.92cm,minimum height=1.18cm] (record) at (14.75,8.15)
  {\textbf{Run record}\\Model/version, settings, and attempt\\Prompt, output, and tool provenance};
\draw[grade arrow] (prep.east)--(gen.west);
\draw[grade arrow,dashed] (gen.east)--(record.west);
\draw[grade panel,fill=green!3] (.76,4.88) rectangle (17.34,6.88);
\node[grade title,anchor=west,text=gradeGreen] at (1.0,6.58)
  {\gradeicon{checks}3. Front-end validation: five separately recorded checks};
\node[grade box,text width=2.69cm,minimum height=1.14cm] (pps) at (2.45,5.67)
  {\textbf{Port signature}\\I/O, widths,\\and signedness};
\node[grade box,text width=2.69cm,minimum height=1.14cm] (compile) at (5.75,5.67)
  {\textbf{Compilation}\\Syntax and basic\\language rules};
\node[grade box,text width=2.69cm,minimum height=1.14cm] (elab) at (9.05,5.67)
  {\textbf{Elaboration}\\Hierarchy and\\parameter resolution};
\node[grade box,text width=2.69cm,minimum height=1.14cm] (complete) at (12.35,5.67)
  {\textbf{Completeness}\\Structural and\\heuristic checks};
\node[grade box,text width=2.69cm,minimum height=1.14cm] (functional) at (15.65,5.67)
  {\textbf{Functional validation}\\Reference tests or\\stated formal checks};
\draw[grade arrow] (gen.south)--(9.05,6.88)
  node[midway,right,grade note]{candidate RTL};
\foreach \a/\b in {pps/compile,compile/elab,elab/complete,complete/functional}
  \draw[grade arrow] (\a.east)--(\b.west);
\node[grade box,fill=magenta!5,text width=4.72cm,minimum height=1.40cm] (repair) at (3.35,3.31)
  {\textbf{4. Bounded prompt refinement}\\Stage failure and diagnostics\\Preserve the original design intent\\At most $K$ total attempts};
\node[grade box,fill=yellow!12,text width=4.72cm,minimum height=1.40cm] (metrics) at (9.05,3.31)
  {\textbf{5. Results and metrics}\\Stage outcomes and E2E@$K$\\Failure classes and generation effort\\QoR tagged with functional status};
\node[grade box,fill=gray!5,text width=4.72cm,minimum height=1.40cm] (synth) at (14.75,3.31)
  {\gradeicon{chip}\textbf{Implementation diagnostics}\\Synthesis and FPGA / ASIC QoR\\Structurally valid candidates\\Keep functional failures identifiable};
\draw[grade arrow] (3.35,4.88)--(repair.north)
  node[midway,above right,grade note]{failure evidence};
\draw[grade arrow] (9.05,4.88)--(metrics.north)
  node[midway,right,grade note]{all outcomes};
\draw[grade arrow] (14.75,4.88)--(synth.north)
  node[midway,right,grade note]{separate QoR track};
\draw[grade arrow] (synth.west)--(metrics.east);
\draw[grade feedback] (repair.west)--(.15,3.31)--(.15,8.15)--(prep.west);
\node[grade note,text=gradePurple,rotate=90,fill=white,inner sep=2pt] at (.15,5.73)
  {refine and retry within budget};
\end{tikzpicture}

\caption{Staged evaluation framework for LLM-generated RTL. The flow links generation with validation, implementation analysis, and reproducible reporting while distinguishing the evidence provided by interface, compilation, elaboration, completeness, functional, and implementation-level assessments.}
\label{fig:flow}
\end{figure*}

Figure~\ref{fig:flow} summarizes the evaluation framework. Section~\ref{input} defines task specifications and prompt construction, while Section~\ref{clock} uses a clocked-accumulator example to distinguish behavioral correctness from structural acceptance and implementation quality. Section~\ref{candidate} describes candidate generation and bounded refinement. Section~\ref{frontend} then presents front-end validation, including interface, compilation, elaboration, completeness, and functional checks. Section~\ref{synthesis} examines synthesis and implementation analysis, and Section~\ref{error} defines the records needed for traceability and reproducible reporting. Together, these stages provide a structured path from specification to implementation.

\subsection{Input Preparation}
\label{input}
As shown in Figure~\ref{fig:flow}, evaluation starts with input preparation.  
Each task should have a versioned specification and a named reference configuration. The specification fixes the top-level interface, clock and reset behavior, arithmetic widths and rounding rules, legal transactions, and required latency or throughput. Parameters and compile-time defines must be resolved or their supported ranges stated. The reference RTL, dependencies, testbench, formal properties, and constraints should use the same configuration.  
A structured prompt can then be defined from these requirements. The initial prompt should contain the same task information for all models in a comparison. Tool-specific wrappers may differ, but their effects should be documented. A model with access to a reference implementation, additional examples, or a longer context has additional design information compared with one given only a behavioral description.

\subsection{Worked Example: A Clocked Accumulator}
\label{clock}

To illustrate the distinctions among structural validity, functional correctness, and implementation quality, consider an 8-bit accumulator with inputs \texttt{clk}, \texttt{reset}, \texttt{en}, and \texttt{din[7:0]}, and output \texttt{q[7:0]}. The specification requires a synchronous active-high reset, reset priority over enable, unsigned modulo-256 arithmetic, and an output that reflects the updated state immediately after each rising clock edge. The transition relation is
\[
q_{t+1}=\begin{cases}
0, & \mathrm{reset}_t=1,\\
(q_t+\mathrm{din}_t)\bmod 256, & \mathrm{reset}_t=0,\ \mathrm{en}_t=1,\\
q_t, & \text{otherwise}.
\end{cases}
\]

The omitted-enable implementation in Fig.~\ref{fig:intro_motivation} violates the hold condition in this transition relation. Other incorrect implementations can share the same port declaration. One can give enable priority over reset, clear the state when enable is low, or add an extra output register. Each can compile, elaborate, and synthesize. Port and language checks therefore cannot establish the transition relation. A simulation test that exercises reset only while enable is low will also miss the priority error. A checker must include simultaneous reset and enable, hold cycles, and wraparound, or prove the relation under explicitly stated assumptions.

Arithmetic requirements need equal care. For this modulo accumulator, changing only the interpretation of the same 8-bit addition from signed to unsigned does not change the low eight result bits. Signedness becomes observable when the required operation includes widening, comparison, saturation, or signed output interpretation. A benchmark should test the specified behavior rather than penalize an internal representation that is externally equivalent.

The example separates behavioral correctness from hardware cost. Two RTL descriptions can implement the same state updates while using different operators or intermediate registers. Synthesis may remove redundant logic, and the target technology may favor one implementation. Functional checks establish the required state updates; synthesis and implementation reports quantify their hardware cost.

\subsection{Candidate Generation and Refinement}
\label{candidate}

The preceding stages define how candidate RTL is generated, validated, and analyzed. 
To ensure that these outcomes can be reproduced, interpreted, and compared consistently, the evaluation process must also maintain complete records. 
For each model and task, the complete input and output of every attempt should be retained. 
Record the model identifier, access date for hosted models, decoding parameters, token limits, and any retrieval context. 
Generated RTL should be stored before wrappers or tool adapters are added so that the evaluated RTL can be traced directly to the original model response. 

Reproducibility also requires a clearly defined revision policy. 
The case-study protocol permits bounded prompt refinement without manual RTL editing. 
For the notation in Section~\ref{sec:metrics}, $K$ denotes the total number of candidate attempts, including the initial attempt. 
Thus, $K=3$ permits at most two revisions after the first output. 
This convention forms the basis of the metrics defined in Section~\ref{sec:metrics}, and the corresponding experiment logs should document the budget used for each reported result. 
By contrast, three revisions after an initial output would permit four total attempts. 

To preserve a fair comparison, each revision should maintain the original task definition. Clarifying a reset convention that was accidentally omitted differs from modifying the required behavior to match a candidate design. The former identifies a specification defect and should be recorded accordingly, whereas the latter changes the task itself. Similarly, when a human selects the next prompt based on intermediate diagnostics, the evaluation measures a human-assisted workflow rather than an autonomous generation system. Consequently, a fixed attempt budget alone does not equalize the additional information introduced through human-selected prompts or diagnostic feedback.

\subsection{Front-End Validation}
\label{frontend}

Once a candidate has been generated, the next step is to determine what claims can be supported by the available evidence. Front-end validation therefore separates common failure modes and establishes the level of confidence that can be assigned to a generated design.
Five checks separate common failure locations:
\begin{enumerate}[leftmargin=*,nosep]
\item \textbf{Port and interface check.} Confirm the top-module name, port directions and widths, parameter configuration, and structural interface conformance. Temporal interface behavior is checked during functional validation. Header parseability alone is weaker than interface conformance.
\item \textbf{Compilation.} Compile in the declared language mode and record errors and relevant warnings. SystemVerilog accepted by a permissive tool does not satisfy a task that requires Verilog-2001.
\item \textbf{Elaboration.} Resolve hierarchy, parameters, generate constructs, and bindings. Distinguish a missing definition from a connection or parameter error.
\item \textbf{Module completeness.} Identify placeholders, missing required behavior, undriven outputs, and incomplete integration. Static heuristics are useful diagnostics, but they do not prove completeness.
\item \textbf{Functional validation.} Compare the candidate with the specified behavior using simulation, formal properties, equivalence checking, or a documented combination. State the method and its result for each candidate.
\end{enumerate}

The acronym FE is retained in the case-study metrics because it originally denotes functional equivalence. In the general protocol, a functional-validation pass must be qualified by the evidence used. A simulation pass is not a formal equivalence proof. A formal timeout, unsupported construct, or inconclusive result is not a proof of inequivalence, and should be recorded separately from a counterexample.

For sequential equivalence, the report should identify reset assumptions, initial-state treatment, clocking, legal-input constraints, and any state or latency correspondence. The resulting proof applies to the stated circuit configuration and assumptions. Reference correctness, physical timing, and resistance to side-channel attacks require their own checks.

Generated verification checks also need evaluation. AssertLLM2 measures assertion syntax, formal provability, coverage, and detection of mutated design errors~\cite{wu2026assertllm2}. An assertion can be provable yet omit the behavior most likely to fail. Structured testbench generation similarly seeks to reduce false passes by constructing checks systematically~\cite{huang2026stg}. These methods motivate reporting what errors a checker detects, rather than counting compilation of the checker as verification success.

\subsection{Synthesis and Implementation}
\label{synthesis}

After functional validation has established what a design does, synthesis and implementation analysis assess how efficiently that behavior can be realized in hardware.
Two candidate sets are useful. The \emph{validated set} contains candidates that pass the required functional checks and can support controlled quality-of-results (QoR) comparisons. The \emph{diagnostic set} contains other candidates that can be passed to synthesis to investigate structural effects. Diagnostic results may explain what a tool inferred, but should not be presented as superior implementations of the target function.

For FPGA evaluation, report the exact part, package, speed grade, tool version, synthesis mode, timing constraints, and whether the run is out of context or includes top-level I/O placement. Resource reports should separate lookup tables (LUTs), flip-flops, memories, and digital signal processing (DSP) blocks. LUT count alone is not a complete area measure when one implementation maps arithmetic to DSPs and another maps it to general logic.

For ASIC evaluation, identify the standard-cell library, process--voltage--temperature corner, timing and electrical constraints, synthesis or physical-design stage, and power-analysis method. Dynamic power requires activity assumptions. Pre-layout estimates should not be compared with routed results without qualification. A positive setup slack demonstrates satisfaction of the analyzed setup constraint, not completion of all signoff checks.

\subsection{Error Records and Run Identification}
\label{error}
After validation and implementation analysis, the remaining requirement is traceability. 
Consequently, every reported result should connect a task identifier, model attempt, RTL hash, validation outcome, and implementation run. The first failing stage is useful for summarizing an ordered pipeline, while detailed logs may contain several distinct issues. A parser should preserve the original tool diagnostic alongside any normalized category.
The released evaluation framework should identify the experiments that it can reproduce. Small example tests can check the framework installation, and stored aggregate results can test reporting calculations. Reproducing a reported design result additionally requires the original response, reference configuration, verification logs, and implementation reports. 

\section{Evaluation Metrics}\label{sec:metrics} 

The previous sections established the key methodological dimensions of RTL generation and the corresponding evaluation flow.
Consequently, this section defines the metrics used to assess generated RTL at different stages of the flow. 
Section~\ref{outcomes} introduces per-attempt outcomes and stage-passage measures, while Section~\ref{yields} defines conditional yields and end-to-end success rates. 
Section~\ref{adaptive} distinguishes adaptive refinement from sampling-based evaluation and introduces effort measures. 
Section~\ref{failure} classifies failure modes across the evaluation pipeline, and Section~\ref{Qor} defines synthesis-eligibility and QoR metrics. 

\subsection{Per-Attempt Outcomes and Stage Indicators}
\label{outcomes}
Following the staged evaluation flow of Section~\ref{sec:flow}, we first define the outcome of an individual generated candidate at each validation stage. These outcomes form the basis for the aggregate metrics introduced in the remainder of this section.
Let $\mathcal{D}$ be a benchmark suite with $N$ tasks. For task $i$ and attempt $a$, let $b_{i,j}^{(a)}$ denote the pass indicator for check $j$, where $j=1,\ldots,5$ corresponds to interface, compilation, elaboration, completeness, and functional validation. Define the cumulative stage indicator
\[
u_{i,j}^{(a)}=\prod_{\ell=1}^{j}b_{i,\ell}^{(a)}.
\]
Thus $u_{i,j}^{(a)}=1$ only when that same candidate passes all checks through stage $j$. A check not reached because of an earlier failure is not a separately observed failure; it is recorded as not run. For the product above, an unexecuted or unavailable check contributes zero to the pass indicator only as a counting convention; its stored status remains not run or unresolved. The cumulative indicator therefore remains zero. This convention makes the stage counts nonincreasing without inventing outcomes for unexecuted checks.

For the first attempt, the cumulative stage rates are
\[
R_j@1=\frac{1}{N}\sum_{i=1}^{N}u_{i,j}^{(1)}.
\]
Under this sequential convention, PPS, CR, ER, MC, and FE correspond to \(R_1,\ldots,R_5\), respectively. 
Each rate reflects cumulative progress through the evaluation flow and therefore requires passage through all preceding stages. 
If the checks are evaluated independently, the resulting marginal rates should be reported separately, and ratios between them should not be interpreted as stage-to-stage yields.
The cumulative stage indicators defined above serve as the foundation for the yield and success metrics introduced in the following subsections.

\subsection{Stage Yields and End-to-End Success}
\label{yields}
Using the cumulative stage indicators defined in the previous subsection, we next define metrics for stage-to-stage yields and end-to-end success across tasks.
The yield from stage $j-1$ to stage $j$ is
\[
Y_j@1=\frac{\sum_i u_{i,j}^{(1)}}{\sum_i u_{i,j-1}^{(1)}},\qquad j=2,\ldots,5,
\]
provided the denominator is nonzero. When no candidate reaches a stage, the yield is undefined and should be reported as not applicable with a zero reach count. Replacing the denominator by one avoids a numerical exception but incorrectly presents an unobserved yield as zero.

End-to-end first-attempt success is
\[
\mathrm{E2E}@1=\frac{1}{N}\sum_i u_{i,5}^{(1)}.
\]
This metric records passage through all five checks, using the declared simulation or formal-verification procedure at the final stage. It does not, by itself, include implementation or physical signoff. Conditional yields indicate where candidates are lost; the end-to-end rate indicates how often a candidate passes all five front-end checks.

With a budget of $K$ total attempts, define
\[
v_{i,j}(K)=\max_{1\leq a\leq K}u_{i,j}^{(a)},\qquad
\mathrm{E2E}@K=\frac{1}{N}\sum_i v_{i,5}(K).
\]
If a task terminates before exhausting the budget, unused attempt slots contribute no additional pass indicators and remain marked as not attempted. 
The actual number of generated candidates should therefore be reported separately from the permitted budget. 
A successful outcome must correspond to a single candidate. 
Therefore, the best result from each stage should not be taken from different attempts. 
Within a budget of $K$ attempts, cumulative stage rates are computed as \[ R_j@K=\frac{1}{N}\sum_i v_{i,j}(K). \] 
The corresponding conditional yields are then obtained from the adjacent cumulative stage counts. 
These metrics summarize stage reach across tasks within the allotted attempt budget.

\subsection{Refinement Strategies and Effort Metrics}
\label{adaptive}

The interpretation of multi-attempt success metrics depends on how additional attempts are generated. 
This subsection therefore distinguishes adaptive refinement from sampling-based evaluation and introduces effort-related measures. 
The notation $\mathrm{E2E}@K$ denotes success within an adaptive refinement budget. 
This differs from a sampling-based pass@$k$ estimate, which is computed from multiple candidates generated under a fixed prompt.
Feedback can change the candidate distribution and provide information unavailable at the first attempt. 
Studies should therefore clearly state how additional candidates were generated, whether through independent sampling, diagnostic revision, human selection, or automated search.
Both approaches provide different insights. 
First-attempt results characterize the initial generator under fixed conditions, whereas adaptive results capture the performance of the complete refinement process. 
Reporting them separately avoids attributing the benefits of feedback, search, or human intervention entirely to the base model. 
Repeated runs are also needed to assess generation variability, as a single refinement sequence per task does not provide a reliable estimate of that variability.

\subsection{Effort Metrics and Unsolved Tasks}
In addition to success rates, evaluation should account for the effort required to obtain successful solutions. 
We therefore define effort metrics and discuss how they should be interpreted in the presence of unsolved tasks.
Let $A_i=\min\{a:u_{i,5}^{(a)}=1\}$ be the first successful attempt, taking $A_i=\infty$ when no attempt succeeds, and let $\mathcal{S}_K=\{i:A_i\leq K\}$. The mean number of revisions among solved tasks is
\[
\mathrm{ETS}@K=\frac{1}{|\mathcal{S}_K|}\sum_{i\in\mathcal{S}_K}(A_i-1).
\]
If $t_i$ is elapsed time from the first request to the first accepted candidate, time to first pass is
\[
\mathrm{TTFP}@K=\frac{1}{|\mathcal{S}_K|}\sum_{i\in\mathcal{S}_K}t_i.
\]
Both metrics are undefined when no task is solved and should therefore be interpreted together with the number of unsolved tasks. 
Because they are conditioned on successful outcomes, they can appear favorable even when a system solves only a small subset of relatively easy problems. 
Reports should therefore include both success-conditioned effort measures and aggregate effort across the entire benchmark. 
When available, effort should be decomposed into LLM response time, human intervention, queueing delays, and verification runtime.

\subsection{Failure Classification and Reporting}
\label{failure}
The staged evaluation flow not only identifies successful candidates but also reveals the point at which unsuccessful candidates fail. We therefore define a failure classification scheme and associated reporting metrics.
A stage-level taxonomy can use P, C, E, M, and F for the first failed interface, compilation, elaboration, completeness, and functional checks. Infrastructure errors, timeouts, unsupported checks, and missing results need separate statuses. A timeout or tool failure leaves the relevant check unresolved; it does not demonstrate incorrect circuit behavior. Within a reported failure set $\mathcal{F}$, the share of category $\xi$ is
\[
\mathrm{Share}(\xi)=\frac{|\{i\in\mathcal{F}:z_i=\xi\}|}{|\mathcal{F}|}.
\]
The share is undefined for an empty set. For refinement within a fixed attempt budget, the report must specify whether the category describes the final attempt, the best-reaching attempt, or all failed attempts. Those aggregations answer different questions and have different denominators.

\subsection{Synthesis Eligibility and Implementation Quality}
\label{Qor}
Beyond front-end validation, generated RTL may also be evaluated for its suitability for synthesis and implementation. This subsection distinguishes synthesis eligibility from actual synthesis success and introduces representative quality-of-results (QoR) metrics for comparing accepted designs.
The synthesis-eligible-yield (SEY) metric used in the case study records passage through the early front-end checks. Under the cumulative notation, this is
\[
\mathrm{SEY}@K=\frac{1}{N}\sum_i v_{i,3}(K).
\]
SEY is an admission criterion for this staged protocol. A candidate with a mismatched top-level interface may still synthesize outside that protocol. Actual synthesis success requires a separate tool result because elaborated constructs may still be unsupported or unsuitable for synthesis. If $s_i^{(a)}$ records successful synthesis, a synthesis-success rate can use $\max_a(u_{i,3}^{(a)}s_i^{(a)})$ in the numerator. Neither measure establishes functional validity.

QoR should be compared on a declared set of accepted, behaviorally comparable candidates. For a positive baseline cost $C_i^{\mathrm{ref}}$, the normalized cost is $C_i^{\mathrm{gen}}/C_i^{\mathrm{ref}}$. Lower values are favorable for area or power under matched conditions. For setup slack, define $\Delta S_i=S_i^{\mathrm{gen}}-S_i^{\mathrm{ref}}$; positive values indicate greater slack under the same constraint. A missing clocked path is not an infinite timing improvement. Combinational blocks require an appropriate input-to-output timing constraint.

Per-design results should accompany aggregate QoR summaries. Averaging only the designs a model happens to solve creates selection bias, especially when the solved sets differ across models. A useful report includes coverage, conditional QoR on common accepted tasks, and unsuccessful or unavailable outcomes. FPGA resource counts should also remain separated when substitution among LUTs, memories, and DSP blocks changes the implementation.

\section{Results and Implementation Analysis}\label{sec:results} 
In the previous sections, we have described the methodological dimensions, evaluation flow, and performance metrics for LLM-assisted RTL generation. This section examines the reported validation and implementation results. 
The analysis uses the GRADE-RTL case study~\cite{susan2026grade}, which covers tasks in arithmetic, cryptography, communication, control, memory, and processor design. 
Section~\ref{validation} analyzes benchmark coverage, validation outcomes, conditional yields, and cross-generator agreement. 
Sections~\ref{fpga} and~\ref{ASIC QOR} then assess FPGA and ASIC QoR. The focus is particularly made on area, power, timing, and resource utilization. 
Finally, Section~\ref{repro} discusses artifact availability and reproducibility requirements.

\subsection{Benchmark Coverage and Validation Performance}
\label{validation}

We examine benchmark coverage and reported validation performance using the evaluation framework described in Section~\ref{sec:metrics}, considering task availability, stage-wise validation outcomes, conditional yields, and agreement among generators.
Table~\ref{tab:coverage} presents the reported validation outcomes for 24 benchmark tasks across nine generators. The outcome codes P, C, E, M, and F indicate failures at the interface, compilation, elaboration, completeness, and functional-validation stages, respectively, while \cmark denotes the successful completion of all validation stages. The table highlights variations in validation performance across tasks and generators.


\begin{table*}[t]
\footnotesize\centering\setlength{\tabcolsep}{5pt}
\renewcommand{\arraystretch}{1.14}
\caption{
Reported validation outcomes for 24 benchmark tasks across nine generators. P, C, E, M, and F indicate the first failed validation stage (interface, compilation, elaboration, completeness, and functional validation, respectively); \cmark denotes successful validation.
}
\label{tab:coverage}
\begin{tabular*}{\textwidth}{@{\extracolsep{\fill}}l*{9}{c}@{}}
\toprule
\textbf{Design} &
\rotatebox[origin=c]{90}{\textbf{OriGen \cite{Fan2025}}} &
\rotatebox[origin=c]{90}{\textbf{RTLCoder \cite{Shang2025}}} &
\rotatebox[origin=c]{90}{\textbf{VeriGen \cite{thakur2023verigen}}} &
\rotatebox[origin=c]{90}{\textbf{VeriSeek \cite{VeriSeek2025}}} &
\rotatebox[origin=c]{90}{\textbf{CodeV \cite{CodeV2024}}} &
\rotatebox[origin=c]{90}{\textbf{Gemini \cite{Geminiteam2025}}} &
\rotatebox[origin=c]{90}{\textbf{DeepSeek \cite{Guo2025Deepseek}}} &
\rotatebox[origin=c]{90}{\textbf{GPT-5 \cite{ChatGPT2025}}} &
\rotatebox[origin=c]{90}{\textbf{Claude \cite{Claude2025}}} \\
\midrule
Reed Solomon Decoder & P & C & P & P & F & M & E & E & F \\
Priority Encoder & M & M & M & M & M & \cmark & E & \cmark & \cmark \\
PID Controller & M & M & C & C & C & M & E & M & \cmark \\
Quadrature Oscillator & M & C & M & M & M & F & \cmark & C & F \\
Pipelined FFT (64-point) & M & P & M & M & P & M & E & M & C \\
Simon Core & P & P & P & P & P & M & C & F & F \\
AES-128 & P & P & P & P & P & M & E & E & F \\
SHAKE-256 & P & P & P & P & E & E & E & E & F \\
Present Cipher Core & P & P & P & P & F & \cmark & M & E & \cmark \\
SHA-256 & P & P & P & P & P & E & M & M & M \\
4-way Toom-Cook Multiplier & F & C & P & C & P & M & E & M & M \\
2-way Karatsuba Multiplier & M & C & M & M & M & M & C & M & E \\
Schoolbook Multiplier & \cmark & P & C & E & M & \cmark & E & M & F \\
Signed binary multiplier (SBM) & M & M & M & M & M & M & C & M & E \\
8-bit Vedic Multiplier & M & M & M & M & M & E & \cmark & \cmark & \cmark \\
Nonlinear PRNG & M & M & M & M & M & \cmark & \cmark & \cmark & C \\
Ripple Carry Adder & \cmark & M & M & M & M & \cmark & \cmark & \cmark & \cmark \\
Digital Phase Locked Loop & M & M & P & P & M & M & M & M & \cmark \\
UART 16550 & E & C & P & C & P & M & C & M & \cmark \\
SPI & M & M & M & M & M & C & \cmark & C & F \\
APB to I2C & P & P & P & P & P & C & E & C & C \\
APB to SPI & P & P & P & P & P & C & C & C & C \\
uRISC-V & P & E & E & P & M & M & M & E & E \\
Wishbone RAM & P & C & P & P & P & M & E & C & \cmark \\
\bottomrule
\end{tabular*}
\end{table*}

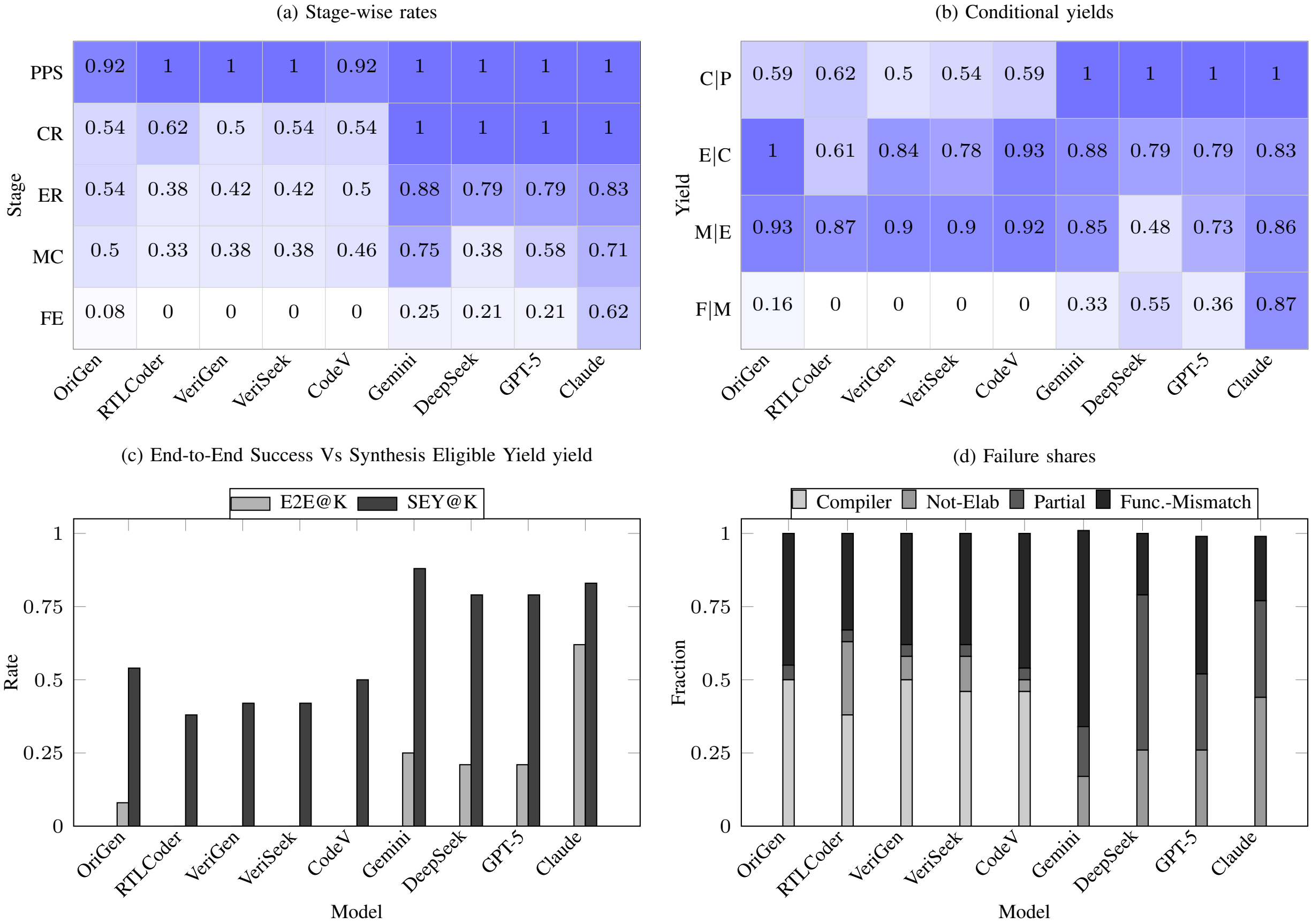
\begin{figure*}[t]
\centering
\begin{tikzpicture}
\begin{groupplot}[
    group style={group size=2 by 2, horizontal sep=1.25cm, vertical sep=2.1cm},
    width= 7.0cm,
    height=3.8cm,
    ylabel style={yshift=-5pt},
    xlabel style={yshift=6pt},
    scale only axis=true,
    tick label style={font=\scriptsize},
    label style={font=\scriptsize},
    title style={font=\scriptsize, yshift=-1mm},
    xticklabel style={rotate=45, anchor=east, font=\scriptsize},
    grid=none
]

\nextgroupplot[
    title={(a) Stage-wise rates},
    xlabel={},
    ylabel={Stage},
    xmin=-0.5, xmax=8.5,
    ymin=-0.5, ymax=4.5,
    xtick={0,1,2,3,4,5,6,7,8},
    xticklabels={OriGen,RTLCoder,VeriGen,VeriSeek,CodeV,Gemini,DeepSeek,GPT-5,Claude},
    ytick={0,1,2,3,4},
    yticklabels={PPS,CR,ER,MC,FE},
    y dir=reverse,
    point meta min=0,
    point meta max=1,
]
\addplot[
    matrix plot*,
    mesh/cols=9,
    point meta=explicit,
    draw=gray!35,
    line width=0.15pt,
    colormap={metricmap}{color=(white) color=(blue!12) color=(blue!55)},
    nodes near coords={\pgfmathprintnumber[fixed,precision=2]{\pgfplotspointmeta}},
    every node near coord/.append style={font=\fontsize{7}{8}\selectfont, inner sep=0pt, text=black}
]
table[row sep=\\,meta=val] {
x y val \\
0 0 0.92 \\ 1 0 1.00 \\ 2 0 1.00 \\ 3 0 1.00 \\ 4 0 0.92 \\ 5 0 1.00 \\ 6 0 1.00 \\ 7 0 1.00 \\ 8 0 1.00 \\
0 1 0.54 \\ 1 1 0.62 \\ 2 1 0.50 \\ 3 1 0.54 \\ 4 1 0.54 \\ 5 1 1.00 \\ 6 1 1.00 \\ 7 1 1.00 \\ 8 1 1.00 \\
0 2 0.54 \\ 1 2 0.38 \\ 2 2 0.42 \\ 3 2 0.42 \\ 4 2 0.50 \\ 5 2 0.88 \\ 6 2 0.79 \\ 7 2 0.79 \\ 8 2 0.83 \\
0 3 0.50 \\ 1 3 0.33 \\ 2 3 0.38 \\ 3 3 0.38 \\ 4 3 0.46 \\ 5 3 0.75 \\ 6 3 0.38 \\ 7 3 0.58 \\ 8 3 0.71 \\
0 4 0.08 \\ 1 4 0.00 \\ 2 4 0.00 \\ 3 4 0.00 \\ 4 4 0.00 \\ 5 4 0.25 \\ 6 4 0.21 \\ 7 4 0.21 \\ 8 4 0.62 \\
};

\nextgroupplot[
    title={(b) Conditional yields},
    xlabel={},
    ylabel={Yield},
    xmin=-0.5, xmax=8.5,
    ymin=-0.5, ymax=3.5,
    xtick={0,1,2,3,4,5,6,7,8},
    xticklabels={OriGen,RTLCoder,VeriGen,VeriSeek,CodeV,Gemini,DeepSeek,GPT-5,Claude},
    ytick={0,1,2,3},
    yticklabels={C$|$P,E$|$C,M$|$E,F$|$M},
    y dir=reverse,
    point meta min=0,
    point meta max=1,
]
\addplot[
    matrix plot*,
    mesh/cols=9,
    point meta=explicit,
    draw=gray!35,
    line width=0.15pt,
    colormap={metricmap}{color=(white) color=(blue!12) color=(blue!55)},
    nodes near coords={\pgfmathprintnumber[fixed,precision=2]{\pgfplotspointmeta}},
    every node near coord/.append style={font=\fontsize{7}{8}\selectfont, inner sep=0pt, text=black}
]
table[row sep=\\,meta=val] {
x y val \\
0 0 0.59 \\ 1 0 0.62 \\ 2 0 0.50 \\ 3 0 0.54 \\ 4 0 0.59 \\ 5 0 1.00 \\ 6 0 1.00 \\ 7 0 1.00 \\ 8 0 1.00 \\
0 1 1.00 \\ 1 1 0.61 \\ 2 1 0.84 \\ 3 1 0.78 \\ 4 1 0.93 \\ 5 1 0.88 \\ 6 1 0.79 \\ 7 1 0.79 \\ 8 1 0.83 \\
0 2 0.93 \\ 1 2 0.87 \\ 2 2 0.90 \\ 3 2 0.90 \\ 4 2 0.92 \\ 5 2 0.85 \\ 6 2 0.48 \\ 7 2 0.73 \\ 8 2 0.86 \\
0 3 0.16 \\ 1 3 0.00 \\ 2 3 0.00 \\ 3 3 0.00 \\ 4 3 0.00 \\ 5 3 0.33 \\ 6 3 0.55 \\ 7 3 0.36 \\ 8 3 0.87 \\
};

\nextgroupplot[
    title={(c) End-to-End Success Vs Synthesis Eligible Yield yield},
    area legend,
    title style={font=\scriptsize,yshift=12pt},
    xlabel={Model},
    ylabel={Rate},
    symbolic x coords={OriGen,RTLCoder,VeriGen,VeriSeek,CodeV,Gemini,DeepSeek,GPT-5,Claude},
    xtick=data,
    ymin=0, ymax=1.05,
    ytick={0,0.25,0.5,0.75,1.0},
    enlarge x limits=0.12,
    legend style={font=\scriptsize, at={(0.50,1.10)}, anchor=north,
                  legend columns=2, inner sep=0.2pt, row sep=2pt,
                  column sep=1.5pt, nodes={scale=1.0, transform shape},
                  legend image post style={scale=0.8}}
]
\addplot+[mark=none,ybar, bar width=4pt, bar shift=-2pt, fill=black!30, draw=black] coordinates {
    (OriGen,0.08) (RTLCoder,0.00) (VeriGen,0.00) (VeriSeek,0.00) (CodeV,0.00)
    (Gemini,0.25) (DeepSeek,0.21) (GPT-5,0.21) (Claude,0.62)
};
\addplot+[mark=none,ybar, bar width=4pt, bar shift=2pt, fill=black!75, draw=black] coordinates {
    (OriGen,0.54) (RTLCoder,0.38) (VeriGen,0.42) (VeriSeek,0.42) (CodeV,0.50)
    (Gemini,0.88) (DeepSeek,0.79) (GPT-5,0.79) (Claude,0.83)
};
\legend{E2E@K, SEY@K}

\nextgroupplot[
    title={(d) Failure shares},
    title style={font=\scriptsize,yshift=12pt},
    xlabel={Model},
    ylabel={Fraction},
    symbolic x coords={OriGen,RTLCoder,VeriGen,VeriSeek,CodeV,Gemini,DeepSeek,GPT-5,Claude},
    xtick=data,
    ymin=0, ymax=1.05,
    ytick={0,0.25,0.5,0.75,1.0},
    ybar stacked,
    bar width=4pt,
    enlarge x limits=0.10,
    legend style={font=\scriptsize, at={(0.50,1.10)}, anchor=north,
                  legend columns=4, inner sep=0.2pt, row sep=2pt,
                  column sep=1.5pt, nodes={scale=1.0, transform shape},
                  legend image post style={scale=0.8}}
]
\addplot+[mark=none,fill=black!20, draw=black] coordinates {
    (OriGen,0.50) (RTLCoder,0.38) (VeriGen,0.50) (VeriSeek,0.46) (CodeV,0.46)
    (Gemini,0.00) (DeepSeek,0.00) (GPT-5,0.00) (Claude,0.00)
};
\addplot+[mark=none,fill=black!40, draw=black] coordinates {
    (OriGen,0.00) (RTLCoder,0.25) (VeriGen,0.08) (VeriSeek,0.12) (CodeV,0.04)
    (Gemini,0.17) (DeepSeek,0.26) (GPT-5,0.26) (Claude,0.44)
};
\addplot+[mark=none,fill=black!65, draw=black] coordinates {
    (OriGen,0.05) (RTLCoder,0.04) (VeriGen,0.04) (VeriSeek,0.04) (CodeV,0.04)
    (Gemini,0.17) (DeepSeek,0.53) (GPT-5,0.26) (Claude,0.33)
};
\addplot+[mark=none,fill=black!85, draw=black] coordinates {
    (OriGen,0.45) (RTLCoder,0.33) (VeriGen,0.38) (VeriSeek,0.38) (CodeV,0.46)
    (Gemini,0.67) (DeepSeek,0.21) (GPT-5,0.47) (Claude,0.22)
};
\legend{Compiler, Not-Elab, Partial, Func.-Mismatch}

\end{groupplot}
\end{tikzpicture}
\caption{\textbf{Validation outcomes across nine generators on the 24-task benchmark.} (a)~Cumulative pass rate at each stage (PPS, CR, ER, MC, FE); darker cells indicate higher rates. (b)~Conditional yield, the fraction of designs passing a stage given that they passed the previous one (C|P, E|C, M|E, F|M). (c)~End-to-end success (E2E@K) versus synthesis-eligible yield (SEY@K). (d)~Share of failures by type: compiler, not-elaborated, partial, and functional mismatch. General-purpose models pass the early stages at or near 100\%, and Claude is the strongest end to end (62\% at FE, 87\% conditional yield at F|M). Most Verilog-specialized models lose designs at the compile stage and rarely reach functional equivalence. Synthesis eligibility is far higher than end-to-end success for every model, so passing synthesis does not imply functional correctness.}
\label{fig:metrics_panels}

\end{figure*}

Building on the validation outcomes in Table~\ref{tab:coverage}, Fig.~\ref{fig:metrics_panels} provides a quantitative comparison across four complementary perspectives: cumulative stage-wise pass rates, conditional yields, end-to-end (E2E) and synthesis-eligible yields (SEY), and failure shares. Fig.~\ref{fig:metrics_panels}(a) presents cumulative pass rates across the validation stages, where darker blue indicates higher success rates. In contrast, Fig.~\ref{fig:metrics_panels}(b) shows conditional yields, measuring the fraction of candidates passing each stage after successfully completing the preceding stage. Together, these panels distinguish cumulative validation losses from failures occurring at individual stages.
Fig.~\ref{fig:metrics_panels}(c) compares E2E and SEY using light- and dark-gray bars, respectively. SEY reflects structural acceptance through the early validation stages, whereas E2E measures successful completion of the entire validation flow. For instance, DeepSeek achieves a SEY of 0.79 but an E2E yield of only 0.21, indicating that structural acceptance does not guarantee functional correctness. Finally, Fig.~\ref{fig:metrics_panels}(d) presents stacked grayscale bars showing the relative contributions of compiler, non-elaborable, partial, and functional-mismatch failures. Collectively, these results reveal substantial differences in validation performance across generators, emphasizing that synthesis eligibility alone is insufficient to establish functional correctness.


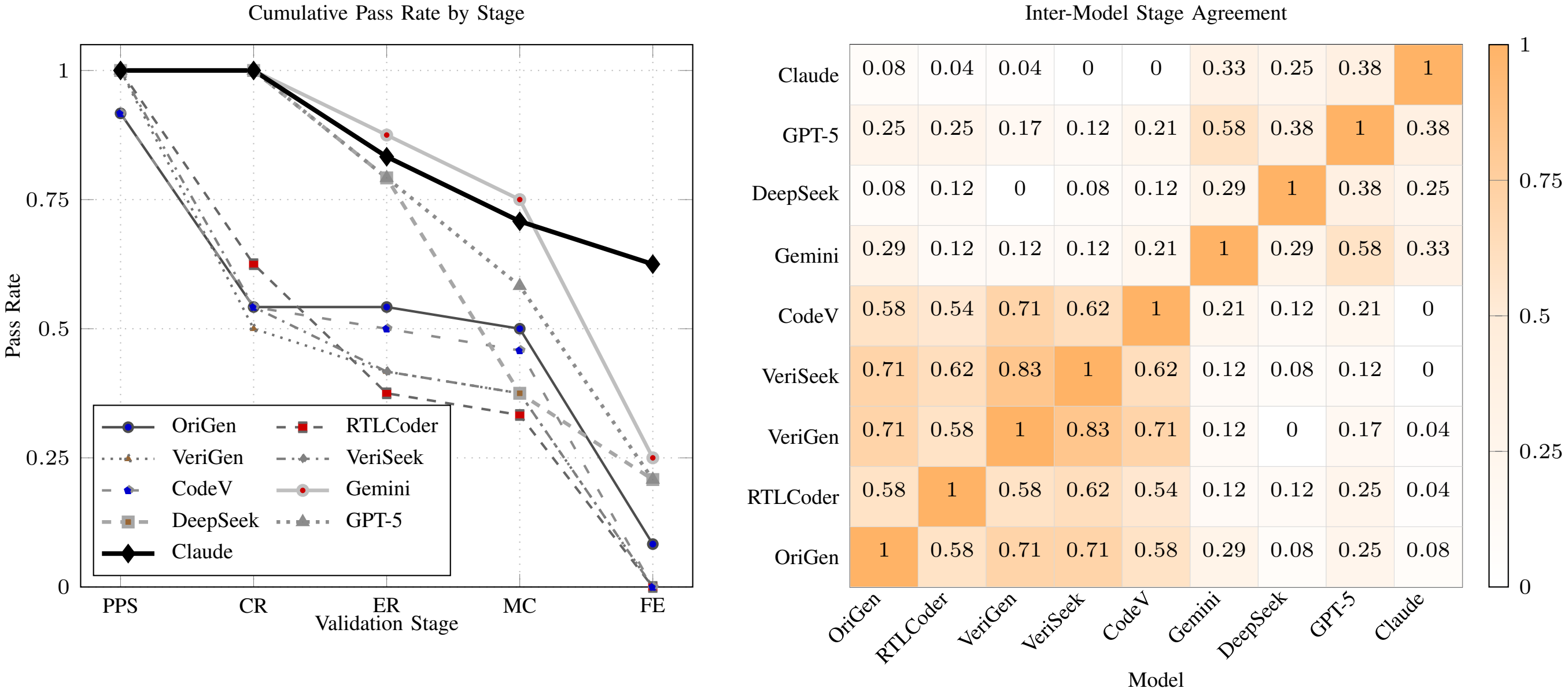
\begin{figure*}[!htbp]
\centering
\begin{adjustbox}{max width=\textwidth}
\begin{tikzpicture}
\begin{groupplot}[
    group style={group size=2 by 1, horizontal sep=1.8cm},
    ylabel style={yshift=-5pt},
    xlabel style={yshift=6pt},
    scale only axis=true,
    tick label style={font=\scriptsize},
    label style={font=\scriptsize},
    title style={font=\scriptsize, yshift=-1mm},
]

\nextgroupplot[
    title={Cumulative Pass Rate by Stage},
    xlabel={Validation Stage},
    ylabel={Pass Rate},
    width=7.0cm,
    height=6.2cm,
    xmin=0.7, xmax=5.3,
    ymin=0, ymax=1.05,
    xtick={1,2,3,4,5},
    xticklabels={PPS,CR,ER,MC,FE},
    ytick={0,0.25,0.5,0.75,1.0},
    grid=major,
    grid style={dotted, gray!50},
    legend style={
        font=\scriptsize, at={(0.02,0.02)}, anchor=south west,
        inner sep=2pt, row sep=0pt, column sep=3pt,
        legend columns=2
    },
    legend cell align=left,
]
\addplot+[mark=*, mark size=1.5pt, line width=0.8pt, solid, black!70]
    coordinates {(1,0.917)(2,0.542)(3,0.542)(4,0.500)(5,0.083)};
\addlegendentry{OriGen}
\addplot+[mark=square*, mark size=1.5pt, line width=0.8pt, dashed, black!60]
    coordinates {(1,1.000)(2,0.625)(3,0.375)(4,0.333)(5,0.000)};
\addlegendentry{RTLCoder}
\addplot+[mark=triangle*, mark size=1.5pt, line width=0.8pt, dotted, black!55]
    coordinates {(1,1.000)(2,0.500)(3,0.417)(4,0.375)(5,0.000)};
\addlegendentry{VeriGen}
\addplot+[mark=diamond*, mark size=1.5pt, line width=0.8pt, dashdotted, black!50]
    coordinates {(1,1.000)(2,0.542)(3,0.417)(4,0.375)(5,0.000)};
\addlegendentry{VeriSeek}
\addplot+[mark=pentagon*, mark size=1.5pt, line width=0.8pt, loosely dashed, black!45]
    coordinates {(1,0.917)(2,0.542)(3,0.500)(4,0.458)(5,0.000)};
\addlegendentry{CodeV}
\addplot+[mark=*, mark size=1.5pt, line width=1.2pt, solid, black!25]
    coordinates {(1,1.000)(2,1.000)(3,0.875)(4,0.750)(5,0.250)};
\addlegendentry{Gemini}
\addplot+[mark=square*, mark size=1.5pt, line width=1.2pt, dashed, black!35]
    coordinates {(1,1.000)(2,1.000)(3,0.792)(4,0.375)(5,0.208)};
\addlegendentry{DeepSeek}
\addplot+[mark=triangle*, mark size=1.5pt, line width=1.2pt, dotted, black!45]
    coordinates {(1,1.000)(2,1.000)(3,0.792)(4,0.583)(5,0.208)};
\addlegendentry{GPT-5}
\addplot+[mark=diamond*, mark size=2.0pt, line width=1.5pt, solid, black]
    coordinates {(1,1.000)(2,1.000)(3,0.833)(4,0.708)(5,0.625)};
\addlegendentry{Claude}

\nextgroupplot[
    title={Inter-Model Stage Agreement},
    xlabel={Model},
    ylabel={},
    width=7.0cm,
    height=6.2cm,
    xmin=-0.5, xmax=8.5,
    ymin=-0.5, ymax=8.5,
    xtick={0,1,2,3,4,5,6,7,8},
    xticklabels={OriGen,RTLCoder,VeriGen,VeriSeek,CodeV,Gemini,DeepSeek,GPT-5,Claude},
    ytick={0,1,2,3,4,5,6,7,8},
    yticklabels={OriGen,RTLCoder,VeriGen,VeriSeek,CodeV,Gemini,DeepSeek,GPT-5,Claude},
    xticklabel style={rotate=45, anchor=east, font=\scriptsize},
    point meta min=0,
    point meta max=1,
    colormap={agreemap}{color=(white) color=(orange!15) color=(orange!60)},
    colorbar,
    colorbar style={
        width=0.22cm,
        ytick={0,0.25,0.5,0.75,1.0},
        yticklabel style={font=\scriptsize},
    },
]
\addplot[
    matrix plot*,
    mesh/cols=9,
    point meta=explicit,
    draw=gray!30,
    line width=0.15pt,
    nodes near coords={\pgfmathprintnumber[fixed,precision=2]{\pgfplotspointmeta}},
    every node near coord/.append style={font=\fontsize{7}{8}\selectfont, inner sep=0pt, text=black}
]
table[row sep=\\, meta=val] {
x y val \\
0 0 1.00 \\ 0 1 0.58 \\ 0 2 0.71 \\ 0 3 0.71 \\ 0 4 0.58 \\ 0 5 0.29 \\ 0 6 0.08 \\ 0 7 0.25 \\ 0 8 0.08 \\
1 0 0.58 \\ 1 1 1.00 \\ 1 2 0.58 \\ 1 3 0.62 \\ 1 4 0.54 \\ 1 5 0.12 \\ 1 6 0.12 \\ 1 7 0.25 \\ 1 8 0.04 \\
2 0 0.71 \\ 2 1 0.58 \\ 2 2 1.00 \\ 2 3 0.83 \\ 2 4 0.71 \\ 2 5 0.12 \\ 2 6 0.00 \\ 2 7 0.17 \\ 2 8 0.04 \\
3 0 0.71 \\ 3 1 0.62 \\ 3 2 0.83 \\ 3 3 1.00 \\ 3 4 0.62 \\ 3 5 0.12 \\ 3 6 0.08 \\ 3 7 0.12 \\ 3 8 0.00 \\
4 0 0.58 \\ 4 1 0.54 \\ 4 2 0.71 \\ 4 3 0.62 \\ 4 4 1.00 \\ 4 5 0.21 \\ 4 6 0.12 \\ 4 7 0.21 \\ 4 8 0.00 \\
5 0 0.29 \\ 5 1 0.12 \\ 5 2 0.12 \\ 5 3 0.12 \\ 5 4 0.21 \\ 5 5 1.00 \\ 5 6 0.29 \\ 5 7 0.58 \\ 5 8 0.33 \\
6 0 0.08 \\ 6 1 0.12 \\ 6 2 0.00 \\ 6 3 0.08 \\ 6 4 0.12 \\ 6 5 0.29 \\ 6 6 1.00 \\ 6 7 0.38 \\ 6 8 0.25 \\
7 0 0.25 \\ 7 1 0.25 \\ 7 2 0.17 \\ 7 3 0.12 \\ 7 4 0.21 \\ 7 5 0.58 \\ 7 6 0.38 \\ 7 7 1.00 \\ 7 8 0.38 \\
8 0 0.08 \\ 8 1 0.04 \\ 8 2 0.04 \\ 8 3 0.00 \\ 8 4 0.00 \\ 8 5 0.33 \\ 8 6 0.25 \\ 8 7 0.38 \\ 8 8 1.00 \\
};

\end{groupplot}
\end{tikzpicture}
\end{adjustbox}
\caption{Reported cumulative-stage rates and agreement between generators. Agreement denotes similar reported outcome labels across tasks, including failures.}
\label{fig:pass_agreement}
\vspace{-4pt}
\end{figure*}

Extending the preceding validation analysis, Fig.~\ref{fig:pass_agreement} examines cumulative stage progression and inter-model agreement. The left panel illustrates declining pass rates across validation stages, with Claude maintaining the highest final success rate (62\%), while most other generators experience substantial attrition. The right panel presents a color-coded agreement matrix, where darker orange indicates greater agreement in reported outcomes across tasks. Notably, VeriGen and VeriSeek exhibit the highest agreement (0.83), whereas Claude shows relatively low agreement with most generators. These patterns reveal differences in validation behavior and recurring failure outcomes across models.

Overall, Table~\ref{tab:coverage} and Figs.~\ref{fig:metrics_panels} and~\ref{fig:pass_agreement} collectively characterize benchmark coverage, validation success, stage-wise attrition, failure distributions, and inter-model agreement. This establishes the functional validation baseline for the subsequent FPGA and ASIC implementation evaluations.

\subsection{FPGA Implementation Analysis}
\label{fpga}

\begin{table*}
\centering\footnotesize
\setlength{\tabcolsep}{3pt}
\renewcommand{\arraystretch}{1.04}
\caption{Artix-7 FPGA results for all 24 reference designs and 24 generated variants at 100\,MHz. 
NC denotes the original ``No Clock'' entry, not zero delay.}
\label{tab:merged_fpga_results}
\begin{tabular*}{\textwidth}{@{\extracolsep{\fill}}p{3.75cm}lrrrrrrrrr@{}}
\toprule
Design & Variant & \multicolumn{6}{c}{FPGA resources} & \multicolumn{2}{c}{Power (W)} & Slack \\
\cmidrule(lr){3-8}\cmidrule(lr){9-10}
& & LUTs & FFs & I/Os & BUFG & BRAM & DSPs & Static & Dyn. & (ns) \\
\midrule

Reed Solomon Decoder & Baseline & 2804 & 2828 & 21 & 1 & 5 & 0 & 0.131 & 0.045 & 3.380 \\
\addlinespace[2pt]
Priority Encoder & Baseline & 77 & 0 & 134 & 0 & 0 & 0 & 0.131 & 0.002 & NC \\
 & Gemini & 118 & 0 & 134 & 0 & 0 & 0 & 0.131 & 0.004 & NC \\
 & GPT-5 & 47 & 0 & 135 & 0 & 0 & 0 & 0.131 & 0.001 & NC \\
 & Claude & 77 & 0 & 134 & 0 & 0 & 0 & 0.131 & 0.002 & NC \\
\addlinespace[2pt]
PID Controller & Baseline & 744 & 422 & 117 & 1 & 0 & 0 & 0.131 & 0.010 & 4.059 \\
 & Claude & 501 & 697 & 119 & 1 & 0 & 12 & 0.131 & 0.019 & 2.754 \\
\addlinespace[2pt]
Quadrature Oscillator & Baseline & 74 & 48 & 0 & 0 & 50 & 0 & 0.131 & 0.034 & 4.186 \\
 & DeepSeek & 32 & 32 & 50 & 1 & 0 & 0 & 0.131 & 0.035 & 3.390 \\
\addlinespace[2pt]
Pipelined FFT (64-point) & Baseline & 1568 & 1988 & 87 & 1 & 2 & 4 & 0.131 & 0.114 & 4.507 \\
\addlinespace[2pt]
Simon Core & Baseline & 44 & 27 & 5 & 0 & 0 & 0 & 0.131 & 0.003 & 6.247 \\
\addlinespace[2pt]
AES-128 & Baseline & 1098 & 800 & 389 & 1 & 0 & 0 & 0.131 & 0.048 & 2.092 \\
\addlinespace[2pt]
SHAKE-256 & Baseline & 4616 & 191 & 72 & 0 & 0 & 0 & 0.131 & 0.174 & 1.578 \\
\addlinespace[2pt]
Present Cipher Core & Baseline & 145 & 149 & 147 & 0 & 0 & 0 & 0.131 & 0.058 & 7.016 \\
 & Gemini & 166 & 211 & 147 & 1 & 0 & 0 & 0.131 & 0.024 & 5.328 \\
 & Claude & 149 & 150 & 147 & 1 & 0 & 0 & 0.131 & 0.068 & 6.904 \\
\addlinespace[2pt]
SHA-256 & Baseline & 1342 & 1077 & 74 & 1 & 0.5 & 0 & 0.131 & 0.045 & 0.655 \\
\addlinespace[2pt]
4-way Toom-Cook Multiplier & Baseline & 14964 & 8821 & 2284 & 0 & 0 & 0 & 0.131 & 0.284 & 0.644 \\
\addlinespace[2pt]
2-way Karatsuba Multiplier & Baseline & 2070 & 834 & 652 & 0 & 0 & 0 & 0.131 & 0.053 & 0.116 \\
\addlinespace[2pt]
Schoolbook Multiplier & Baseline & 385 & 135 & 258 & 0 & 0 & 0 & 0.131 & 0.061 & 2.330 \\
 & OriGen & 524 & 392 & 260 & 1 & 0 & 0 & 0.131 & 0.008 & 2.102 \\
 & Gemini & 202 & 396 & 260 & 1 & 0 & 0 & 0.131 & 0.008 & 3.970 \\
\addlinespace[2pt]
Signed binary multiplier (SBM) & Baseline & 244 & 121 & 130 & 0 & 0 & 0 & 0.131 & 0.033 & 4.642 \\
\addlinespace[2pt]
8-bit Vedic Multiplier & Baseline & 114 & 0 & 32 & 0 & 0 & 0 & 0.131 & 0.014 & NC \\
 & DeepSeek & 40 & 0 & 32 & 0 & 0 & 0 & 0.131 & 0.008 & NC \\
 & GPT-5 & 85 & 0 & 32 & 0 & 0 & 0 & 0.131 & 0.012 & NC \\
 & Claude & 50 & 0 & 32 & 0 & 0 & 0 & 0.131 & 0.015 & NC \\
\addlinespace[2pt]
Non-linear PRNG & Baseline & 4 & 11 & 10 & 0 & 0 & 0 & 0.131 & 0.009 & 7.835 \\
 & Gemini & 3 & 14 & 10 & 1 & 0 & 0 & 0.131 & 0.009 & 8.396 \\
 & DeepSeek & 5 & 9 & 10 & 1 & 0 & 0 & 0.131 & 0.009 & 7.892 \\
 & GPT-5 & 1 & 13 & 10 & 1 & 0 & 0 & 0.131 & 0.009 & 8.579 \\
\addlinespace[2pt]
Ripple Carry Adder & Baseline & 6 & 0 & 13 & 0 & 0 & 0 & 0.131 & 0.003 & NC \\
 & Origen & 4 & 0 & 14 & 0 & 0 & 0 & 0.131 & 0.003 & NC \\
 & Gemini & 12 & 0 & 26 & 0 & 0 & 0 & 0.131 & 0.006 & NC \\
 & DeepSeek & 4 & 0 & 14 & 0 & 0 & 0 & 0.131 & 0.003 & NC \\
 & GPT-5 & 12 & 0 & 26 & 0 & 0 & 0 & 0.131 & 0.006 & NC \\
 & Claude & 13 & 0 & 27 & 0 & 0 & 0 & 0.131 & 0.006 & NC \\
\addlinespace[2pt]
Digital PLL & Baseline & 44 & 39 & 7 & 0 & 0 & 0 & 0.131 & 0.002 & 6.874 \\
 & Claude & 45 & 37 & 7 & 1 & 0 & 0 & 0.131 & 0.004 & 6.342 \\
\addlinespace[2pt]
UART 16550 & Baseline & 453 & 352 & 86 & 1 & 0 & 0 & 0.131 & 0.005 & 4.775 \\
 & Claude & 162 & 181 & 58 & 1 & 0 & 0 & 0.131 & 0.004 & 6.055 \\
\addlinespace[2pt]
SPI & Baseline & 51 & 40 & 53 & 0 & 0 & 0 & 0.131 & 0.003 & 6.853 \\
 & DeepSeek & 80 & 69 & 50 & 1 & 0 & 0 & 0.131 & 0.008 & 6.379 \\
\addlinespace[2pt]
APB to I2C & Baseline & 384 & 139 & 109 & 0 & 0 & 0 & 0.131 & 0.006 & 3.874 \\
\addlinespace[2pt]
APB to SPI & Baseline & 24 & 76 & 28 & 0 & 0 & 0 & 0.131 & 0.002 & 7.357 \\
\addlinespace[2pt]
uRISC-V & Baseline & 3221 & 2353 & 254 & 0 & 0 & 0 & 0.131 & 0.035 & 0.114 \\
\addlinespace[2pt]
Wishbone RAM & Baseline & 1069 & 991 & 267 & 0 & 0 & 0 & 0.131 & 0.029 & 3.064 \\
 & Claude & 923 & 1238 & 260 & 2 & 0 & 0 & 0.131 & 0.032 & 5.445 \\
\bottomrule
\end{tabular*}
\end{table*}

The Artix-7 FPGA implementation results are summarized in Table~\ref{tab:merged_fpga_results}, covering 24 reference implementations and 24 functionally validated LLM-generated variants. The generated variants include two from OriGen, five from Gemini, five from DeepSeek, four from GPT-5, and eight from Claude.
The results demonstrate that functional correctness does not necessarily translate into implementation efficiency. Among the 24 generated variants that passed front-end validation, none consistently outperforms or underperforms the reference RTL across all evaluated metrics on the Artix-7 FPGA at 100\,MHz. We discuss more details below: 



\begin{itemize}

    \item \textbf{LLMs trade logic for registers and dedicated blocks.} Thirteen variants reduce LUTs relative to the reference RTL; five of the seven clocked variants increase FFs. Claude's PID controller reduces LUTs by 32.7\% but increases FFs by 65.2\% and introduces DSP usage that is absent in the reference. Gemini's Schoolbook multiplier reduces LUTs by 48\% but increases FFs by 193\%. These trade-offs show that LUT count alone is insufficient to assess implementation efficiency.

    \item \textbf{Output quality varies across models for the same specification.} LUT utilization varies by up to $2.6\times$ across models: 47 (GPT-5) to 118 (Gemini) for the priority encoder, 202 to 524 for the Schoolbook multiplier, and 40 (DeepSeek) to 85 (GPT-5) for the 8-bit Vedic multiplier. Even within a model, Claude matches the reference priority encoder (77 LUTs), reduces UART LUTs by 64\%, but increases Wishbone RAM FFs by 25\%. Thus, implementation quality remains difficult to predict from either the prompt or the model alone.

    \textbf{Timing margin shows no systematic penalty or benefit.} All 13 clocked variants meet timing at 100\,MHz, with slack improving in six and declining in seven relative to the reference RTL. Wishbone RAM and UART gain 2.381\,ns and 1.280\,ns, while the PID controller and Gemini's PRESENT core lose 1.305\,ns and 1.688\,ns, respectively. For the Schoolbook multiplier, OriGen loses 0.228\,ns, whereas Gemini gains 1.640\,ns. Thus, generated RTL can either improve or degrade timing.

    \item \textbf{LLM-generated RTL matches or improves dynamic power in over half of the designs.} Of the 23 generated variants, 13 match or reduce dynamic power relative to the reference RTL, including seven with strict reductions. Both Schoolbook multipliers reduce dynamic power by 87\%, Gemini's PRESENT core by 59\%, and DeepSeek's Vedic multiplier by 43\%. With static power fixed at 0.131\,W across all implementations, these results highlight the power efficiency of generated RTL and the importance of evaluating dynamic power alongside area and timing.
\end{itemize}

The preceding analysis shows that functionally validated LLM-generated RTL varies substantially from the reference in area, power, and timing, without consistent trends across tasks or models. Thus, syntax and functional correctness alone are insufficient to assess implementation quality, motivating hardware-aware benchmarks that jointly evaluate resource utilization, power, and timing slack.

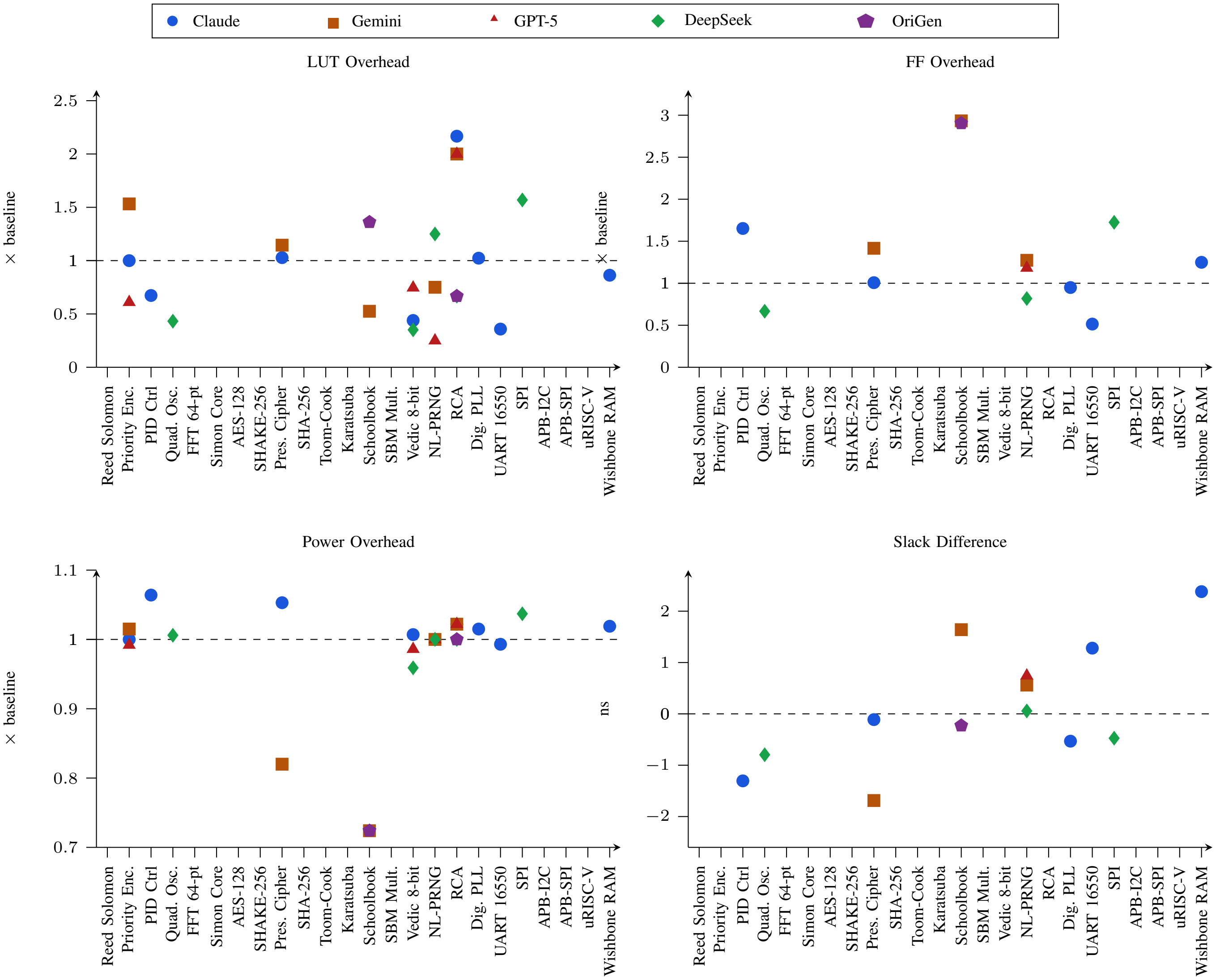
\begin{figure*}
\centering

\begin{adjustbox}{max width=\textwidth}
\begin{tikzpicture}[font=\fontsize{7}{8}\selectfont]

\draw[black, thin] (0,0) rectangle (13.4cm,0.50cm);

\fill[colClaude] (0.30cm,0.25cm) circle (2.2pt);
\node[anchor=west] at (0.48cm,0.25cm) {Claude};

\fill[colGemini] (2.60cm,0.14cm) rectangle ++(4.4pt,4.4pt);
\node[anchor=west] at (2.83cm,0.25cm) {Gemini};

\fill[colGPT5]
(5.00cm,0.25cm)--++(3.2pt,0)--++(-1.6pt,2.8pt)--cycle;
\node[anchor=west] at (5.23cm,0.25cm) {GPT-5};

\fill[colDeepSeek]
(7.48cm,0.35cm) --
(7.58cm,0.25cm) --
(7.48cm,0.15cm) --
(7.38cm,0.25cm) -- cycle;
\node[anchor=west] at (7.75cm,0.25cm) {DeepSeek};

\fill[colOriGen]
(10.55cm,0.36cm) --
(10.68cm,0.29cm) --
(10.63cm,0.15cm) --
(10.47cm,0.15cm) --
(10.42cm,0.29cm) -- cycle;
\node[anchor=west] at (10.82cm,0.25cm) {OriGen};

\end{tikzpicture}
\end{adjustbox}

\vspace{4pt}

\begin{adjustbox}{max width=\textwidth}
\begin{tikzpicture}

\begin{groupplot}[
    group style={
        group size=2 by 2,
        horizontal sep=1.0cm,
        vertical sep=3.0cm
    },
    width=7.75cm,
    height=4.1cm,
    scale only axis,
    xmin=0.5,
    xmax=24.5,
    xtick={1,2,...,24},
    xticklabels={
        Reed Solomon,
        Priority Enc.,
        PID Ctrl,
        Quad. Osc.,
        FFT 64-pt,
        Simon Core,
        AES-128,
        SHAKE-256,
        Pres. Cipher,
        SHA-256,
        Toom-Cook,
        Karatsuba,
        Schoolbook,
        SBM Mult.,
        Vedic 8-bit,
        NL-PRNG,
        RCA,
        Dig. PLL,
        UART 16550,
        SPI,
        APB-I2C,
        APB-SPI,
        uRISC-V,
        Wishbone RAM
    },
    xticklabel style={
        rotate=90,
        anchor=east,
        font=\scriptsize
    },
    tick label style={font=\scriptsize},
    label style={font=\scriptsize},
    title style={font=\scriptsize},
    axis lines=left,
    tick align=outside,
    tick style={thin,black},
    axis line style={thin,black},
    grid=none,
    clip=false
]

\nextgroupplot[
    title={LUT Overhead},
    ylabel={$\times$ baseline},
    ymin=0,
    ymax=2.6,
    ytick={0,0.5,1.0,1.5,2.0,2.5},
    extra y ticks={1}
]

\addplot[dashed, black, forget plot]
coordinates {(0.5,1) (24.5,1)};

\addplot[only marks, mark=*, mark size=2.5pt, mark options={fill=colClaude, draw=colClaude}]
coordinates {
    (2,1.000)
    (3,0.673)
    (9,1.028)
    (15,0.439)
    (17,2.167)
    (18,1.023)
    (19,0.358)
    (24,0.863)
};

\addplot[only marks, mark=square*, mark size=2.5pt, mark options={fill=colGemini, draw=colGemini}]
coordinates {
    (2,1.532)
    (9,1.145)
    (13,0.525)
    (16,0.750)
    (17,2.000)
};

\addplot[only marks, mark=triangle*, mark size=2.8pt, mark options={fill=colGPT5, draw=colGPT5}]
coordinates {
    (2,0.610)
    (15,0.746)
    (16,0.250)
    (17,2.000)
};

\addplot[only marks, mark=diamond*, mark size=2.8pt, mark options={fill=colDeepSeek, draw=colDeepSeek}]
coordinates {
    (4,0.432)
    (15,0.351)
    (16,1.250)
    (17,0.667)
    (20,1.569)
};

\addplot[only marks, mark=pentagon*, mark size=2.8pt, mark options={fill=colOriGen, draw=colOriGen}]
coordinates {
    (13,1.361)
    (17,0.667)
};

\nextgroupplot[
    title={FF Overhead},
    ylabel={$\times$ baseline},
    ymin=0,
    ymax=3.3,
    ytick={0,0.5,1.0,1.5,2.0,2.5,3.0},
    extra y ticks={1}
]

\addplot[dashed, black, forget plot]
coordinates {(0.5,1) (24.5,1)};

\addplot[only marks, mark=*, mark size=2.5pt, mark options={fill=colClaude, draw=colClaude}]
coordinates {
    (3,1.652)
    (9,1.007)
    (18,0.949)
    (19,0.514)
    (24,1.249)
};

\addplot[only marks, mark=square*, mark size=2.5pt, mark options={fill=colGemini, draw=colGemini}]
coordinates {
    (9,1.416)
    (13,2.933)
    (16,1.273)
};

\addplot[only marks, mark=triangle*, mark size=2.8pt, mark options={fill=colGPT5, draw=colGPT5}]
coordinates {
    (16,1.182)
};

\addplot[only marks, mark=diamond*, mark size=2.8pt, mark options={fill=colDeepSeek, draw=colDeepSeek}]
coordinates {
    (4,0.667)
    (16,0.818)
    (20,1.725)
};

\addplot[only marks, mark=pentagon*, mark size=2.8pt, mark options={fill=colOriGen, draw=colOriGen}]
coordinates {
    (13,2.904)
};

\nextgroupplot[
    title={Power Overhead},
    ylabel={$\times$ baseline},
    ymin=0.70,
    ymax=1.10,
    ytick={0.7,0.8,0.9,1.0,1.1},
    extra y ticks={1}
]

\addplot[dashed, black, forget plot]
coordinates {(0.5,1) (24.5,1)};

\addplot[only marks, mark=*, mark size=2.5pt, mark options={fill=colClaude, draw=colClaude}]
coordinates {
    (2,1.000)
    (3,1.064)
    (9,1.053)
    (15,1.007)
    (17,1.022)
    (18,1.015)
    (19,0.993)
    (24,1.019)
};

\addplot[only marks, mark=square*, mark size=2.5pt, mark options={fill=colGemini, draw=colGemini}]
coordinates {
    (2,1.015)
    (9,0.820)
    (13,0.724)
    (16,1.000)
    (17,1.022)
};

\addplot[only marks, mark=triangle*, mark size=2.8pt, mark options={fill=colGPT5, draw=colGPT5}]
coordinates {
    (2,0.992)
    (15,0.986)
    (16,1.000)
    (17,1.022)
};

\addplot[only marks, mark=diamond*, mark size=2.8pt, mark options={fill=colDeepSeek, draw=colDeepSeek}]
coordinates {
    (4,1.006)
    (15,0.959)
    (16,1.000)
    (17,1.000)
    (20,1.037)
};

\addplot[only marks, mark=pentagon*, mark size=2.8pt, mark options={fill=colOriGen, draw=colOriGen}]
coordinates {
    (13,0.724)
    (17,1.000)
};

\nextgroupplot[
    title={Slack Difference},
    ylabel={ns},
    ymin=-2.6,
    ymax=2.8,
    ytick={-2,-1,0,1,2},
    extra y ticks={0}
]

\addplot[dashed, black, forget plot]
coordinates {(0.5,0) (24.5,0)};

\addplot[only marks, mark=*, mark size=2.5pt, mark options={fill=colClaude, draw=colClaude}]
coordinates {
    (3,-1.305)
    (9,-0.112)
    (18,-0.532)
    (19,1.280)
    (24,2.381)
};

\addplot[only marks, mark=square*, mark size=2.5pt, mark options={fill=colGemini, draw=colGemini}]
coordinates {
    (9,-1.688)
    (13,1.640)
    (16,0.561)
};

\addplot[only marks, mark=triangle*, mark size=2.8pt, mark options={fill=colGPT5, draw=colGPT5}]
coordinates {
    (16,0.744)
};

\addplot[only marks, mark=diamond*, mark size=2.8pt, mark options={fill=colDeepSeek, draw=colDeepSeek}]
coordinates {
    (4,-0.796)
    (16,0.057)
    (20,-0.474)
};

\addplot[only marks, mark=pentagon*, mark size=2.8pt, mark options={fill=colOriGen, draw=colOriGen}]
coordinates {
    (13,-0.228)
};

\end{groupplot}
\end{tikzpicture}
\end{adjustbox}

\caption{\textbf{Normalized FPGA implementation cost of LLM-generated RTL relative to the reference.} Each marker is one generated variant, colored by model; the dashed line marks the reference ($1\times$ in the LUT, FF, and power panels; $0$\,ns in the slack panel). Lower values indicate lower cost in the first three panels, and positive slack difference indicates greater timing margin. Power is total (static plus dynamic). Variants fall on both sides of the reference in every panel: LUT savings are common, but FF count and timing margin move in both directions, and no model stays consistently below the reference across designs. Undefined ratios (zero reference) and combinational designs without a clock are omitted.}

\label{fig:qor_scatter_full}

\vspace{-4pt}

\end{figure*}

\textit{Overall Remarks.} Fig.~\ref{fig:qor_scatter_full} provides a consolidated comparison of FPGA resource utilization, power, and timing slack for LLM-generated RTL relative to the reference designs. Ratios below unity indicate reduced resource usage or power, while positive slack differences indicate improved timing margins under identical constraints. The plotted values are consistent with Table~\ref{tab:merged_fpga_results}, with power including both static and dynamic components. Resource ratios with zero reference values are undefined, while unclocked designs lack comparable timing slack.


\subsection{ASIC Implementation Analysis}\label{ASIC QOR}

As with the FPGA evaluation, the same 24 reference designs and 24 LLM-generated variants are synthesized using Cadence Genus with a TSMC 65\,nm library (TT, 1.0\,V, 125$^{\circ}$C). Cell area represents the sum of mapped instance areas, while power and timing slack are pre-layout synthesis estimates. Table~\ref{tab:asic_merged} reports the ASIC results, interpreted according to each candidate's functional validation status in Table~\ref{tab:coverage}. The key findings are discussed below:

\begin{table*}[htbp]
\centering\footnotesize
\setlength{\tabcolsep}{3pt}
\renewcommand{\arraystretch}{1.04}
\caption{ASIC 65\,nm results SS (slow-slow), 0.9 V, and 0\,$^{\circ}$C. Cell area is mapped instance area. NC denotes ``No clock''.}

\label{tab:asic_merged}
\begin{tabular*}{\textwidth}{@{\extracolsep{\fill}}p{4.3cm}lrrrrr@{}}
\toprule
Design & Variant & Cells & Cell area ($\mu$m$^2$) & \multicolumn{2}{c}{Power ($\mu$W)} & Slack (ns) \\
\cmidrule(lr){5-6}
& & & & Static & Dynamic & \\
\midrule

Reed Solomon Decoder & Baseline & 15394 & 74328.8 & 53.73 & 5893.90 & 7.356 \\
\addlinespace[2pt]
Priority Encoder & Baseline & 107 & 279.7 & 0.17 & 3.19 & NC \\
 & Gemini & 226 & 472.3 & 0.29 & 2.19 & NC \\
 & GPT-5 & 50 & 134.6 & 0.08 & 1.75 & NC \\
 & Claude & 749 & 2444.4 & 1.72 & 19.83 & NC \\
\addlinespace[2pt]
PID Controller & Baseline & 1176 & 4828.0 & 4.08 & 420.28 & 6.704 \\
 & Claude & 6629 & 27382.3 & 26.79 & 1257.27 & 3.334 \\
\addlinespace[2pt]
Quadrature Oscillator & Baseline & 306 & 1134.7 & 1.10 & 1291.03 & 7.791 \\
 & DeepSeek & 1098 & 4144.3 & 4.34 & 466.88 & 6.361 \\
\addlinespace[2pt]
Pipelined FFT (64-point) & Baseline & 1282 & 6320.9 & 4.86 & 346.64 & 6.689 \\
\addlinespace[2pt]
Simon Core & Baseline & 421 & 2678.8 & 1.81 & 3989.04 & 8.778 \\
\addlinespace[2pt]
AES-128 & Baseline & 4200 & 13910.8 & 12.59 & 7503.71 & 6.806 \\
\addlinespace[2pt]
SHAKE-256 & Baseline & 7508 & 23923.0 & 24.13 & 14167.76 & 7.504 \\
\addlinespace[2pt]
Present Cipher Core & Baseline & 1041 & 2963.5 & 28.6 & 3427.32 & 9.040 \\
 & Gemini & 807 & 2591.0 & 2.45 & 275.2 & 8.780 \\
 & Claude & 929 & 2980.1 & 2.97 & 298.01 & 8.568 \\
\addlinespace[2pt]
SHA-256 & Baseline & 7508 & 23953.0 & 24.13 & 14165.76 & 4.793 \\
\addlinespace[2pt]
4-way Toom-Cook Multiplier & Baseline & 61322 & 238496.0 & 220.06 & 76092.88 & 8.721 \\
\addlinespace[2pt]
2-way Karatsuba Multiplier & Baseline & 1542 & 3521.0 & 2.11 & 899.17 & 0.313 \\
\addlinespace[2pt]
Schoolbook Multiplier & Baseline & 3025 & 7384.7 & 7.98 & 2611.02 & 2.346 \\
 & Origen & 3842 & 11127.6 & 11674 & 4978.820 & 8.667 \\
 & Gemini & 878 & 5322.2 & 4.61 & 569.43 & 7.897 \\
\addlinespace[2pt]
Signed binary multiplier (SBM) & Baseline & 2322 & 7754.0 & 7.37 & 5708.04 & 2.346 \\
\addlinespace[2pt]
8-bit Vedic Multiplier & Baseline & 248 & 654.1 & 0.41 & 18.73 & NC \\
 & DeepSeek & 108 & 275.0 & 0.18 & 5.01 & NC \\
 & GPT-5 & 178 & 495.4 & 0.34 & 13.65 & NC \\
 & Claude & 263 & 686.9 & 0.43 & 15.63 & NC \\
\addlinespace[2pt]
Non-Linear PRNG & Baseline & 19 & 93.2 & 0.08 & 159.82 & 9.325 \\
 & Gemini & 17 & 89.3 & 0.07 & 1.17 & 9.411 \\
 & DeepSeek & 26 & 100.0 & 0.85 & 8.36 & 9.281 \\
 & GPT-5 & 12 & 78.1 & 0.07 & 8.49 & 9.494 \\
\addlinespace[2pt]
Ripple Carry Adder & Baseline & 12 & 39.6 & 0.03 & 0.99 & NC \\
 & Origen & 12 & 39.6 & 0.02 & 0.09 & NC \\
 & DeepSeek & 4 & 36 & 0.03 & 0.11 & NC \\
 & Gemini & 4 & 36 & 0.03 & 1.11 & NC \\
 & GPT-5 & 4 & 36 & 0.03 & 1.11 & NC \\
 & Claude & 4 & 36 & 0.03 & 1.11 & NC \\
\addlinespace[2pt]
Digital PLL & Baseline & 34 & 125.3 & 0.12 & 24.66 & 8.826 \\
 & Claude & 175 & 532.8 & 0.49 & 39.25 & 8.827 \\
\addlinespace[2pt]
UART 16550 & Baseline & 1422 & 5734.1 & 4.76 & 537.59 & 7.536 \\
 & Claude & 1346 & 5508.7 & 4.31 & 380.45 & 8.309 \\
\addlinespace[2pt]
SPI & Baseline & 161 & 564.8 & 0.49 & 445.26 & 8.398 \\
 & DeepSeek & 541 & 2452.0 & 1.86 & 198.42 & 8.651 \\
\addlinespace[2pt]
APB to I2C & Baseline & 1116 & 2876.8 & 2.55 & 881.18 & 7.740 \\
\addlinespace[2pt]
APB to SPI & Baseline & 147 & 940.0 & 0.74 & 428.56 & 9.047 \\
\addlinespace[2pt]
uRISC-V & Baseline & 16790 & 51490.1 & 48.39 & 10632.13 & 1.756 \\
\addlinespace[2pt]
Wishbone RAM & Baseline & 3663 & 14330.9 & 10.05 & 1304.91 & 6.341 \\
 & Claude & 3058 & 17190.0 & 13.34 & 992.07 & 8.331 \\
\bottomrule
\end{tabular*}
\par\vspace{3pt}\footnotesize\raggedright
\end{table*}

\begin{itemize}
    \item \textbf{Area optimization varies across models and designs.} Of the 24 generated variants, 12 reduce the mapped cell area relative to the reference RTL. GPT-5's Priority Encoder, DeepSeek's 8-bit Vedic multiplier, and Gemini's Schoolbook multiplier reduce area by 51.9\%, 58.0\%, and 27.9\%, respectively. Conversely, Claude's PID controller, DeepSeek's Quadrature Oscillator, and SPI increase area by 467.2\%, 265.1\%, and 334.1\%, respectively. Thus, functionally validated RTL does not consistently improve area efficiency.

    \item \textbf{Implementation quality varies substantially across models for the same specification.} The Priority Encoder exhibits an 18.2$\times$ area variation, from a 51.9\% reduction with GPT-5 to a 773.5\% increase with Claude relative to the reference RTL. For the Schoolbook multiplier, Gemini reduces area by 27.9\%, whereas OriGen increases it by 50.7\%. Similarly, the 8-bit Vedic multiplier ranges from a 58.0\% reduction with DeepSeek to a 5.0\% increase with Claude. Thus, implementation quality remains difficult to predict from either the specification or model choice.

    \item \textbf{Dynamic power improves in most generated variants, unlike static power.} Dynamic power decreases in 17 of the 24 generated variants relative to the reference RTL, compared with only 10 for static power. Gemini's PRESENT core and Schoolbook multiplier achieve reductions of 92.0\% and 78.2\%, while DeepSeek's Quadrature Oscillator and SPI reduce dynamic power by 63.8\% and 55.4\%. Claude's UART and Wishbone RAM also achieve reductions of 29.2\% and 24.0\%, respectively. These findings highlight the need to evaluate dynamic and static power independently.

    \item \textbf{Timing improvements do not consistently align with area or power reductions.} Setup slack improves in eight of the 13 clocked variants relative to the reference RTL and declines in five. Wishbone RAM and UART gain 31.4\% and 10.3\%, respectively, while the PID controller and Quadrature Oscillator lose 50.3\% and 18.4\%. Thus, timing performance cannot be inferred from area or power alone. The combinational designs (marked with NC) are excluded from the slack comparison.

\end{itemize}

\textit{Overall Remarks.} ASIC results reveal that LLM-generated RTL can improve individual metrics without consistently improving overall hardware efficiency. Dynamic power decreases in 70.8\% of generated variants, compared with 50\% for cell area and 41.7\% for static power, while timing slack improves in 61.5\% of clocked variants. These findings reinforce that functional correctness does not guarantee implementation efficiency.

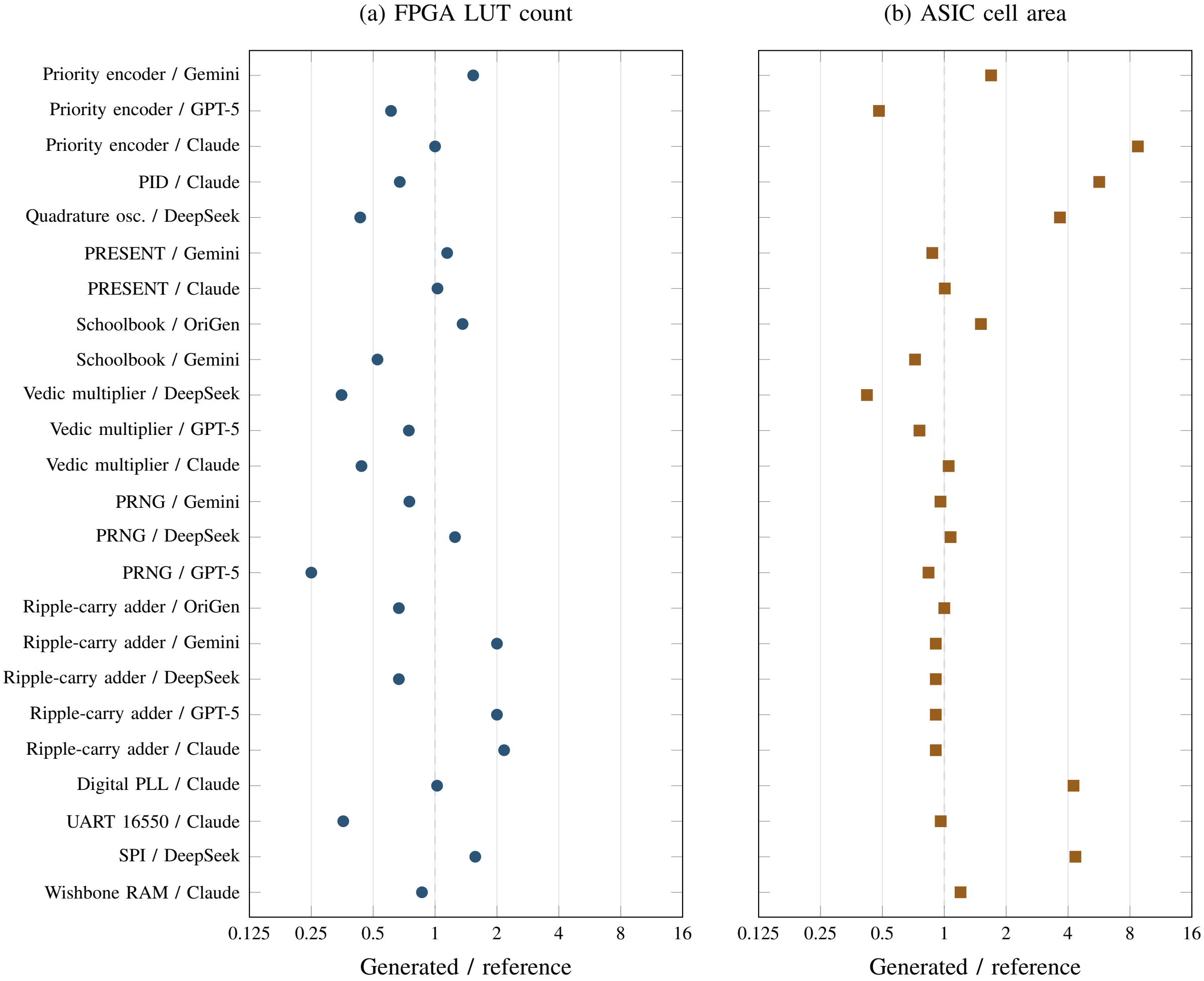
\begin{figure*}[t]
\centering
\begin{tikzpicture}
\begin{groupplot}[
group style={group size=2 by 1,horizontal sep=1.0cm},
width=5.7cm,height=11.4cm,scale only axis,
xmode=log,log basis x=2,xmin=0.125,xmax=16,
xtick={0.125,0.25,0.5,1,2,4,8,16},xticklabels={0.125,0.25,0.5,1,2,4,8,16},
ymode=normal,ymin=-0.7,ymax=23.7,y dir=reverse,ytick={0,...,23},
xmajorgrids=true,grid style={gray!20},
tick label style={font=\scriptsize},label style={font=\small},title style={font=\small},
xlabel={Generated / reference},axis on top,
]
\nextgroupplot[title={(a) FPGA LUT count},yticklabels={Priority encoder / Gemini,Priority encoder / GPT-5,Priority encoder / Claude,PID / Claude,Quadrature osc. / DeepSeek,PRESENT / Gemini,PRESENT / Claude,Schoolbook / OriGen,Schoolbook / Gemini,Vedic multiplier / DeepSeek,Vedic multiplier / GPT-5,Vedic multiplier / Claude,PRNG / Gemini,PRNG / DeepSeek,PRNG / GPT-5,Ripple-carry adder / OriGen,Ripple-carry adder / Gemini,Ripple-carry adder / DeepSeek,Ripple-carry adder / GPT-5,Ripple-carry adder / Claude,Digital PLL / Claude,UART 16550 / Claude,SPI / DeepSeek,Wishbone RAM / Claude}]
\addplot[gray,dashed,no marks] coordinates {(1,-0.7) (1,23.7)};
\addplot[only marks,mark=*,mark size=2pt,gradeBlue] coordinates {
(1.53246753,0)
(0.61038961,1)
(1.00000000,2)
(0.67338710,3)
(0.43243243,4)
(1.14482759,5)
(1.02758621,6)
(1.36103896,7)
(0.52467532,8)
(0.35087719,9)
(0.74561404,10)
(0.43859649,11)
(0.75000000,12)
(1.25000000,13)
(0.25000000,14)
(0.66666667,15)
(2.00000000,16)
(0.66666667,17)
(2.00000000,18)
(2.16666667,19)
(1.02272727,20)
(0.35761589,21)
(1.56862745,22)
(0.86342376,23)
};
\nextgroupplot[title={(b) ASIC cell area},yticklabels=\empty]
\addplot[gray,dashed,no marks] coordinates {(1,-0.7) (1,23.7)};
\addplot[only marks,mark=square*,mark size=2pt,gradeOrange] coordinates {
(1.68859492,0)
(0.48122989,1)
(8.73936360,2)
(5.67156172,3)
(3.65233101,4)
(0.87430403,5)
(1.00560148,6)
(1.50684523,7)
(0.72070633,8)
(0.42042501,9)
(0.75737655,10)
(1.05014524,11)
(0.95815451,12)
(1.07296137,13)
(0.83798283,14)
(1.00000000,15)
(0.90909091,16)
(0.90909091,17)
(0.90909091,18)
(0.90909091,19)
(4.25219473,20)
(0.96069130,21)
(4.34135977,22)
(1.19950596,23)
};
\end{groupplot}
\end{tikzpicture}
\caption{\textbf{FPGA LUT count and ASIC cell area of generated RTL relative to the reference.} Each marker is one generated variant; the dashed line marks the reference ($1\times$) and both axes are logarithmic. FPGA LUT count falls below the reference for most variants, while ASIC area ranges from $0.4\times$ to about $9\times$, so savings on one target do not carry over to the other.}
\label{fig:resource_ratios}
\end{figure*}

\textbf{Cross-Technology Area Analysis.} In the previous sections the FPGA and ASIC evaluations reveal varying implementation efficiencies of LLM-generated RTL relative to the reference designs. To further examine whether area improvements remain consistent across technologies, Fig.~\ref{fig:resource_ratios} compares FPGA LUT and ASIC cell-area ratios, where values below unity indicate reductions relative to their respective references. As shown in Fig.~\ref{fig:resource_ratios}, GPT-5's Priority Encoder and DeepSeek's Vedic multiplier achieve reductions on both platforms. Conversely, Claude's Priority Encoder and DeepSeek's Quadrature Oscillator reduce FPGA LUT utilization but substantially increase ASIC cell area, while Gemini's PRESENT core exhibits the opposite trend. These findings demonstrate that although LLM-generated RTL can achieve area improvements on FPGA or ASIC, such gains are not consistently transferable across technologies. Therefore, hardware efficiency cannot be characterized as platform-agnostic, emphasizing the need for technology-specific synthesis evaluation.

\subsection{Design Files and Reproducibility}
\label{repro}

The reviewed GRADE-RTL software snapshot provides three synthetic smoke-test designs and replays 90 transcribed outcomes from the earlier ten-design, nine-generator study~\cite{gradertl2026software}. While supporting checks of the verification and reporting software, it does not provide the raw run archive for the present 24-design evaluation. Full reproduction requires original prompts, candidate RTL, reference configurations, verification logs, and FPGA/ASIC reports, as design names alone omit critical specifications such as bit widths, hierarchy, and reset conventions. Furthermore, replaying aggregate results, rechecking stored RTL, and regenerating candidates assess calculations, verification, and generation procedures, respectively, and represent distinct levels of reproducibility.

\section{Case Study: PID Controller}\label{pid}

The preceding FPGA and ASIC evaluations revealed substantial differences in the implementation quality of functionally validated LLM-generated RTL. Notably, Claude's PID controller reduces FPGA LUT utilization but substantially increases ASIC cell area relative to the reference design. To further investigate these contrasting results, we present an ASIC-based case study of the PID controller reported in GRADE-RTL~\cite{susan2026grade}. The ASIC platform enables a more detailed examination of mapped cell composition, placement, routing, timing, and power beyond the synthesis-level comparisons. The analysis also considers arithmetic and cycle-level requirements to illustrate how architectural choices and physical implementation characteristics influence hardware efficiency despite functional acceptance.

\subsection{Arithmetic and Cycle-Level Requirements}
\label{arithmetic}

A discrete-time PID controller requires explicit definitions of error $e[k]$, coefficient scaling, integration state, derivative history, and update enable, together with arithmetic precision, overflow handling, and reset behavior. Input sampling, coefficient updates, and output timing must also be specified to establish cycle-accurate equivalence. Thus, a mathematical PID equation alone is insufficient to define the complete RTL behavior. Beyond these functional requirements, architectural choices further influence implementation costs. For instance, sharing a multiplier across cycles may reduce hardware resources but increase latency, whereas parallel multipliers can improve throughput at a higher area cost. Such implementations are comparable only when they satisfy the same functional, latency, and throughput constraints. Otherwise, apparent area improvements may reflect different architectural requirements rather than superior RTL optimization.

\subsection{Cell Composition and Mapping}
\label{cell}

Table~\ref{tab:pid_synthesis} compares the placed-cell composition of the reference and Claude-generated PID implementations reported in GRADE-RTL~\cite{susan2026grade}. As discussed in Section~\ref{ASIC QOR}, Claude's PID increases ASIC mapped cell area by 467.2\% relative to the reference. The placed-cell results further reveal that the generated implementation contains 6,794 cells compared with 1,902 in the reference ($3.57\times$), with combinational logic cells increasing from 1,357 to 5,190. Although sequential cells increase from 390 to 739, their proportion decreases from 20.5\% to 10.9\% due to greater combinational-cell growth. These results indicate a shift in cell composition, although pipeline depth and register sharing cannot be inferred from cell counts alone. In contrast, the FPGA results in Section~\ref{fpga} show that the same generated PID reduces LUT utilization while increasing FF and DSP usage relative to the reference. Together, these observations highlight the differences between FPGA resource mapping and ASIC cell composition, reinforcing the technology-dependent nature of RTL implementation efficiency.

\begin{table}[!h]
\centering\footnotesize
\caption{PID placed-cell composition reported in GRADE-RTL~\cite{susan2026grade}. 
}
\label{tab:pid_synthesis}
\begin{tabular*}{\columnwidth}{@{\extracolsep{\fill}}lrr@{}}
\toprule
Metric & Baseline & Claude \\
\midrule
Total Cells & 1,902 & 6,794 \\

\midrule
\multicolumn{3}{c}{\textit{Combinational Cell Breakdown}} \\

Buffers & 0 & 145 \\
Inverters & 155 & 720 \\
Combinational Logic & 1,357 & 5,190 \\

\midrule
Sequential Cells & 390 & 739 \\
Sequential Ratio (\%) & 20.5 & 10.9 \\
\bottomrule
\end{tabular*}
\end{table}

\subsection{Routing, Timing and Power}

\begin{figure}[!h]
\centering
\begin{subfigure}[b]{0.48\columnwidth}
    \centering
    \includegraphics[width=\linewidth]{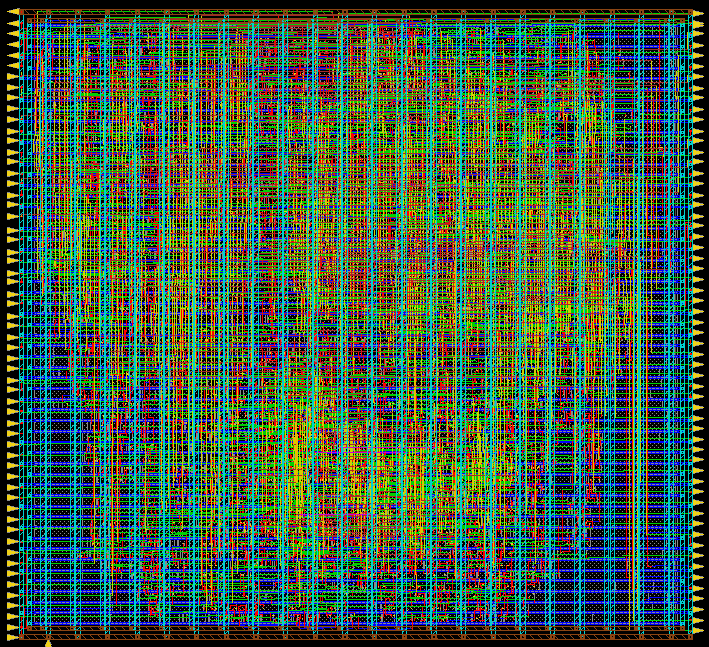}
    \caption{Baseline PID layout.}
    \label{fig:pid_baseline_layout}
\end{subfigure}
\hfill
\begin{subfigure}[b]{0.48\columnwidth}
    \centering
    \includegraphics[width=\linewidth]{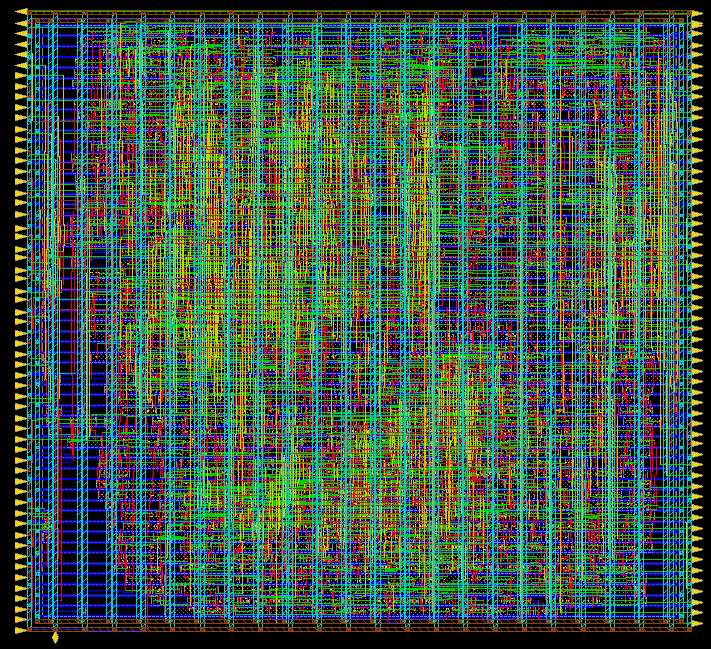}
    \caption{Claude-generated PID layout.}
    \label{fig:pid_claude_layout}
\end{subfigure}
\caption{PID layout images reproduced from GRADE-RTL~\cite{susan2026grade}: (a) reference implementation and (b) Claude-generated implementation. The panel identities match the prior publication; image dimensions are not a physical-area scale.}
\label{fig:pid_layout_compare}

\end{figure}

Fig.~\ref{fig:pid_layout_compare} illustrates the placed layouts of the reference and Claude-generated PID implementations, while Table~\ref{tab:pid_routing} quantifies their routing costs in terms of total wirelength. The generated design exhibits $3.67\times$ greater total wirelength and $3.57\times$ more placed cells than the reference, whereas wirelength per cell increases by only $1.03\times$. This suggests that the increased routing demand largely accompanies the growth in placed-cell count rather than a substantial increase in average wirelength per cell.

\label{routing}
\begin{table}[!h]
\centering\footnotesize
\caption{PID routing measurements from GRADE-RTL~\cite{susan2026grade}. Wirelength per cell is total wirelength divided by the placed-cell count of Tab.~\ref{tab:pid_synthesis}.}
\label{tab:pid_routing}
\setlength{\tabcolsep}{3pt}
\renewcommand{\arraystretch}{1.15}
\begin{tabularx}{\columnwidth}{@{}Xrrr@{}}
\toprule
Metric & Baseline & Claude & Gen./ref. \\
\midrule
Wirelength ($\mu$m) & 43,695.18 & 160,449.54 & 3.67$\times$ \\
Placed cells & 1,902 & 6,794 & 3.57$\times$ \\
Wirelength/cell ($\mu$m) & 22.97 & 23.62 & 1.03$\times$ \\
\bottomrule
\end{tabularx}
\end{table}




Table~\ref{tab:pid_timing_power} further compares area, timing, and power. Claude's PID occupies $5.67\times$ the reference mapped area and retains only $0.50\times$ its timing slack, although both implementations meet timing. Dynamic, static, and total power increase by $2.99\times$, $6.57\times$, and $3.03\times$, respectively. These findings complement the ASIC synthesis results in Section~\ref{ASIC QOR}, providing further evidence of the substantial implementation costs associated with the functionally validated generated PID. Overall, the case study demonstrates that functional acceptance, implementation cost, and physical feasibility must be evaluated separately, as functionally correct RTL does not guarantee hardware efficiency.

\begin{table}[!h]
\centering\footnotesize
\caption{PID case-study area, timing, and power from GRADE-RTL~\cite{susan2026grade}. Power components follow the Genus report in Tab.~\ref{tab:asic_merged}.}
\label{tab:pid_timing_power}
\setlength{\tabcolsep}{3pt}
\renewcommand{\arraystretch}{1.15}
\begin{tabularx}{\columnwidth}{@{}Xrrr@{}}
\toprule
Metric & Baseline & Claude & Gen./ref. \\
\midrule
Total area ($\mu$m$^2$) & 4,827.96 & 27,382.32 & 5.67$\times$ \\
Timing slack (ns) & 6.704 & 3.334 & 0.50$\times$ \\
Dynamic power (mW) & 0.4203 & 1.2573 & 2.99$\times$ \\
Static power (mW) & 0.0041 & 0.0268 & 6.57$\times$ \\
Total power (mW) & 0.4244 & 1.2841 & 3.03$\times$ \\
\bottomrule
\end{tabularx}
\end{table}

\section{Comparative Analysis of RTL Evaluation}\label{sec:comparison}

This section places the RTL-generation and evaluation findings in the broader context of existing research, focusing on differences in benchmark objectives, validation methodologies, and reported implementation metrics. Section~\ref{esisting} positions this article relative to existing reviews, Section~\ref{questions} examines benchmark objectives and evaluation scope, Section~\ref{include} discusses the interpretation of reported metrics, and Section~\ref{rules} establishes principles for meaningful cross-study comparisons. These discussions provide a basis for interpreting reported results and assessing their comparability and reproducibility.


\subsection{Relationship of This Wok to Prior Reviews}
\label{esisting}

Several existing reviews examine the applications of LLMs in electronic design automation (EDA) from different perspectives. The study in~\cite{pan2025edasurvey} surveys model customization and applications across EDA, while the work in~\cite{he2025edamirage} discusses code generation, verification, debugging, retrieval, and optimization. More closely related, the study in~\cite{ravindran2026criticalrtl} critically reviews RTL-generation methodologies and evaluates their performance on established benchmarks. In comparison, this article emphasizes the relationship between RTL specifications, validation criteria, and hardware implementation outcomes. As summarized in Table~\ref{tab:review_positioning}, this perspective complements these studies by integrating benchmark evaluation, FPGA/ASIC implementation analysis, and reproducibility considerations to clarify the evidence supporting functional correctness and hardware efficiency.

\begin{table*}[t]
\centering\small
\caption{Scope of closely related reviews and the emphasis of this article.}
\label{tab:review_positioning}
\begin{tabularx}{\textwidth}{p{2.1cm}XX}
\toprule
Reference Reviews & Principal scope & Relationship to this article \\
\midrule
\cite{pan2025edasurvey} & LLM research across EDA and model-customization methods & Establishes broad application context; this article concentrates on RTL task and evidence definitions. \\
\cite{he2025edamirage} & Generation, verification, retrieval, optimization, and an EDA roadmap & Covers interacting applications; this article examines what individual validation and implementation outcomes establish. \\
\cite{ravindran2026criticalrtl} & Critical review and benchmark-based evaluation of RTL generation & Close prior work; this article develops specification-level examples and qualified FPGA/ASIC interpretation. \\
This Work & Generation methods, verification requirements, and implementation results & Connects these dimensions through explicit metrics, an attributed case study, and reproducibility requirements. \\
\bottomrule
\end{tabularx}
\end{table*}

\subsection{Benchmark Objectives and Evaluation Scope}
\label{questions}

Having established the relationship of this article to prior reviews, the next consideration is how RTL benchmarks differ in their objectives, evaluation evidence, and capabilities. Specification-driven generation, code completion, repository repair, and RTL optimization represent distinct tasks with different inputs and success criteria, even when reporting similar pass rates. VerilogEval and RTLLM provide established benchmarks for specification-driven generation~\cite{Mingjie2023,lu2023rtllm}, with RTLLM additionally reporting synthesis-derived design-quality metrics. Similarly, TuRTLe incorporates syntax, functional, synthesis, and post-synthesis-quality stages~\cite{garcia2025turtle}, establishing sequential validation and cascaded failure analysis as existing practices. Consequently, new evaluation frameworks must demonstrate their contributions through task coverage, diagnostic resolution, or reproducibility rather than treating staged validation as a novel capability.

Beyond sequential validation, existing benchmarks provide detailed failure diagnostics and verification evidence. RealBench distinguishes simulation and formal-equivalence outcomes~\cite{jin2025realbench}, while VerilogEval v2 classifies compilation and runtime failures, including missing-module, binding, reset, and timeout issues~\cite{pinckney2025revisitingverilogeval}, enabling more precise failure localization. Extending this analysis, the work in~\cite{fu2026synthesisloop} evaluates 32 LLMs across 202 tasks using syntax, synthesis, and simulation checks, alongside reference-relative area, delay, and a warning-based hardware-quality index. However, implementation-quality aggregation covers 176 tasks with valid synthesized references compared to 202 for coverage, highlighting the importance of metric-specific denominators. Despite its synthesis-aware evaluation, the study does not establish formal equivalence or routed physical-design signoff.

In addition to these approaches, benchmarks address architectural complexity and broader RTL-development tasks. ArchXBench evaluates 30 tasks across six complexity levels, including combinational, multicycle, pipelined, and hierarchical designs, using zero-shot pass@5 without formal-verification claims~\cite{purini2025archxbench}. RTL-BenchLS covers reconstruction, masked-content recovery, and repository-level reasoning with formal-equivalence checking~\cite{wang2026rtlbenchls}, while RTL-OPT evaluates optimization against paired suboptimal and human-optimized references using functional checks and power, performance, and area (PPA) comparisons~\cite{lu2026rtlopt}. These benchmarks demonstrate the use of formal checking and the importance of preserving functionality during optimization. CVDP extends evaluation to design and verification tasks~\cite{pinckney2025cvdp}, employing an LLM judge for data-quality filtering and subjective technical question-answer scoring rather than establishing RTL functional correctness. This distinguishes benchmark construction and scoring from candidate validation. Finally, FluxBench evaluates tool-interactive agents across synthesis, physical implementation, engineering-change-order tasks, and an RTL-to-GDS case study~\cite{deng2026fluxbench}. Unlike standalone RTL generation, its evaluation encompasses the LLM, agent procedures, and EDA tools, requiring tool-execution costs to be considered alongside LLM calls.

\subsection{Interpreting Reported Metrics}
\label{include}

Table~\ref{tab:related_comparison} compares RTL benchmarks across task objectives, success metrics, validation coverage, and implementation quality. As shown in the table, VerilogEval and RTLLM emphasize specification-driven generation, RealBench and RTL-BenchLS extend evaluation to hierarchical designs and formal equivalence, while RTL-OPT targets functionality-preserving optimization. Their success metrics also differ: VerilogEval uses sampling-based pass@$k$, RTLLM counts success across five independent responses, and TuRTLe reports pass@1 through sequential validation~\cite{Mingjie2023,lu2023rtllm,garcia2025turtle}. Thus, simulation success, formal equivalence, and synthesis completion represent distinct outcomes, while independent sampling differs from diagnostic-guided refinement.

\begin{table*}[t]
\centering\footnotesize
\renewcommand{\arraystretch}{1.15}
\caption{Comparison of reported metrics and evaluation coverage. Entries summarize the cited evaluation protocols; they do not claim that an unlisted capability is absent from every version or extension.}
\label{tab:related_comparison}
\begin{tabularx}{\textwidth}{p{2.45cm}p{3.45cm}XX}
\toprule
Evaluation & Task and success metric & Validation and diagnostic coverage & Implementation metric or comparison \\
\midrule
VerilogEval / v2~\cite{Mingjie2023,pinckney2025revisitingverilogeval} & Module completion and specification-to-RTL; sampling-based pass@$k$, with v2 emphasizing pass@1 & Reference-based simulation; v2 separates compilation and runtime failure types & Functional generation is the principal reported objective; no common FPGA/ASIC cost score is implied. \\
RTLLM~\cite{lu2023rtllm} & Specification-to-RTL; syntax successes and task success within five independent queries in the cited experiment & Synthesis-based syntax acceptance and testbench simulation & Design Compiler area and timing comparisons; evaluated functionality remains a prerequisite for a meaningful quality comparison. \\
TuRTLe~\cite{garcia2025turtle} & Line completion, module completion, and specification-to-RTL; pass@1 by goal & Sequential syntax, simulation functionality, synthesis, and post-synthesis-quality checks & Reference-normalized power, delay, and area combined with a failure-aware PPA-score. \\
RealBench~\cite{jin2025realbench} & Module- and system-level generation; syntax@$k$, func@$k$, and formal@$k$ & Compilation, testbench simulation, and formal equivalence are reported separately & Main comparison concerns generation and verification outcomes on hierarchical IP designs. \\
RTL-BenchLS~\cite{wang2026rtlbenchls} & Reconstruction, masked recovery, and repository reasoning; functional pass rate & Formal equivalence; interface, syntax, and simulation results for the specified code-abstraction step & Task and hierarchy coverage extend beyond isolated module generation; functional rate is not a PPA measure. \\
RTL-OPT~\cite{lu2026rtlopt} & Existing RTL to an optimized implementation; correctness and improvement against two references & Syntax and functionality checks coupled to synthesis evaluation & Total power, WNS/TNS, area, and cells; distinguishes improvement, degradation, and PPA tradeoffs. \\
Synthesis-in-the-loop~\cite{fu2026synthesisloop} & 202 generation tasks; coverage and post-synthesis quality & Syntax, synthesis, and simulation checks; warning-based diagnostics & Area, delay, and hardware-quality index; quality aggregates use 176 valid synthesized references. \\
ArchXBench~\cite{purini2025archxbench} & 30 tasks across six complexity levels; zero-shot pass@5 & Supplied specifications and testbenches for combinational through hierarchical designs & Architectural complexity is the main comparison axis; testbench acceptance is not a formal proof. \\
CVDP~\cite{pinckney2025cvdp} & Chip-design and verification problems & Task-specific checking; LLM judging for data filtering and subjective questions & Broader task coverage; LLM judgment does not establish RTL correctness. \\
GRADE-RTL case study~\cite{susan2026grade} & Specification-driven generation with refinement within a fixed attempt budget; E2E and SEY & Five reported front-end checks, cumulative rates, conditional yields, and failure shares & Per-design FPGA resources, power, slack, and ASIC synthesis measurements; PID physical-design example. Outcome labels remain under reconciliation. \\
\bottomrule
\end{tabularx}
\end{table*}

Implementation-quality comparisons introduce further differences, as Table~\ref{tab:related_comparison} distinguishes benchmarks emphasizing functional validation from those reporting synthesis-derived hardware costs. RTLLM evaluates area and timing, RTL-OPT reports power, timing, area, and cell utilization, while synthesis-in-the-loop evaluation considers area, delay, and a hardware-quality index. TuRTLe additionally combines reference-normalized power, delay, and area with functional coverage through a failure-aware PPA-score~\cite{garcia2025turtle}. Such scores differ from metrics computed only over accepted designs because their evaluation populations and failure treatments are not equivalent. In contrast, the GRADE-RTL case study reports stage-wise validation outcomes alongside per-design FPGA/ASIC measurements, allowing functional acceptance and implementation quality to be examined separately rather than combined into a single model-level QoR score.

To illustrate these differences quantitatively, Table~\ref{tab:published_cross_benchmark} presents published GPT-4o results from RealBench~\cite{jin2025realbench}. Simulation pass@1 is 62.8\% for RTLLM v2, 64.6\% and 62.6\% for VerilogEval v2 specification-to-RTL and code-completion tasks, and 10.9\% and 0\% for RealBench module- and system-level tasks, respectively. RealBench additionally reports formal@1 rates of 8.8\% and 0\% for these tasks. These variations demonstrate that success rates depend on task scope and verification criteria rather than providing directly comparable measures of model capability. All measurements are reproduced from the cited study, not experiments conducted in this review.

\begin{table}[t]
\centering\footnotesize
\caption{Published GPT-4o results from Table III of RealBench~\cite{jin2025realbench}. Values represent metric@1 percentages estimated from 20 samples at temperature 0.2; ``--'' indicates an unreported metric.}
\label{tab:published_cross_benchmark}
\setlength{\tabcolsep}{3pt}
\renewcommand{\arraystretch}{1.15}
\begin{tabularx}{\columnwidth}{@{}Xrrr@{}}
\toprule
Benchmark/task & Syntax & Simulation & Formal \\
\midrule
RTLLM v2 & 92.4 & 62.8 & -- \\
VerilogEval v2: specification-to-RTL & 100.0 & 64.6 & -- \\
VerilogEval v2: code completion & 99.7 & 62.6 & -- \\
RealBench: module & 24.5 & 10.9 & 8.8 \\
RealBench: system & 31.3 & 0.0 & 0.0 \\
\bottomrule
\end{tabularx}
\end{table}

\subsection{Principles for Cross-Study Comparison}
\label{rules}
Because benchmarks, metrics, and acceptance criteria differ across studies, numerical comparisons require explicit conditions to ensure that conclusions remain valid. Four conditions determine whether numerical comparisons are meaningful. First, the task and allowed information must match. A model given a module header and a complete testbench has more information than one given a short prose description. Second, the attempt policies must match. Independent sampling and diagnostic feedback involve different budgets and expose different information. Third, the tests or formal properties and their acceptance criteria must match, including reset and legal-input assumptions. Fourth, QoR comparisons must use compatible targets, constraints, and implementation stages. These conditions do not require every paper to use a universal benchmark. Different benchmarks can address different research questions, but conclusions must remain within the tested scope. A small simulation benchmark can support claims about its tested tasks, while a repository benchmark can assess integration and repair. Neither alone establishes readiness for arbitrary industrial RTL development. A comparative report should retain task coverage, attempt budgets, failure categories, and QoR on common validated tasks. Missing and inconclusive outcomes should remain visible.

\section{Challenges and Limitations of LLM-Generated RTL}\label{sec:discussion}

Despite advances in LLM-assisted RTL design, several technical and evaluation challenges remain. This section discusses recurring technical failures, evaluation assumptions, security and trust considerations, and the generalizability of reported results.

\subsection{Language Compliance and Tool Compatibility}

Many RTL-generation failures occur before functional verification due to language and tool incompatibilities. Generated RTL may mix Verilog and SystemVerilog, use unsupported constructs, or assume incorrect compilation modes. Although detectable early, these failures require consistent language requirements across prompts, examples, wrappers, and validation commands. For example, SystemVerilog declarations in a prompt requiring Verilog-2001 complicate the assessment of model compliance. Tool diagnostics also differ in severity: unused signals, width extensions, and missing modules are not equivalent, while width conversions may be intentional or affect signed arithmetic. Therefore, diagnostics should be classified against specified language and behavioral requirements rather than treating every warning as a failure or considering warning-free compilation as proof of correctness.

\subsection{Hierarchy, Integration and Design Completeness}

Beyond language compliance, generated RTL must satisfy behavioral and integration requirements. A top module may instantiate submodules with incomplete functionality, while a flattened design may preserve port behavior and cycle timing without reproducing the reference hierarchy. Thus, completeness should be assessed against specified behavior and integration constraints rather than module names. Larger designs also risk inconsistent widths, duplicated states, unconnected signals, and datapath-control mismatches, emphasizing the need for explicit interface, reset, and transaction specifications. However, linking these failures to context length or training-data filtering requires controlled experiments rather than observations alone.

\subsection{Arithmetic Correctness and Protocol Semantics}

Structural completeness does not guarantee arithmetic or protocol correctness. Cryptographic cores, error-correcting codes, and recursive multipliers require exact arithmetic and coordinated control, as omitted rounds, incorrect extensions, or truncated products can cause functional errors. Targeted simulation and formal verification, where tractable, should address these issues. Similarly, protocol controllers require testing across consecutive requests, stalls, resets during operation, and simultaneous events, since isolated transactions cannot establish protocol compliance. Controllers supporting only simplified transaction sequences should be classified as partial implementations.

\subsection{Evaluation Assumptions and False Confidence}

Reliable RTL evaluation requires appropriate references, verification environments, and acceptance criteria. A candidate and its generated testbench may share the same misunderstanding, producing misleading simulation results. Independent reference models, held-out properties, and mutation testing can assess checker effectiveness, while formal equivalence requires consistent circuit representations, reset assumptions, and input constraints. Similarly, the absence of placeholders does not guarantee design completeness, and successful synthesis may result from removing unobserved logic rather than implementing valid functionality.

\subsection{Security, Trust and Deployment Considerations}

Beyond functional validation, security-sensitive RTL requires explicit threat models and security properties. Cryptographic cores may produce correct outputs while leaking timing or power information, while access-control logic may violate isolation under exceptional transactions. Functional equivalence does not guarantee confidentiality, integrity, or fault resistance unless relevant security requirements and attacker assumptions are modeled and verified. Physical side channels also require timing, switching, or implementation analysis. In this context, LLM-IFT addresses information-flow tracking, while Assertain generates security assertions using RTL analysis, vulnerability classes, and threat models~\cite{azar2025llmift,tarek2026assertain}. However, generated checks require independent execution and coverage assessment. LLM-assisted development also raises confidentiality and supply-chain concerns, requiring protection of proprietary RTL, constraints, and bug reports shared with hosted services, alongside source, license, interface, and behavioral reviews of retrieved RTL and generated dependencies. Although these concerns do not establish malicious behavior, they impose additional requirements for security-critical deployment.


\subsection{Scope and Generalizability of Evaluation Results}

The generalizability of evaluation results remains a significant challenge. Performance observed on specific benchmarks or designs may not extend to different architectures, applications, or implementation technologies. Although our case study provides evidence of FPGA resource tradeoffs and ASIC implementation overhead, its findings remain limited to the evaluated designs and conditions. Furthermore, meaningful cross-LLM comparisons require consistent outcome labels, prompt records, and verification logs. Broader evaluations across diverse designs and technologies are essential to establish the reliability of reported findings.

\section{Future Research Directions}\label{sec:future}

The challenges and limitations discussed above highlight the need for advances beyond language-model capabilities, particularly in specification-driven planning, verification, implementation-aware optimization, agent-based EDA integration, benchmark development, and reproducible evaluation. The following research directions address these requirements.

\subsection{Specification-Driven Microarchitecture Planning}

Future research should investigate explicit microarchitecture planning before RTL generation, defining interfaces, states, timing, arithmetic, and dependencies among submodules. Such planning can expose inconsistencies in interfaces, reset behavior, latency, and data formats while providing checkable architectural descriptions linking specifications to RTL. Its effectiveness should be evaluated on hierarchical designs requiring inter-module coordination and complex timing. Furthermore, compositional generation requires compositional verification through explicit input assumptions and output guarantees for each submodule. Research should examine how these conditions are derived, validated, maintained, and updated during successive refinements.

\subsection{Verification-Guided RTL Generation and Refinement}

Building on explicit specifications, future refinement methods should use compiler diagnostics, simulation failure traces, and assertion violations to localize errors while preserving previously validated behavior through regression tests and verified properties. Generated testbenches and assertions should also be evaluated for error-detection capability rather than compilation success alone, using controlled fault injection, mutation-based testing, and independent references to assess coverage and robustness. Since simulation provides scenario-based evidence and formal verification offers guarantees under specified assumptions, future approaches should integrate both while explicitly reporting inconclusive outcomes.

\subsection{Implementation-Aware RTL Optimization}

Following functional validation, optimization should combine synthesis and implementation feedback with verification evidence to improve hardware efficiency without compromising correctness. Future research should investigate multi-objective optimization across area, timing, power, and target-specific constraints while assessing whether intermediate cost estimates reliably predict downstream implementation results. Such methods must prevent incomplete functionality from appearing artificially efficient and account for timing and switching behavior overlooked by simplified cost models. Evaluation must consider both implementation quality and the preservation of validated behavior.

\subsection{AI Agents and EDA Tool Integration}

Integrating planning, verification, and optimization motivates agent-based EDA workflows. Existing research distinguishes workflow-management agents from tool-improvement agents~\cite{ghose2026agenticpd}. Future systems should support the consistent exchange of design specifications, constraints, and verification evidence across tools while preserving design intent. Their evaluation should separately measure improvements in RTL generation, verification, optimization, and tool orchestration, since advances in one component do not necessarily imply improvements across the complete workflow.

\subsection{Context-Rich Datasets and Benchmarks}

Improving the evaluation of LLM-generated RTL requires datasets and benchmarks that reflect realistic design complexity and verification requirements. Future datasets should ensure language consistency, complete dependencies, and reliable train--test separation while preserving design identities, repository revisions, licenses, parameter configurations, testbenches, formal properties, and verification logs. Benchmarks should cover both small, well-defined tasks and larger hierarchical designs requiring integration, with held-out or newly developed tasks to reduce memorization concerns. As reflected in~\cite{wang2026rtlbenchls,lu2026rtlopt}, repository-level repair and optimization benchmarks should complement specification-driven generation.

\subsection{Reproducible Evaluation and Reporting}

Reproducible evaluation requires linking reported results to versioned tasks, generated RTL, verification outcomes, and implementation reports. Future reporting standards should distinguish model regeneration, validation reruns, and aggregate replay while documenting libraries, tool versions, and reproduction scripts when licensing restricts redistribution. Preserving generated RTL enables independent verification despite model changes or unavailability. Reporting uncertainty, inconclusive outcomes, and total evaluation effort would further improve comparability and the usefulness of negative results.

\section{Conclusions}\label{sec:conclusion}  
Our review paper examined LLM-assisted RTL design, focusing on generation methods, evaluation practices, and implementation quality. The analysis highlighted the key factors influencing RTL quality, including model capabilities, training data, specifications, tool feedback, and constraints. The first-attempt pass rate differs from success after multiple attempts, necessitating clarity on the task, input information, number of attempts, and acceptance criteria.

The FPGA and ASIC case studies reveal the importance of distinguishing between them. In the PID example, the generated design saved FPGA lookup tables but resulted in larger ASIC area. This does not imply that generated RTL is inherently larger, nor explain the area difference; timing and power must be assessed with original tool reports for accurate comparisons.

For larger designs, it is crucial to specify submodule interactions, ensure repairs fix failures without introducing new issues, and evaluate optimization under consistent tools and constraints. Preserving specifications, prompts, generated RTL, and verification records will help reproducibility.

These insights underscore that functional \textbf{correctness does not guarantee hardware efficiency}, highlighting the need to evaluate structural, behavioral, and implementation evidence together. Future advancements in LLM-assisted RTL should more closely integrate specification, RTL generation, verification, and implementation practices.
\bibliographystyle{IEEEtran}
\bibliography{references}


\begin{IEEEbiography}[{\includegraphics[width=1in,height=1.25in,clip,keepaspectratio]{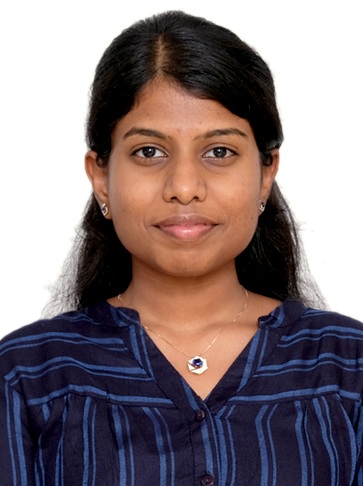}}]{Hepziba Susan}
is pursuing a master's degree in Integrated Circuits and Systems at CentraleSupélec, Université Paris-Saclay, Gif-sur-Yvette, France. She was previously with the School of Electronics Engineering, Vellore Institute of Technology, Vellore, India, where she received her BTech. degree in Electronics and Communication Engineering. Her research interests include digital integrated circuit design, electronic design automation, and AI-assisted hardware design.
\end{IEEEbiography}

\begin{IEEEbiography}[{\includegraphics[width=1in,height=1.25in,clip,keepaspectratio]{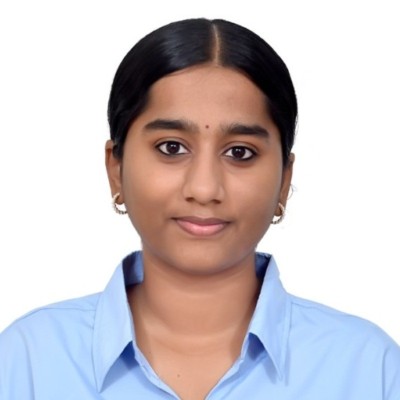}}]{Shivaranjani G. R.}
is with the School of Electronics Engineering, Vellore Institute of Technology, Chennai, India. Her work includes the evaluation of LLM-generated RTL and open-source flows for digital hardware implementation and power estimation.
\end{IEEEbiography}

\begin{IEEEbiography}[{\includegraphics[width=1in,height=1.25in,clip,keepaspectratio]{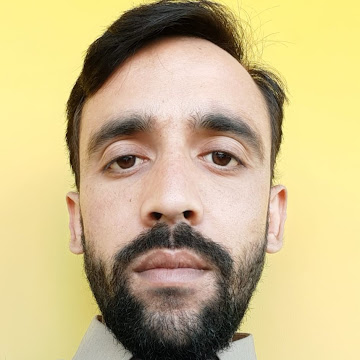}}]{Malik Imran}
is currently an Assistant Professor in the Department of Computer Engineering, College of Computing and Informatics, University of Sharjah (UOS), Sharjah, United Arab Emirates. He received the Ph.D. degree in Information and Communication Technology from Tallinn University of Technology (TalTech), Tallinn, Estonia, in 2023, and the M.S. degree in Telecommunication and Networks and the B.S. degree in Computer Engineering from Pakistan in 2015 and 2011, respectively. Previously, he was a Postdoctoral Research Fellow with the Centre for Secure Information Technologies, Queen's University Belfast, Belfast, U.K. His research interests include hardware architectures for conventional and post-quantum cryptography, with a focus on FPGA and ASIC implementations.
\end{IEEEbiography}

\begin{IEEEbiography}[{\includegraphics[width=1in,height=1.25in,clip,keepaspectratio]{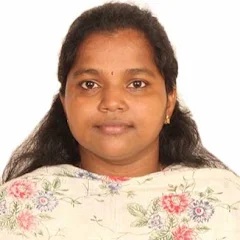}}]{Sumathi Gokulanathan}
is a Senior Assistant Professor with the School of Electronics Engineering at the Vellore Institute of Technology, Vellore, India. Her research interests include hardware security, Internet of Things (IoT) security, and machine learning, with particular emphasis on circuit obfuscation and the formal verification of neural networks.
\end{IEEEbiography}

\begin{IEEEbiography}[{\includegraphics[width=1in,height=1.25in,clip,keepaspectratio]{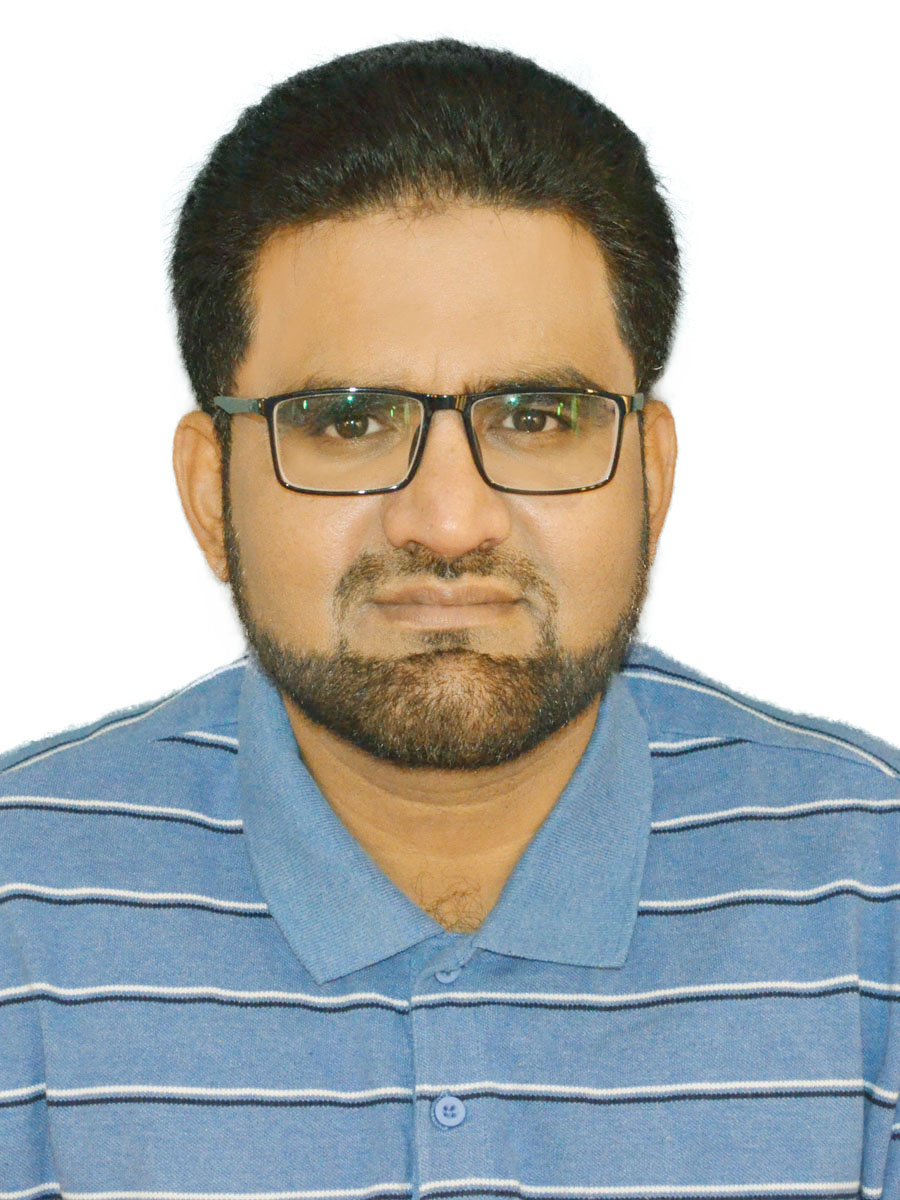}}]{Muhamamd Rashid}
is a distinguished professor at Umm Al-Qura University, renowned for his expertise in embedded systems. With over 24 years of academic and industrial experience, he has made significant contributions to the fields of electrical and computer engineering. He has published approximately 140 articles in prestigious journals and conference proceedings. He holds a PhD in Information and Communication from Université de Bretagne Occidentale and a Master's in Embedded Systems from Université de Nice Sophia Antipolis. Throughout his career, Dr. Rashid has held key positions, including Manager of Research and Development at Advanced Engineering Research Organization.
\end{IEEEbiography}

\begin{IEEEbiography}[{\includegraphics[width=1in,height=1.25in,clip,keepaspectratio]{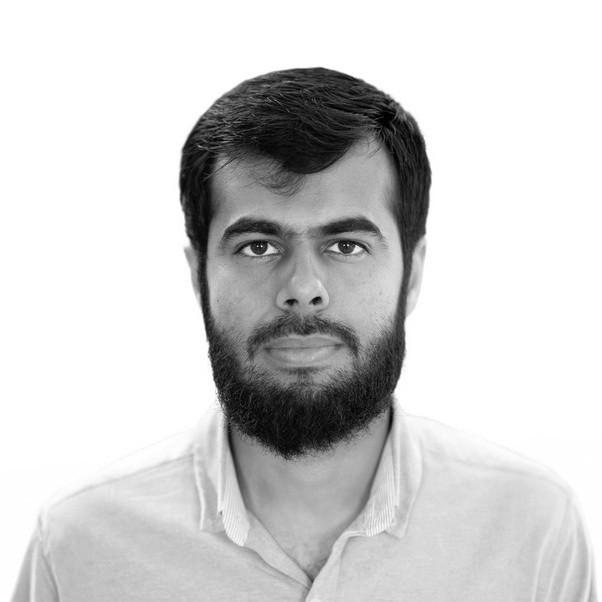}}]{Zain Ul Abideen}
received the M.S. degree in computer engineering from Grenoble Institute of Technology, Grenoble, France, in 2019, and the Ph.D. degree in information and communication technology from Tallinn University of Technology (TalTech), Tallinn, Estonia, in 2024. He was a postdoctoral researcher with the Department of Electrical and Computer Engineering at Carnegie Mellon University, Pittsburgh, PA, USA. He is an Assistant Professor with the Department of Electrical and Computer Engineering at the University of Idaho, Moscow, ID, USA, where he leads the Hardware Security and Cryptography (HSC) Research Lab. His research interests include trustworthy integrated circuit design, security-aware electronic design automation, hardware architectures for post-quantum cryptography, and AI-assisted hardware design and verification. His work also covers circuit obfuscation, hardware security primitives, and fault-tolerant digital systems.
\end{IEEEbiography}

\end{document}